\documentclass{SciPost}
\usepackage[strings]{underscore}
\hypersetup{
    colorlinks,
    linkcolor={red!50!black},
    citecolor={blue!50!black},
    urlcolor={blue!80!black}
}

\usepackage[bitstream-charter]{mathdesign}
\DeclareSymbolFont{usualmathcal}{OMS}{cmsy}{m}{n}
\DeclareSymbolFontAlphabet{\mathcal}{usualmathcal}

\fancypagestyle{SPstyle}{
\fancyhf{}
\lhead{\colorbox{scipostblue}{\bf \color{white} ~SciPost Physics Codebases }}
\rhead{{\bf \color{scipostdeepblue} ~Submission }}

\fancyfoot[C]{\textbf{\thepage}}
}

\newcommand{\xt}{{\mathbf{x}}}
\newcommand{\bt}{{\mathbf{b}}}
\newcommand{\Tr}{\mathrm{Tr}}
\newcommand{\jpsi}{\ensuremath{\mathrm{J}/\psi}}

\usepackage[caption=false]{subfig}

\usepackage{tikz}
\usepackage{array}
\usetikzlibrary{positioning,arrows.meta}
\usepackage{physics}

\usepackage{listings}
\usepackage{xcolor}

\lstdefinestyle{inlinecpp}{
    language=C++,
    basicstyle=\ttfamily\small,
    keywordstyle=\color{blue},
    commentstyle=\color{gray},
    stringstyle=\color{red},
    showstringspaces=false,
    breaklines=true,
}

\lstdefinestyle{bashstyle}{
    backgroundcolor=\color{gray!10},
    basicstyle=\ttfamily\small,
    frame=single,
    breaklines=true,
    columns=fullflexible,
    showstringspaces=false
}

\lstnewenvironment{cli}{
    \lstset{style=bashstyle}
}{}

\lstdefinestyle{cppstyle}{
    language=C++,
    backgroundcolor=\color{gray!8},
    basicstyle=\ttfamily\small,
    keywordstyle=\color{blue},
    commentstyle=\color{green!50!black},
    stringstyle=\color{red!60!black},
    numbers=left,
    numberstyle=\tiny\color{gray},
    stepnumber=1,
    numbersep=8pt,
    frame=single,
    breaklines=true,
    tabsize=4,
    showstringspaces=false
}

\lstnewenvironment{cppcode}{
    \lstset{style=cppstyle}
}{}

\definecolor{reviewgreen}{HTML}{006B3C}
\newif\ifreviewmarkup
\reviewmarkuptrue
\newcommand{\reviewink}{%
  \color{reviewgreen}%
  \hypersetup{linkcolor=reviewgreen,citecolor=reviewgreen,urlcolor=reviewgreen}}

\newcommand{\as}{\alpha_\mathrm{s}}
\newcommand{\aeff}{\alpha_\text{eff}}

\begin{document}

\pagestyle{SPstyle}

\begin{center}{\Large \textbf{\color{scipostdeepblue}{
IP-Glasma 2.0\\
}}}\end{center}

\begin{center}
\textbf{
Heikki~Mäntysaari\textsuperscript{$1,2^\star$}
Hendrik~Roch\textsuperscript{$1,2^\dagger$}
Bj\"orn~Schenke\textsuperscript{$3^\ddagger$}
Chun~Shen\textsuperscript{$4^\ast$}
Prithwish~Tribedy\textsuperscript{$3^\circ$}
Raju~Venugopalan\textsuperscript{$3,5,6^\S$}
Wenbin~Zhao\textsuperscript{$7^\natural$}
}
\end{center}

\begin{center}
{\bf 1} Department of Physics, University of Jyväskylä,  P.O. Box 35, 40014 University of Jyväskylä, Finland
\\
{\bf 2} Helsinki Institute of Physics, P.O. Box 64, 00014 University of Helsinki, Finland
\\
{\bf 3} Physics Division, Brookhaven National Laboratory, Upton, New York 11973, USA
\\
{\bf 4} Department of Physics and Astronomy, Wayne State University, Detroit, Michigan 48201, USA
\\
{\bf 5} Center for Frontiers in Nuclear Science, Department of Physics and Astronomy, Stony Brook University, Stony Brook, New York 11794, USA
\\
{\bf 6} Higgs Centre for Theoretical Physics, The University of Edinburgh, Edinburgh, EH9 3FD, UK
\\
{\bf 7} Institute of Particle Physics and Key Laboratory of Quark and Lepton Physics (MOE), Central China Normal University, Wuhan, 430079, Hubei, China
\\

\quad\\[\baselineskip]
$\star$\href{mailto:heikki.mantysaari@jyu.fi}{\small heikki.mantysaari@jyu.fi}\,,\quad
$\dagger$\href{mailto:hendrik.h.roch@jyu.fi}{\small hendrik.h.roch@jyu.fi}\,,\quad
$\ddagger$\href{mailto:bschenke@bnl.gov}{\small bschenke@bnl.gov}\,,\quad
$\ast$\href{mailto:chunshen@wayne.edu}{\small chunshen@wayne.edu}\,,\quad
$\circ$\href{mailto:ptribedy@bnl.gov}{\small ptribedy@bnl.gov}\,,\quad
$\S$\href{mailto:rajuv@bnl.gov}{\small rajuv@bnl.gov}\,,\quad
$\natural$\href{mailto:WenbinZhao@ccnu.edu.cn}{\small WenbinZhao@ccnu.edu.cn}
\end{center}

\section*{\color{scipostdeepblue}{Abstract}}
\textbf{\boldmath{%
We present IP-Glasma, an open-source C++ code that generates event-by-event initial conditions for relativistic collisions of protons and nuclei within the color glass condensate effective theory. 
The impact-parameter-dependent saturation (IP-Sat) model sets the color-charge densities from fluctuating nucleon positions and sub-nucleonic structure. 
The Wilson lines of the two colliding nuclei are built on a transverse lattice. 
They can optionally be evolved toward small Bjorken $x$ with the JIMWLK renormalization group equation, so the energy dependence of the initial state follows from QCD small-$x$ evolution. 
The code solves for the gluon fields just after the collision and evolves them with the classical Yang--Mills equations. 
Its output includes the energy-momentum tensor, the energy density and flow velocity used to start relativistic viscous hydrodynamics, spatial eccentricities and gluon spectra. 
Users can choose the nucleon substructure from a round Gaussian nucleon, fluctuating hot spots, or three hot spots placed on the arms of a Y-shaped string junction. 
Nuclei can be sampled from deformed Woods--Saxon distributions or taken from nucleon configurations of nuclear-structure models, including ab initio calculations, which makes the code applicable to systems from proton--proton to uranium--uranium collisions. 
The code runs in parallel with OpenMP and MPI. 
It checks its input file strictly, and comes with unit tests, continuous integration and full documentation of its inputs and outputs. 
We describe the physics model, its numerical implementation, and the structure and usage of the code, and we validate it against published results. 
IP-Glasma is suited both as a standalone tool and as the initial stage of multi-stage simulations and Bayesian analyses of heavy-ion collisions. The code is available at \url{https://github.com/schenke/ipglasma}. 
}
}

\vspace{\baselineskip}

\noindent\textcolor{white!90!black}{%
\fbox{\parbox{0.975\linewidth}{%
\textcolor{white!40!black}{\begin{tabular}{lr}%
  \begin{minipage}{0.55\textwidth}%
    {\small Copyright attribution to authors. \newline
    This work is a submission to SciPost Physics Codebases. \newline
    License information to appear upon publication. \newline
    Publication information to appear upon publication.}
  \end{minipage} & \begin{minipage}{0.36\textwidth}
    {\small Received Date \newline Accepted Date \newline Published Date}%
  \end{minipage}
\end{tabular}}
}}
}

\vspace{10pt}
\noindent\rule{\textwidth}{1pt}
\tableofcontents
\noindent\rule{\textwidth}{1pt}
\vspace{10pt}

\section{Introduction}
\label{sec:intro}

Collisions of heavy nuclei at the Relativistic Heavy Ion Collider (RHIC) and the Large Hadron Collider (LHC) create droplets 
of quark-gluon plasma whose collective expansion is well described by relativistic viscous hydrodynamics~\cite{Busza:2018rrf}. Extracting the properties of this matter from data requires simulations that follow a collision through several stages: the initial state of the nuclei and their overlap, its approach to local equilibrium, the hydrodynamic expansion, and the hadronic afterburner. Of these stages, the initial state is the least constrained. In a semi-classical approach to the problem, uncertainties in the initial state propagate into every quantity extracted from such simulations, including the transport coefficients determined in Bayesian analyses~\cite{Paquet:2023rfd,Heffernan:2023utr}.

At high energies, the initial states of the colliding nuclei are dominated by overoccupied gluon field configurations, which are described by the color glass condensate (CGC) effective theory~\cite{Gelis:2010nm}. In the McLerran--Venugopalan (MV) model~\cite{McLerran:1993ni,McLerran:1993ka}, because of their overoccupancy, the gluon fields of a nucleus can be described as classical fields sourced by random color charges. Subsequent to the collision, the glasma fields produced are obtained by solving the classical Yang--Mills equations with the initial conditions determined by a matching of the initial classical fields of the two incoming nuclei on the light cone~\cite{Kovner:1995ja,Kovner:1995ts,Gyulassy:1997vt}. Due to the strong Lorentz contraction of the field strengths of the high-energy nuclei in the beam direction, the initial evolution of the glasma fields can be computed non-perturbatively on a transverse lattice~\cite{Krasnitz:1998ns,Krasnitz:1999wc,Lappi:2003bi,Lappi:2006hq}. 

The IP-Glasma model~\cite{Schenke:2012wb,Schenke:2012hg} combines the numerical real-time lattice framework introduced in \cite{Krasnitz:1998ns} with the impact-parameter-dependent saturation model (IP-Sat)~\cite{Kowalski:2003hm}, whose parameters are fixed by deep inelastic scattering data from HERA~\cite{Rezaeian:2012ji}. For every event, IP-Glasma samples the positions of the nucleons, determines the local saturation scale from IP-Sat, samples the color charges, computes Wilson lines encoding the information of the nuclear small-$x$ structure, and evolves the color fields in the forward light cone after the nucleus--nucleus collision. The energy density, flow velocity and shear-stress tensor obtained from their energy-momentum tensor by Landau matching can be used to start the hydrodynamic stage. Coupled to the MUSIC hydrodynamics code~\cite{Schenke:2010nt}, it described the anisotropic flow measured in heavy-ion collisions at RHIC and the LHC~\cite{Gale:2012rq}, also with a hadronic afterburner in the IP-Glasma+MUSIC+UrQMD framework~\cite{Schenke:2020mbo} (see also~\cite{McDonald:2016vlt}). Other codes model the initial state with Monte Carlo Glauber models~\cite{Loizides:2017ack,Shen:2022oyg}, with the parametric TRENTo model~\cite{Moreland:2014oya}, or with collinear factorization or saturation-based calculations such as EKRT~\cite{Niemi:2015qia,Kuha:2024kmq} and McDIPPER~\cite{Garcia-Montero:2023gex}, respectively. 

The IP-Glasma model has since been extended in several directions. Fluctuations of the proton's shape, constrained by diffractive \jpsi{} production in DIS~\cite{Mantysaari:2016ykx,Mantysaari:2016jaz,Mantysaari:2022ffw}, are modeled by sub-nucleonic hot spots and play an important role for collective flow in small systems~\cite{Mantysaari:2017cni,Schenke:2020mbo}. The energy dependence of the initial state can be 
modeled following 
the JIMWLK renormalization group equation~\cite{Jalilian-Marian:1997qno,Jalilian-Marian:1997jhx,Weigert:2000gi,Iancu:2000hn,Ferreiro:2001qy}, which evolves the Wilson lines of both nuclei in Bjorken $x$ before the collision~\cite{Mantysaari:2018zdd,Mantysaari:2025tcg} and has been implemented in IP-Glasma in Refs.~\cite{Schenke:2016ksl, Mantysaari:2025kls}. The same Wilson lines also serve as input for calculations of perturbative scattering processes, such as proton and nuclear structure functions~\cite{Mantysaari:2018zdd} and exclusive vector-meson production off protons and nuclei~\cite{Mantysaari:2022sux,Mantysaari:2022ffw,Mantysaari:2025ltq,Mantysaari:2026dps,Mantysaari:2026vgx}.

The IP-Glasma code has been publicly available for many years and is used as the initial stage of heavy-ion simulations by several groups. However, most of the physics papers noted above have not discussed in detail the lattice implementation of the relevant continuum equations. In this paper, we will present version 2.0 of the IP-Glasma code and describe, for each stage of the calculation, the details of the implementation of the framework.

Version 2.0  restructures the code into modular classes with a faster lattice layout and adds support for acceleration on graphics processing units (GPUs). Furthermore, it now checks the input strictly, can reproduce CPU runs bit for bit under the fixed-build and FFT-plan conditions of Section~\ref{sec:random}, and comes with unit tests, continuous integration and documentation of all inputs and outputs. 

The code is available at \url{https://github.com/schenke/ipglasma} under the GNU General Public License, version 3 or later, and its documentation at \url{https://schenke.github.io/ipglasma/}. This paper describes release 2.0.0 (git tag \texttt{2.0.0}, commit \texttt{e291911}), which is archived on Zenodo~\cite{IPGlasma:2.0.0}. Users of version 2.0 are asked to cite this paper together with the original IP-Glasma papers~\cite{Schenke:2012wb,Schenke:2012hg}.

\begin{figure}[t]
\centering
\begin{tikzpicture}[
    node distance=3.5mm,
    stage/.style={draw, rounded corners, align=flush center, font=\small,
                  text width=0.62\linewidth, minimum height=8mm,
                  fill=scipostdeepblue!6},
    optional/.style={stage, dashed, fill=white},
    arrow/.style={-{Latex[length=2mm]}, thick},
    secref/.style={font=\small, anchor=west, text=scipostdeepblue}]
  \node[stage] (geo) {Nucleon positions and sub-nucleon structure\\[-1pt]
    {\footnotesize nucleon thickness $T_p(\xt)$, impact parameter}};
  \node[stage, below=of geo] (ipsat) {IP-Sat: saturation scale\\[-1pt]
    {\footnotesize $Q_s^2(\xt, x) \to g^2\mu(\xt)$}};
  \node[stage, below=of ipsat] (wl) {Color charges and Wilson lines\\[-1pt]
    {\footnotesize $\rho^a \to V_{A}(\xt), V_{B}(\xt)$}};
  \node[optional, below=of wl] (jimwlk) {JIMWLK evolution in $x$ (optional)\\[-1pt]
    {\footnotesize $V(\xt)$ at $x_0 \to V(\xt)$ at $x$}};
  \node[stage, below=of jimwlk] (flc) {Collision: fields in the forward light cone\\[-1pt]
    {\footnotesize $U_i$, $E^{\eta_s}$ at $\tau = 0^+$}};
  \node[stage, below=of flc] (cym) {Classical Yang--Mills evolution\\[-1pt]
    {\footnotesize $U_i, E^i, \phi, \pi$ up to $\tau_\text{max}$}};
  \node[stage, below=of cym] (obs) {Observables\\[-1pt]
    {\footnotesize $T^{\mu\nu}$; $\varepsilon$, $u^\mu$, $\pi^{\mu\nu}$ for hydrodynamics; eccentricities; gluon and hadron spectra}};
  \foreach \a/\b in {geo/ipsat, ipsat/wl, wl/jimwlk, jimwlk/flc, flc/cym, cym/obs}
    \draw[arrow] (\a) -- (\b);
  \node[secref] at (geo.east) {~Sec.~\ref{sec:geometry}};
  \node[secref] at (ipsat.east) {~Sec.~\ref{sec:ipsat}};
  \node[secref] at (wl.east) {~Sec.~\ref{sec:wilsonlines}};
  \node[secref] at (jimwlk.east) {~Sec.~\ref{sec:jimwlk}};
  \node[secref] at (flc.east) {~Sec.~\ref{sec:collision}};
  \node[secref] at (cym.east) {~Sec.~\ref{sec:evolution}};
  \node[secref] at (obs.east) {~Sec.~\ref{sec:observables}};
\end{tikzpicture}
\caption{Stages of an IP-Glasma event and the sections that describe them. The JIMWLK evolution is optional. It is also possible to use Wilson lines read from files. The conventions for notation are described in Sec.~\ref{sec:conventions}.}
\label{fig:pipeline}
\end{figure}
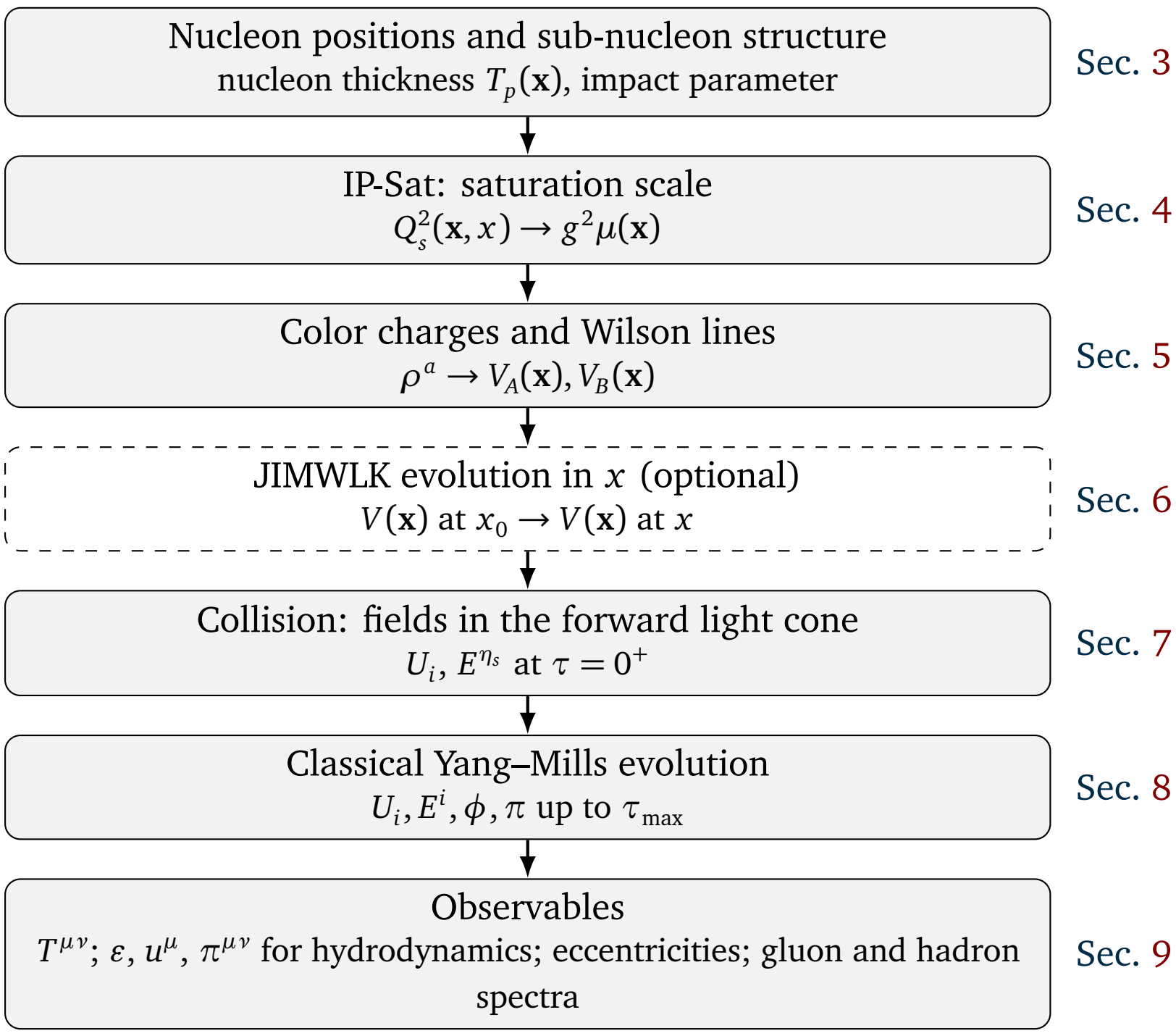

Figure~\ref{fig:pipeline} shows the stages of an IP-Glasma event and where they are described in this paper. Section~\ref{sec:conventions} introduces our conventions and the lattice. Section~\ref{sec:geometry} describes the sampling of the nuclear geometry and the nucleon substructure, Section~\ref{sec:ipsat} the determination of the color-charge densities from IP-Sat, and Section~\ref{sec:wilsonlines} the computation of the Wilson lines. Section~\ref{sec:jimwlk} covers their JIMWLK evolution, Section~\ref{sec:collision} the fields in the forward light cone after the collision, and Section~\ref{sec:evolution} their classical Yang--Mills evolution. The observables computed from the evolved fields are described in Section~\ref{sec:observables}. Section~\ref{sec:code} describes the structure and usage of the code, and Section~\ref{sec:validation} its validation and performance. We summarize in Section~\ref{sec:summary}.

\section{Conventions and lattice setup}
\label{sec:conventions}

\paragraph{Input parameters.}
The parameters of a run are given in a text file, by default \texttt{input}, with one parameter per line (Section~\ref{sec:input}). In this paper, the input parameter that controls a feature is written as \texttt{parameter value}, e.g.\ \texttt{useNucleus 0}, or by its name alone, e.g.\ \texttt{g}.

\paragraph{Coordinates.}
The two nuclei move along the $z$ axis at nearly the speed of light. We use light-cone coordinates $x^\pm = (t \pm z)/\sqrt{2}$ for the incoming nuclei and, in the forward light cone after the collision, the Milne coordinates
\begin{equation}
  \tau = \sqrt{t^2 - z^2} = \sqrt{2 x^+ x^-}\,, \qquad
  \eta_s = \frac{1}{2} \ln\frac{x^+}{x^-}\,, \qquad
  \xt = (x, y)\,,
\end{equation}
with the metric $g_{\mu\nu} = \mathrm{diag}(1, -1, -1, -\tau^2)$ in the order $(\tau, x, y, \eta_s)$. The gluon fields after the collision are taken to be boost invariant, i.e.\ independent of $\eta_s$, so the calculation is two-dimensional in the transverse plane, and we work in the temporal gauge $A^\tau = 0$.

\paragraph{Color.}
The code is written for SU(3). The generators of the fundamental representation are $t^a = \lambda^a/2$, $a = 1, \dots, 8$, with the Gell-Mann matrices $\lambda^a$, normalized as
\begin{equation}
  \Tr\left(t^a t^b\right) = \frac{1}{2}\delta^{ab}\,, \qquad
  [t^a, t^b] = i f^{abc} t^c\,, \qquad
  \{t^a, t^b\} = \frac{1}{3}\delta^{ab}\, \mathbb{1} + d^{abc} t^c\,.
\end{equation}
An element of the Lie algebra, $\alpha = \alpha^a t^a$, is stored as a Hermitian, traceless $3\times3$ matrix, and an element of the group as a unitary $3\times3$ matrix with unit determinant. Table~\ref{tab:classes} in Section~\ref{sec:code} lists the classes that implement these objects and the steps of the following sections.

\paragraph{Coupling.}
The coupling $g$ is an input parameter (\texttt{g}); with a fixed coupling, $\as = g^2/(4\pi)$. It does not enter the Wilson lines of the incoming nuclei, which depend on the color charges only through $g^2\mu = Q_s/c$ with $c$ = \texttt{QsMuRatio} (Sections~\ref{sec:ipsat} and~\ref{sec:wilsonlines}). The gauge fields obtained from the Wilson lines are proportional to $1/g$, so at fixed Wilson lines the energy density and the gluon number of the evolved fields scale as $1/g^2$. The code uses this to rescale its outputs to a running coupling (Section~\ref{sec:observables}).

\paragraph{Units.}
Input parameters are given in physical units: lengths and proper times in fm, momenta and masses in GeV. The lattice calculation uses lattice units, in which lengths are measured in units of the lattice spacing $a$ and momenta in units of $1/a$. Physical quantities are converted with $a$ and $\hbar c = 0.1973269718$~$\mathrm{GeV}\cdot\mathrm{fm}$; for example, a momentum $k$ in GeV corresponds to $k a/\hbar c$ in lattice units. Unless conversion factors are shown explicitly, analytic formulas use natural units, $\hbar=c=1$.

\paragraph{Transverse lattice.}
The transverse plane is discretized on a square lattice of $N \times N$ sites (input \texttt{size}) with side length $L$ (input \texttt{L}, in fm) and lattice spacing $a = L/N$. Site $(i, j)$, with $i, j = 0, \dots, N-1$, sits at
\begin{equation}
  \mathbf{x}_{ij} = \left(-\frac{L}{2} + a\, i\,,\; -\frac{L}{2} + a\, j\right),
  \label{eq:sites}
\end{equation}
so the origin is the site $(N/2, N/2)$ and the lattice covers $[-L/2, L/2 - a]$ in both directions. $N$ has to be even (see below). All per-site fields are stored as contiguous arrays with the site index $N i + j$, and each SU(3) matrix as nine complex numbers in row-major order.

The gauge fields live on the lattice in the usual way. The link variable $U_i(\mathbf{x}) \in \mathrm{SU}(3)$, $i = x, y$, is the parallel transporter on the link from $\mathbf{x}$ to $\mathbf{x} + a\hat{\imath}$, where $\hat\imath$ is the unit vector in direction $i$. The transverse electric field $E^i(\mathbf{x})$ is associated with the same link and transforms at its start: under a gauge transformation $\Omega$, $U_i(\mathbf{x}) \to \Omega(\mathbf{x})\, U_i(\mathbf{x})\, \Omega^\dagger(\mathbf{x} + a\hat\imath)$ and $E^i(\mathbf{x}) \to \Omega(\mathbf{x})\, E^i(\mathbf{x})\, \Omega^\dagger(\mathbf{x})$. The longitudinal gauge field $\phi = A_{\eta_s}$, its conjugate momentum $\pi$ (the longitudinal electric field), and the Wilson lines of the incoming nuclei are defined at the sites. In terms of the continuum gauge fields, $U_i = e^{i g a A_i}$, $E^i = \tau\, \partial_\tau A_i$ and $\pi = \tau^{-1} \partial_\tau A_{\eta_s}$. In lattice units, the code stores $E^i$ divided by $g$, so that $E^i_\text{cont} = g E^i_\text{lat}$, while $\phi$ and $\pi$ carry no factor of $g$. The smallest closed loop is the plaquette
\begin{equation}
  U_\square(\mathbf{x}) = U_x(\mathbf{x})\, U_y(\mathbf{x} + a\hat{x})\, U_x^\dagger(\mathbf{x} + a\hat{y})\, U_y^\dagger(\mathbf{x})\,.
  \label{eq:plaquette}
\end{equation}
Section~\ref{sec:evolution} gives the equations of motion of these fields, and Section~\ref{sec:observables} the placement of the observables built from them.

\paragraph{Fourier transforms and lattice momenta.}
Several steps are solved in momentum space: the Poisson equation for the color fields of the nuclei (Section~\ref{sec:wilsonlines}), the convolutions of the JIMWLK evolution (Section~\ref{sec:jimwlk}), the Coulomb gauge fixing, and the gluon spectra (Section~\ref{sec:observables}). They use the discrete Fourier transform
\begin{equation}
  \tilde f(\mathbf{k}) = \sum_{\mathbf{x}} e^{-i \mathbf{k}\cdot\mathbf{x}} f(\mathbf{x})\,, \qquad
  f(\mathbf{x}) = \frac{1}{N^2} \sum_{\mathbf{k}} e^{i \mathbf{k}\cdot\mathbf{x}} \tilde f(\mathbf{k})\,,
  \label{eq:fourier}
\end{equation}
computed with FFTW~\cite{Frigo:2005zln}, on the momenta
\begin{equation}
  \mathbf{k} = \frac{2\pi}{L} \left(m_x - \frac{N}{2}\,,\; m_y - \frac{N}{2}\right), \qquad m_x, m_y = 0, \dots, N-1\,.
\end{equation}
Like the positions, the momenta are stored centered, with $\mathbf{k} = 0$ at index $(N/2, N/2)$. FFTW expects the origin at index 0, and moving it to the center is a cyclic shift by $N/2$ in both directions. For even $N$, this shift is equivalent to multiplying the input and the output of the transform by the checkerboard sign $(-1)^{i+j}$; the remaining phase, $e^{-i\pi N/2}$ per direction, gives $(-1)^N = 1$ on a square lattice. The code applies these signs while copying the data to and from the FFTW buffers, so no reordering is needed; this is why $N$ has to be even. Only the transform of the JIMWLK kernel (Section~\ref{sec:jimwlk}), made once per event, still swaps the quadrants explicitly.

The momenta $\mathbf{k}$ are those of the Fourier transform, but the operator that appears in the lattice equations is the discrete Laplacian, $\nabla^2_\text{lat} f(\mathbf{x}) = \sum_i [f(\mathbf{x} + a\hat\imath) + f(\mathbf{x} - a\hat\imath) - 2 f(\mathbf{x})]/a^2$. Its eigenvalues on the plane waves are $-\tilde k^2$ with the lattice momentum
\begin{equation}
  \tilde k^2 = \frac{4}{a^2} \left[\sin^2\left(\frac{k_x a}{2}\right) + \sin^2\left(\frac{k_y a}{2}\right)\right],
  \label{eq:latticemomentum}
\end{equation}
which agrees with $\mathbf{k}^2$ only for $|k_i| a \ll 1$ and reaches $8/a^2$ at the corner of the Brillouin zone, $k_x = k_y = \pi/a$, where the continuum value would be $\mathbf{k}^2 = 2\pi^2/a^2$. Wherever the code divides by a squared momentum or uses a dispersion relation, it uses $\tilde k^2$, so that the momentum-space operation is the exact inverse of the discrete Laplacian used in the rest of the calculation.

\paragraph{Boundary conditions.}
The steps computed with Fourier transforms, the Poisson equation of the Wilson lines, the JIMWLK evolution, the Coulomb gauge fixing and the gluon spectrum, are always periodic in both transverse directions. The other steps, the matching at the collision, the Yang--Mills evolution and the energy-momentum tensor (Sections~\ref{sec:collision}--\ref{sec:observables}), use neighbor tables that depend on the initial state:
\begin{itemize}
  \item \emph{Nuclei} (\texttt{useNucleus 1}). The nuclei, moved apart by the impact parameter (Section~\ref{sec:collision}), are not periodic, so the neighbor tables end at the edges of the lattice (clamped edges): the neighbor of a site in the outward direction is the site itself. Fields therefore cannot propagate around the lattice, but the fields at the edges are not physical, and quantities whose stencils would reach beyond the edges are set to zero or left out there (Sections~\ref{sec:collision}--\ref{sec:observables}). Neither clamped nor periodic edges are physical for nuclei. The lattice must therefore be large enough that the fields vanish near its edges: wide enough to contain the nuclei and the Coulomb tails of their color charges (which reach several $1/\tilde{m}$ and would otherwise reappear at the opposite edge through the periodic Fourier transforms, Section~\ref{sec:wilsonlines}), and long enough to accommodate the spread of the fields by the evolution at the speed of light, $\tau_\text{max}$.
  \item \emph{Constant color-charge density} (\texttt{useNucleus 0}, see Section~\ref{sec:ipsat}). In this case the constant color-charge density extends to the edges and describes an infinite target. The neighbor tables wrap around, so all steps are periodic, the system is translation invariant, as on the periodic lattices of Refs.~\cite{Krasnitz:2001qu,Lappi:2003bi}, and observables are averaged over the whole lattice. Clamped edges would not work here: the links at the edges would be the identity (Section~\ref{sec:collision}), so the fields of the nuclei would not be pure gauges there, and the evolution would start from unphysical fields of first order in $g^2\mu$ along the edges, which spread inward at the speed of light. 
  
\end{itemize}

\section{Nuclear geometry and nucleon substructure}
\label{sec:geometry}

The color-charge density of a nucleus is determined by its thickness function $T_A(\xt)$ (density function $\rho(r)$ integrated over the longitudinal coordinate), normalized such that $\left\langle\int \dd[2]{\xt} T_A(\xt)\right\rangle=A$. The ensemble average is needed when the nucleon or hot-spot normalizations fluctuate. These normalization integrals use natural units; with coordinates in fm and thicknesses in GeV$^2$, the area measure includes a factor $1/(\hbar c)^2$. Typically $T_A(\xt)$ is the sum of the thicknesses of its nucleons. This section describes how the code samples the nucleon positions, the substructure of each nucleon, and the collision geometry, and computes the thickness functions. All lengths are in fm; the nucleon thickness functions are in GeV$^2$, with the widths $B$ in GeV$^{-2}$ and the distances converted with $\hbar c$.

\subsection{Nucleon positions}

Nucleon positions can be either sampled or read in from separately provided nucleon configuration files.

\paragraph{Sampling nucleon configurations.}
Without configuration files (\texttt{nucleonPositions\allowbreak FromFile 0}), the nucleons of a nucleus with $A > 2$ are sampled from the nuclear density profile. It is also possible to consider smooth nuclei (option \texttt{useSmoothNucleus 1}), in which case nucleon positions are not sampled, and instead a smooth nuclear thickness function is used.

Depending on the nucleus, the density profiles of Table~\ref{tab:profiles} are used.
\begin{table}[h]
\centering
\caption{Nuclear density profiles $\rho(r)$ with radius $R$, diffuseness $\tilde a$ and the parameter $w$, and the species that use them.}
\small
\begin{tabular}{lll}
  \hline
  Profile & $\rho(r) \propto$ & Species \\
  \hline
  3-parameter Fermi & $(1 + w r^2/R^2)/(1 + e^{(r-R)/\tilde a})$ & ${}^{16}$O, Ca ($w \neq 0$); \\
  & & ${}^{20}$Ne, ${}^{22}$Ne, Al, Ar, Fe, Cu, Ru, Zr, \\
  & & Xe, W, Pt, Au, Pb, U ($w = 0$, Woods--Saxon) \\
  3-parameter Gauss & $(1 + w r^2/R^2)/(1 + e^{(r^2-R^2)/\tilde a^2})$ & S \\
  harmonic oscillator & $(1 + w r^2/\tilde a^2)\, e^{-r^2/\tilde a^2}$ & C \\
  \hline
\end{tabular}
\label{tab:profiles}
\end{table}
The parameters are those of the nuclear charge densities determined in elastic electron scattering, as compiled in Ref.~\cite{DeVries:1987atn}, for ${}^{16}$O, ${}^{20}$Ne, ${}^{22}$Ne, ${}^{27}$Al, ${}^{32}$S, ${}^{40}$Ar, ${}^{40}$Ca, ${}^{56}$Fe, ${}^{63}$Cu, ${}^{184}$W and ${}^{238}$U, and for Pb those of ${}^{207}$Pb, which are commonly used for ${}^{208}$Pb~\cite{Alver:2008aq,Loizides:2014vua}. For C, they are the modified harmonic oscillator of ${}^{12}$C of Ref.~\cite{DeJager:1974liz}, and Pt is ${}^{196}$Pt with the two-parameter Fermi distribution from muonic atoms of Ref.~\cite{Fricke:1995zz} ($R = 6.547$~fm, and $\tilde a = 0.523$~fm from the skin thickness of 2.30~fm). Au has the parameters of Ref.~\cite{Schenke:2014tga}. As in other Monte Carlo Glauber codes~\cite{Alver:2008aq,Loizides:2014vua}, these charge densities are used for the distribution of the nucleon centers. The parameters of Ru and Zr~\cite{Deng:2016knn} and of Xe~\cite{Bally:2021qys} describe nucleon densities; those of Xe are a triaxial Woods--Saxon fit to the density of energy-density-functional calculations (see below).
For non-deformed nuclei, the radius of each nucleon is drawn by rejection
sampling: $r = r_\text{max} U^{1/3}$ with a uniform $U$, accepted with
probability $\rho(r)/\rho_\text{max}$, where $r_\text{max}$ is
$R + 10\tilde a$, $\sqrt{R^2 + 20 \tilde a^2}$ and $\sqrt{20}\, \tilde a$
for the three profiles of Table~\ref{tab:profiles}, respectively, and $\rho_\text{max} \geq \rho(r)$
for all $r \in [0, r_\text{max}]$. For deformed nuclei discussed  in more detail below, $r$ and $\cos\theta$ are drawn jointly
by rejection sampling with $r_\text{max} = R + 10\tilde a$ and the deformed
profile $\rho(r,\theta)$ as the acceptance probability, which is at most~1
since deformed nuclei require $w \leq 0$.

With the input parameter \texttt{useInputWSParams 1}, all nuclei with $A > 2$ become Woods--Saxon nuclei with the given radius, diffuseness and deformation; the neutrons can then be given a larger radius $R + \Delta R_{np}$ (\texttt{deltaRnp}) and diffuseness $\tilde a + \Delta a_{np}$ (\texttt{deltaAnp}) than the protons (a neutron skin): the $Z$ protons are sampled with $R$ and $\tilde a$, the $A - Z$ neutrons with the shifted values. The same parameters apply to both nuclei. 

${}^3$He and ${}^4$He have no built-in profile and need configuration files, or \texttt{useInputWSParams 1} if a Woods--Saxon parametrization is considered suitable in the given context.

\paragraph{Minimum distance.}
To mimic the short-range repulsion between nucleons, the nucleons can be kept at least $d_\text{min}$ (parameter \texttt{dMin}) apart. The code first draws all radii, sorts them, and then draws the directions one nucleon at a time, from the inside out. If a nucleon comes closer than $d_\text{min}$ to one placed before, only its direction is redrawn, up to 100 times, after which the last direction is kept. Since the radii are never redrawn, their sampled distribution is preserved before recentering, and only nucleons in the shell $|r_i-r_j|<d_\text{min}$ have to be checked. Finally, the nucleus is shifted so that its center of mass is at the origin. This shift changes the individual radii, so the distribution measured about the recentered origin is not exactly the original input profile. This does not matter for the simulation of an individual configuration but should be taken into account when averaging over initial profiles to recover the original density profile.

\paragraph{Deformed nuclei.}
For a deformed nucleus, the radius in the 3-parameter Fermi profile depends on the direction,
\begin{equation}
  R(\theta, \varphi) = R \left[1 + \beta_2 \left(\cos\gamma\, Y_{20}(\theta) + \sin\gamma\, Y^\text{r}_{22}(\theta,\varphi)\right) + \beta_3 Y_{30}(\theta,\varphi) + \beta_4 Y_{40}(\theta,\varphi)\right],
\end{equation}
with the real combination $Y^\text{r}_{22}(\theta,\varphi) = \sqrt{2}\, \mathrm{Re}\, Y_{22}(\theta,\varphi)$ and the triaxiality angle $\gamma$. Without triaxiality, $r$ and $\cos\theta$ are drawn together by rejection sampling, and the minimum distance is enforced by redrawing the azimuthal angle only. With \texttt{forceDMin 1}, a nucleon is instead redrawn completely until it is $d_\text{min}$ away from all others, and the run stops after 10\,000 failed draws; triaxial nuclei need this option to respect $d_\text{min}$. For uranium with $d_\text{min} = 0.9$~fm, 
\texttt{forceDMin 1} increases $\langle r^2\rangle^{1/2}$ by 
$\approx 0.1$~fm ($\approx 2\%$) relative to the unconstrained sampling. 
U, Xe, Au, Cu, Ru and O are deformed by default. The deformations of Au are those of Ref.~\cite{Schenke:2014tga}, the values of FRDM(1995)~\cite{Moller:1993ed} rounded, those of Cu are from FRDM(1995), and those of O from FRDM(2012)~\cite{Moller:2015fba}, including its octupole deformation $\beta_3 = -0.258$. For U, $\beta_2 = 0.28$~\cite{Heinz:2004ir,Masui:2009qk}, close to the value $0.286$ from the measured $B(E2)$~\cite{Raman:2001nnq}, and $\beta_4 = 0.093$~\cite{Moller:1993ed}; for Ru, $\beta_2 = 0.158$ is the value from $B(E2)$~\cite{Raman:2001nnq,Deng:2016knn}. Zr is spherical, as in Ref.~\cite{Schenke:2019ruo}, and so is Ar. The FRDM deformations describe the sharp surface of the calculated nuclear shape, and those from $B(E2)$ a uniformly charged rigid rotor with radius $1.2\,A^{1/3}$~fm; as deformations of the half-density radius of a Woods--Saxon profile, they are approximations~\cite{Shou:2014eya}. For ${}^{238}$U, a Woods--Saxon profile fitted to the nucleon density of energy-density-functional calculations needs $\beta_2 = 0.247$ and $\beta_4 = 0.081$ instead~\cite{Ryssens:2023fkv}, which can be set with \texttt{useInputWSParams 1}. Xe is triaxial: its parameters, $R = 5.601$~fm, $\tilde a = 0.492$~fm, $\beta_2 = 0.207$ and $\gamma = 26.93^\circ$, are a Woods--Saxon fit to the density of the energy-density-functional calculations of Ref.~\cite{Bally:2021qys} (see also Ref.~\cite{Bally:2022rhf}).

\paragraph{Light nuclei.}
A proton is a single nucleon at the origin. For a deuteron, the separation $r$ of the neutron and the proton is drawn from the Hulth\'en wave function~\cite{Miller:2007ri} $\psi(r) \propto (e^{-\alpha r} - e^{-\beta r})/r$ with $\alpha = 0.228$~fm$^{-1}$ and $\beta = 1.18$~fm$^{-1}$, i.e.\ from $r^2 |\psi|^2 \propto (e^{-\alpha r} - e^{-\beta r})^2$, by rejection sampling against $e^{-2\alpha r}$; the nucleons are placed at $\pm r/2$ along a random direction.

\paragraph{Nucleon configuration files.}
Alternatively, the nucleon positions are taken from configurations computed with nuclear-structure models (\texttt{nucleonPositionsFromFile 1}), which include the correlations between the nucleons. The default set of nucleon configurations can be downloaded by running the script \texttt{download\_nucleusTables.sh} in the directory \texttt{nucleusConfigurations}.
For some intermediate-size nuclei, multiple different sets of configurations are available, and can be selected by the parameter \texttt{lightNucleusOption}.
The script fetches a fixed commit of the configuration repository and checks the files against checksums, so that every download gives the same configurations. The configurations of Au and Pb are those of Ref.~\cite{Alvioli:2009ab}, which include nucleon--nucleon correlations, that of ${}^3$H is from Ref.~\cite{Carlson:1997qn}, and those of ${}^3$He and ${}^4$He are those provided with the PHOBOS Glauber Monte Carlo model~\cite{Loizides:2014vua}.
Table~\ref{tab:configfiles} lists the files and the value of \texttt{lightNucleusOption} that selects each of them.
\begin{table}[h]
\centering
\caption{Nucleon configuration files (\texttt{nucleonPositionsFromFile 1}) and the value of \texttt{lightNucleusOption} that selects each of them. Species with one file ignore the parameter; for the others, a value without a file is rejected when the input is read.}
\label{tab:configfiles}
\small
\begin{tabular}{ll}
  \hline
  Species & Configurations (\texttt{lightNucleusOption}) \\
  \hline
  d & AV18, one file per polarization (see below) \\
  ${}^3$He, ${}^3$H & ${}^3$He (0), ${}^3$H (1) \\
  ${}^4$He & one file \\
  ${}^{12}$C & VMC (0), alpha clusters (1) \\
  ${}^{16}$O & VMC (0), alpha clusters (1), PGCM clustered (2) and uniform (3), \\
  & NLEFT with positive (4) and negative (5) weights \\
  ${}^{20}$Ne & PGCM clustered (0 or 2) and uniform (3), \\
  & NLEFT with positive (4) and negative (5) weights \\
  ${}^{22}$Ne & NLEFT, one file \\
  ${}^{40}$Ar, ${}^{40}$Ca & VMC (0), NLEFT (4), both of Ar \\
  ${}^{196}$Au, ${}^{208}$Pb & one file each \\
  \hline
\end{tabular}
\end{table}

The configurations come from variational Monte Carlo (VMC)~\cite{Carlson:1997qn,Lim:2018huo}, from alpha-cluster models~\cite{Rybczynski:2017nrx,Bozek:2019wyr}, from the projected generator coordinate method (PGCM)~\cite{Giacalone:2024ixe,Giacalone:2024luz} with two sampling methods, clustered and uniform~\cite{Giacalone:2024luz}, and from nuclear lattice effective field theory (NLEFT)~\cite{Meissner:2014lgi,Elhatisari:2017eno}. For O and Ne, the NLEFT configurations come in two sets, with positive (option 4) and negative (option 5) weights; applications use only the configurations with positive weights~\cite{Mantysaari:2026dps}, which we recommend. For the deuteron, ${}^3$H and helium, the configurations are obtained with the Argonne v18 (AV18) two-nucleon potential~\cite{Wiringa:1994wb,ArgonneWFweb,Carlson:1997qn}.

For each nucleus of each event, one configuration is chosen at random, its protons and neutrons are assigned at random among its nucleons, and it is moved to its center of mass. Polarized deuterons discussed in Ref.~\cite{Mantysaari:2024xmy} use separate files for $J_z = 0$ and $J_z = \pm 1$. The polarization states of the projectile and the target are controlled by the parameters \texttt{polarizationProjectile}, \texttt{polarizationTarget}, \texttt{polarizationProjectileJz} and \texttt{polarizationTargetJz}.

\paragraph{Orientation.}
After its nucleons are placed, every nucleus is rotated. For unpolarized nuclei (\texttt{polarizationProjectile} and \texttt{polarizationTarget} set to \texttt{0}) a uniform random orientation is performed, using Euler angles in the $x$-$z$-$x$ convention with the first and last angles uniform and the second distributed as $\arccos(1 - 2U)$ where $U$ is again a random number sampled from $[0,1]$. Polarized nuclei are only rotated about the beam axis, or have their $z$ axis turned to the transverse $y$ direction. 

For tests, \texttt{nucleiToAverage} $n > 1$ can be used. It samples and orients $n$ nuclei independently and divides the thickness of every nucleon by $n$, which gives a smoother thickness with the same normalization. It is not allowed in collisions with a proton.

\subsection{Nucleon substructure}

The thickness function $T_p$ of each nucleon (shape controlled by the input parameter \texttt{nucleonModel}) is one of the following three models, all normalized to $\int \dd[2]{\bt} T_p(\bt) = 1$ on average. Typically, the nuclear thickness function $T_A(\xt)$ is the sum of the nucleon thickness functions.

\paragraph{(i) Gaussian nucleon.} (\texttt{nucleonModel gaussian})
A round or elongated Gaussian profile is used for each nucleon. The thickness function reads
\begin{equation}
  T_p(\mathbf{b}) = p \frac{\sqrt{1+\delta}}{2\pi B_G} \exp\left[-\frac{\mathbf{b}^2 + \delta\, (\mathbf{b}\cdot\hat{\mathbf{n}})^2}{2 B_G}\right],
\end{equation}
with the width $B_G$ (input parameter \texttt{BG}), the anisotropy $\delta > -1$ (\texttt{protonAnisotropy}) along a random direction $\hat{\mathbf{n}}$ for each nucleon, and the normalization $p$, which is $p=1$ if the $Q_s$ fluctuations described below are not included; the factor $\sqrt{1+\delta}$ keeps the normalization. The round Gaussian limit, $\delta=0$, has been used in published applications; $\delta\neq0$ adds an anisotropic extension.

\paragraph{(ii) Hot spots.} (\texttt{nucleonModel hotspots})
Following Refs.~\cite{Schlichting:2014ipa,Mantysaari:2016ykx,Mantysaari:2016jaz}, a nucleon can consist of $N_q$ Gaussian hot spots,
\begin{equation}
  T_p(\mathbf{b}) = \frac{1}{N_q} \sum_{i=1}^{N_q} \frac{p_i}{2\pi B_q} \exp\left[-\frac{(\mathbf{b} - \mathbf{b}_i)^2}{2 B_q}\right].
  \label{eq:hotspots}
\end{equation}
The number of hot spots is $\lfloor \bar N_q \rfloor$, plus one with the probability $\bar N_q - \lfloor \bar N_q \rfloor$, plus a Poisson number with mean given by the input parameter \texttt{NqFluc}, and at least one. Here $\bar N_q$ is the input parameter \texttt{Nq}. 
For example, \texttt{Nq 2} and \texttt{NqFluc 1} give on average 3 hot spots.

The hot-spot width $B_q$ is set by the parameter \texttt{BGq}; with \texttt{BGqVar 0}, all hot spots have exactly this width. With \texttt{BGqVar} $> 0$, it fluctuates from nucleon to nucleon, with the same width for all hot spots of a nucleon: $B_q = B_0 + X$, where $X$ is sampled from a log-normal distribution with mean \texttt{BGq} $-\, B_0$ and variance \texttt{BGqVar}, so that $B_q > B_0$, with the fixed $B_0 = 0.09$~GeV$^{-2}$; \texttt{BGq} must then be larger than $B_0$.

\begin{figure}[t]
\centering
\includegraphics[width=\linewidth]{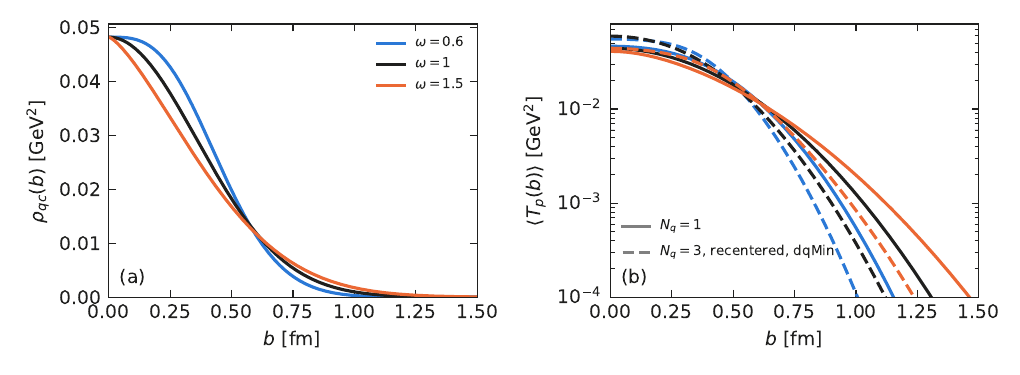}
\caption{Hot-spot nucleons with $B_{qc} = 3.3$~GeV$^{-2}$ and $B_q = 0.3$~GeV$^{-2}$. (a) Density of the hot-spot positions, $\rho_{qc}(b)$, without recentering and \texttt{dqMin}. (b) Mean nucleon thickness with a single hot spot ($N_q = 1$, solid lines), and for $N_q = 3$ hot spots with recentering and \texttt{dqMin} 0.2582~fm (dashed).}
\label{fig:omega}
\end{figure}

The hot-spot positions are drawn around the nucleon center. The following distributions describe the sampling before the minimum-distance procedure and optional recentering:
\begin{itemize}
  \item for $\omega = 1$ (input parameter \texttt{omega}), from a three-dimensional Gaussian with variance $B_{qc}$ (input parameter \texttt{BG}, as for the Gaussian nucleon) in each direction, so that the transverse positions have the distribution
  \begin{equation}
    P(\mathbf{b}_i) = \frac{1}{2\pi B_{qc}} \exp\left(-\frac{\mathbf{b}_i^2}{2 B_{qc}}\right)
    \label{eq:hotspotpositions}
  \end{equation}
  and $\langle \mathbf{b}_i^2 \rangle = 2 B_{qc}$ (the longitudinal coordinate enters only the minimum distance \texttt{dqMin} and the string junction discussed below);
  \item otherwise, in the transverse plane at a random angle and the distance
  \begin{equation}
    b_i = \sqrt{2 \omega v B_{qc}}\,, \qquad P(v) = \omega\, Q(1/\omega, v)\,, \quad 0 < v < \infty\,,
    \label{eq:hotspotomega}
  \end{equation}
  with the regularized upper incomplete gamma function $Q$. This gives $\langle \mathbf{b}_i^2 \rangle = (1 + \omega) B_{qc}$, with a flatter distribution for $\omega < 1$ and a more peaked one with longer tails for $\omega > 1$. The code draws $v$ without tabulation or cutoff, as the product of a uniform number in $(0, 1)$ and a Gamma-distributed number of shape $1/\omega + 1$, which has this density; the latter is drawn with the method of Marsaglia and Tsang~\cite{Marsaglia:2000}. The transverse density of the positions is then $\rho_{qc}(\mathbf{b}) = Q\big(1/\omega, \mathbf{b}^2/(2\omega B_{qc})\big)/(2\pi B_{qc})$, shown in Fig.~\ref{fig:omega}.
  This geometry has been studied, e.g., in Refs.~\cite{Lappi:2023frf,Rybczynski:2013mla}.
 
\end{itemize}
A minimum distance between the hot spots (\texttt{dqMin}) is enforced as for the nucleons, by redrawing directions only. At the end, if the input parameter \texttt{shiftConstituentQuark\allowbreak ProtonOrigin} is set to \texttt{1}, 
 the hot spots are shifted so that their center of mass is at the nucleon center.

The width $B_{qc}$ characterizes the distribution of the hot-spot centers; the transverse size of the full thickness also includes the hot-spot width $B_q$. For independent Gaussian centers ($\omega=1$), fixed $N_q$ and $B_q$,  without normalization fluctuations ($p_i=1$), and no minimum-distance constraint, the ensemble-averaged second moment is~\cite{Demirci:2022wuy}
\begin{equation*}
  \left\langle\int \dd[2]{\mathbf b} \mathbf b^2 T_p(\mathbf b)\right\rangle
  =\begin{cases}
    2B_q+2B_{qc}, & \text{without recentering},\\
    2B_q+2B_{qc}(1-1/N_q), & \text{with recentering}.
  \end{cases}
\end{equation*}
These expressions use natural units and do not apply unchanged to the string model below or to configurations with minimum-distance correlations.

\paragraph{(iii) Strings.}
The string model (\texttt{nucleonModel strings}) samples the positions $\mathbf{b}_i$ of exactly three \emph{valence quarks} as for the hot spots (\texttt{Nq} and \texttt{NqFluc} are not used), and connects them by strings that meet at the junction $\mathbf{J}$, the point with the smallest total distance to the three valence quarks (the Fermat point, computed in three dimensions, which matters only for $\omega = 1$, since for $\omega \neq 1$ the quarks lie in the transverse plane). If an angle of the triangle is at least $120^\circ$, $\mathbf{J}$ coincides with that vertex; otherwise, it lies inside the triangle.
Each of the three hot spots is then placed at a random point on its arm of the Y, $\mathbf{J} + t_i (\mathbf{b}_i - \mathbf{J})$, with $t_i \in (0, 1)$ drawn from the density $(k+1)\,t^k$ of the parameter $k > -1$ (\texttt{stringHotSpotPower}), as $t_i = u_i^{1/(k+1)}$ with $u_i$ uniform in $(0, 1)$. The default $k = 0$ places the hot spots uniformly along the arms; $k > 0$ moves them toward the valence quarks, with $\langle t_i \rangle = (k+1)/(k+2)$, and $-1 < k < 0$ toward the junction. This makes the nucleon smaller than with the hot-spot geometry described above with the same $B_{qc}$. Here $B_{qc}$ controls the sampling of the valence-quark positions, while $k$ controls the positions of the gluonic hot spots along the arms. Before recentering and minimum-distance constraints, the transverse RMS radius of the sampled valence-quark positions is $\sqrt{(1+\omega)B_{qc}}$ in natural units. The size of the full gluonic thickness also depends on $B_q$ and on the recentering prescription. A quantitative relation between $B_{qc}$ and the measured electromagnetic charge radius requires a specified model for the electromagnetic form factor. With the same seed, every $k$ gives the same valence quarks and junctions.

$T_p(\bt)$ is then that of Eq.~\eqref{eq:hotspots}, with the three hot spots at the transverse projections of these points. 
This distinguishes the model from the stringy proton of Ref.~\cite{Mantysaari:2016jaz}, in which the gluon density is spread along flux tubes from the quarks to the Fermat point of their triangle (see also Ref.~\cite{Xiang:2024zyu}).

\paragraph{Saturation scale fluctuations.} For all three models, event-by-event fluctuations in the saturation scale, which can be enabled by setting \texttt{smearQs 1}, are implemented following Ref.~\cite{Mantysaari:2016jaz} based on Ref.~\cite{McLerran:2015qxa}.
With $Q_s$ fluctuations, the normalization $p$ of each Gaussian nucleon, or $p_i$ of each hot spot~\eqref{eq:hotspots}, fluctuates independently with the log-normal distribution
\begin{equation}
  P(p) = \frac{1}{\sqrt{2\pi}\, \sigma\, p} \exp\left[-\frac{(\ln p + \sigma^2/2)^2}{2\sigma^2}\right],
  \label{eq:qsfluctuations}
\end{equation}
with the width $\sigma$ set by the input parameter \texttt{smearingWidth}; the mean $-\sigma^2/2$ of $\ln p$ keeps $\langle p \rangle = 1$. Fluctuations in the thickness function translate into fluctuations in the saturation scale, as the local saturation scale satisfies $Q_s^2(\xt) \sim T_A(\xt)$, see Section~\ref{sec:ipsat}. Without $Q_s$ fluctuations $p = 1$.

\paragraph{Posterior parameter sets.}
The physical parameters can also be taken from the posterior distribution of a Bayesian analysis, e.g.\ of exclusive vector-meson production~\cite{Mantysaari:2022ffw,Mantysaari:2025ltq}. The input parameter \texttt{posteriorFile} names a table of parameter sets, a text file with comma-separated values: one line names the columns by their input keys, and every following line is one set; comment lines starting with \texttt{\#} may precede the names. Only parameters of the physical model can be columns.
A column replaces the value given in the input file, with a warning. In each event, \texttt{posteriorSet} selects a set by its index (typical use case), or, with $-1$, draws one at random; an optional column \texttt{weight} gives the relative probabilities of the sets in this draw, e.g.\ for the weighted samples of a nested-sampling or sequential Monte Carlo analysis. 

A posterior file cannot be combined with reading Wilson lines from files (Section~\ref{sec:jimwlk}), whose geometry and color charges are fixed. The index of the set used in an event is written to \texttt{usedParameters<id>.dat}, which together with the posterior file gives the parameters of the event, and to the header of the geometry files of its Wilson lines, so that stored Wilson lines can be traced back to their parameter set.

Posterior distributions obtained in Refs.~\cite{Mantysaari:2022ffw,Mantysaari:2025ltq,Mantysaari:2026vgx} are shipped with the program; \texttt{tables/README.md} gives their sources and how they were made.
The files \texttt{posterior\_jpsi\_2202.01998\_Nq\_free.csv} and \texttt{posterior\_jpsi\_2202.01998\_Nq\_3.csv} in the \texttt{tables} folder describe the proton substructure fluctuations determined in Ref.~\cite{Mantysaari:2022ffw} with the number of hot spots free or fixed to $N_q=3$, respectively.
 The files \texttt{posterior\_jpsi\_<arXiv>\_K1.csv} and \texttt{posterior\_jpsi\_<arXiv>\_Kfactor.csv}, with \texttt{<arXiv>} = \texttt{2507.14087} or \texttt{2606.20362}, correspond to the global fits of Refs.~\cite{Mantysaari:2025ltq} and~\cite{Mantysaari:2026vgx}, the latter with the $\gamma$Pb data corrected for electromagnetic dissociation, with the overall normalization factor ($K$ factor) fixed to $K=1$ or considered as a free parameter.
 As $K$ is not a parameter of IP-Glasma, it is given for each set of the latter in a separate file, \texttt{posterior\_jpsi\_<arXiv>\_Kfactor\_K.csv}. Their 1000 sets are drawn from the weighted posterior samples of the fits, published in Refs.~\cite{mantysaari_2025_15880667,roch_2026_20696856}, with probabilities proportional to the weights, so that they are equally likely.
 In these six files, the first set (\texttt{posteriorSet 0}) is the maximum a posteriori parametrization, with weight 0, so that \texttt{posteriorSet -1} never draws it; the 1000 posterior samples follow, with weight 1. For the global fits, it is a sample of the posterior: the one with the smallest $\chi^2$/dof of 25 runs of the full model~\cite{Mantysaari:2025ltq} and the one with the largest likelihood~\cite{Mantysaari:2026vgx}, respectively.

All these fits used hot spots with $Q_s$ fluctuations, but their evolution prescriptions differ. The 2022 fit~\cite{Mantysaari:2022ffw} did not include JIMWLK evolution; its $x$ dependence came from the saturation scale of the IP-Sat parametrization. The global fits of Refs.~\cite{Mantysaari:2025ltq,Mantysaari:2026vgx} used JIMWLK evolution from $x=0.01$ with the square-root running coupling (Section~\ref{sec:jimwlk}). Their files also supply the fixed parameters of that evolution. To reproduce a fitted model, the input must select the corresponding geometry, fluctuation and evolution options; the posterior parameters alone do not specify interchangeable models.

\paragraph{Thickness on the lattice.}
The thicknesses of all nucleons are summed at the lattice sites without averaging over a cell. With $a$ in fm and $T$ in GeV$^2$, the dimensionless lattice normalization is $a^2\sum_{\mathbf x}T(\mathbf x)/(\hbar c)^2$. For a Gaussian hot spot of width $B_q$, Poisson summation gives the leading fractional error 
\begin{equation*}
  \epsilon_{\mathrm{axis}}\simeq
  2\exp\!\left[-\frac{2\pi^2 B_q(\hbar c)^2}{a^2}\right]
\end{equation*}
in each transverse direction; its sign depends on the position of the hot spot relative to the lattice sites. For $B_q=0.3$~GeV$^{-2}$ ($\sqrt{B_q}\,\hbar c=0.11$~fm), this error is approximately $2\times10^{-7}$ at $a=0.12$~fm. For the narrowest hot spots of the posterior tables provided with the code, $B_q=0.050$~GeV$^{-2}$ ($0.044$~fm) in the \jpsi{} tables, the per-direction error is $0.14$ at $a=0.12$~fm and $5\times10^{-5}$ at $a=0.06$~fm.
The two-dimensional normalization is the product of the two one-dimensional sums, so the leading maximum excess is $(1+\epsilon_{\mathrm{axis}})^2-1$, not $\epsilon_{\mathrm{axis}}$. Such narrow hot spots need correspondingly fine lattices; accurate normalization alone does not establish adequate resolution of their shape.

\subsection{Collision geometry}

\paragraph{Sampling a collision.}
The code draws the nuclei, the impact parameter and the reaction-plane angle together until they collide, before it builds the Wilson lines:
\begin{enumerate}
  \item It samples both nuclei and the impact parameter, $b \in [b_\text{min},
b_\text{max}]$ (\texttt{bMin}, \texttt{bMax}) with a probability density
$\propto b$ (\texttt{sampleBFromLinearDistribution 1}) or uniform in $b$
(\texttt{sampleBFromLinearDistribution 0}), and the reaction-plane angle
$\Psi_\text{RP}$ uniformly (or zero). $\mathbf{b}$ is replaced by the
closest lattice vector (Section~\ref{sec:collision}). Note that for minimum-bias collisions \texttt{sampleBFromLinearDistribution 1} should be used. Sampling uniformly in $b$ (\texttt{sampleBFromLinearDistribution 0}) can be used, e.g.\ to generate more comparable statistics across the impact-parameter range; observables must then be reweighted to the desired distribution, including the geometric factor $p(b)\propto b$ for minimum-bias sampling.

  \item It determines the wounded (participant) nucleons, their number $N_\text{part}$, and the number of binary nucleon--nucleon collisions $N_\text{coll}$. Two nucleons collide if their transverse distance $d$ is below $\sqrt{\sigma_{NN}/\pi}$ (with the inelastic nucleon--nucleon cross section $\sigma_{NN}$ = \texttt{sigmaNN} in mb), or, with \texttt{gaussianWounding 1}, with the probability $p(d) = G\, e^{-G \pi d^2/\sigma_{NN}}$ with $G = 0.92$ of GLISSANDO~\cite{Broniowski:2007nz,Amaldi:1979kd,Bialas:2006qf}; both integrate to $\sigma_{NN}$. A p+p event always counts as a collision. If fewer than two nucleons are wounded, or if their number differs from the requested one (\texttt{useFixedNpart}), the attempt is rejected.
  \item Only then does it sample the nucleon substructure and compute the color-charge densities (Section~\ref{sec:ipsat}), and apply the collision criteria on the lattice: there must be an overlap region, the lattice sites within $\sqrt{\sigma_{NN}/\pi}$ of a wounded nucleon of each nucleus, with a positive average $Q_s$, and, as a trigger on high multiplicities, $Q_{s,\min}^2 S_T = \frac{a^2}{(\hbar c)^2} \sum_{\mathbf{x}} \min(Q_{s,A}^2(\xt), Q_{s,B}^2(\xt))$ for $a$ in fm and $Q_s$ in GeV must exceed \texttt{minimumQs2ST}.
\end{enumerate}
Every configuration of the nuclei thus enters with its probability to collide, as in a Monte Carlo Glauber calculation, and the expensive lattice steps are only done for configurations that collide. With \texttt{sampleBFromLinearDistribution 1}, the fraction of accepted attempts therefore gives the cross section of the accepted events, $\sigma = \pi (b_\text{max}^2 - b_\text{min}^2)\, N_\text{ev}/N_\text{att}$, with $N_\text{att}$ the total number of attempts, which the code prints for every event. For $b_\text{min} = 0$ and a $b_\text{max}$ beyond which the nuclei cannot collide, this is the inelastic nucleus--nucleus cross section of the Glauber model; with \texttt{minimumQs2ST} $> 0$ or \texttt{useFixedNpart}, it is that of the selected events. The run stops with an error after 100\,000 attempts, or after 1000 attempts rejected on the lattice, e.g.\ for an impact-parameter range in which the nuclei cannot overlap. Nuclei whose Wilson lines are read from files (Section~\ref{sec:jimwlk}) keep their configuration, and only the impact parameter and the reaction-plane angle are redrawn.

\paragraph{Smooth nuclei.}
For tests, \texttt{useSmoothNucleus 1} replaces the nucleons by the smooth thickness of the density profile, $T_A(s) = A \int \dd{z} \rho(\sqrt{s^2 + z^2})$ normalized to $A$, without deformations or substructure; sites with $T_A < 0.001$~fm$^{-2}$ are set to zero before $T_A$ is converted to GeV$^2$, and the event has $N_\text{part} = N_\text{coll} = 2$. The code tabulates it on 101 points between 0 and 24~fm, integrated with the adaptive CQUAD rule of the GNU Scientific Library (GSL)~\cite{Galassi:2009} to a relative precision of $10^{-6}$, and interpolates with cubic polynomials. For the deuteron, the Hulth\'en density refers to the neutron--proton separation $r = 2s$, where $s$ is the distance of each nucleon from the center.

\section{From IP-Sat to color-charge densities}
\label{sec:ipsat}

The impact-parameter-dependent saturation (IP-Sat) model~\cite{Kowalski:2003hm} gives the scattering amplitude of a color dipole of size $r = |\mathbf{r}|$ off a proton at impact parameter $\mathbf{b}$ as
\begin{equation}
  \mathcal{N}(x, r, \mathbf{b}) = 1 - \exp\left[-\frac{\pi^2}{2 N_c}\, r^2\, \as(\mu_r^2)\, x g(x, \mu_r^2)\, T_p(\mathbf{b})\right], \qquad
  \mu_r^2 = \mu_0^2 + \frac{4}{r^2}\,,
  \label{eq:ipsat}
\end{equation}
where $N_c = 3$ is the number of colors, $x g(x, \mu_r^2)$ is the gluon distribution, evolved with leading-order DGLAP (without coupling to quarks) from $x g(x, \mu_0^2) = A_g x^{-\lambda_g} (1-x)^{5.6}$, and $T_p(\mathbf{b})$ is the transverse density profile of the proton, normalized to one on ensemble average when the normalization fluctuations are included (Eq.~\eqref{eq:hotspots} with substructure included). The parameters $\mu_0$, $A_g$, $\lambda_g$ are fixed by fits to HERA data using a Gaussian proton without substructure; we use the first parameter set of Table~1 of Ref.~\cite{Rezaeian:2012ji}: $\mu_0^2 = 1.51$~GeV$^2$, $A_g = 2.308$ and $\lambda_g = 0.058$ (the fit with $m_c = 1.27$~GeV). The coupling $\as$ is the one-loop running coupling with $N_f = 3$ and $\as(M_Z) = 0.113$ ($\Lambda_\mathrm{QCD} = 0.189$~GeV), whereas the fit used $N_f = 4$ and $\Lambda_\mathrm{QCD} = 0.156$~GeV, which corresponds to $\as(M_Z) = 0.118$. With the coupling of the fit, $Q_s^2$ of the table below would change by $-8\%$ to $+1\%$, by $-2\%$ in the median.
We keep this coupling since the tabulated saturation scale computed with it (see below) is the one distributed with the code previously and used in earlier IP-Glasma calculations, so that results obtained with version 2.0 remain directly comparable to them.

\paragraph{Thickness of a nucleus.}
IP-Glasma applies Eq.~\eqref{eq:ipsat} locally in the transverse plane of each nucleus, with the proton profile replaced by the summed thickness of the nucleons of that nucleus,
\begin{equation}
  T_{A}(\xt) = \frac{1}{n} \sum_{i \in A} T_{p,i}(\xt - \mathbf{x}_{\perp,i})\,,
  \label{eq:TA}
\end{equation}
and likewise $T_B$ for the target. Here $\mathbf{x}_{\perp,i}$ are the transverse positions of the nucleons and $T_{p,i}$ their thickness functions, which include the sub-nucleon structure (Section~\ref{sec:geometry}); $n$ is the number of nuclei averaged over (\texttt{nucleiToAverage}, normally 1). The thicknesses are evaluated at the lattice sites, Eq.~\eqref{eq:sites}, in GeV$^2$, with the distances converted from fm with $\hbar c$. The obtained thickness function is then used in Eq.~\eqref{eq:ipsat} (instead of $T_p(\bt)$) to evaluate the local saturation scale. First, the fundamental saturation scale $Q_{s,F}$ is solved from
\begin{equation}
    \mathcal{N}(x, r_s, \mathbf{b}) = 1-e^{-1/2}\,, \qquad r_s^2 = 2/Q_{s,F}^2\,.
\end{equation}
Then, the corresponding adjoint-representation saturation scale is obtained by applying the Casimir scaling
\begin{equation}
  Q_s^2 = \frac{C_A}{C_F}\, Q_{s,F}^2 = \frac{9}{4}\, Q_{s,F}^2\,,
  \label{eq:qsadj}
\end{equation}
which approximates the saturation scale of an adjoint dipole.
This $Q_s^2$ is the one in the table discussed in the next paragraph, and also in Eqs.~\eqref{eq:fluctx} and~\eqref{eq:g2mu}  below. For each nucleus, it is a function of the transverse coordinate, through its own thickness, and of the momentum fraction $x$: $Q_{s,A}^2(\xt) = Q_s^2(T_A(\xt), x_A)$.

\paragraph{Tabulated saturation scale.}
Solving Eq.~\eqref{eq:ipsat} with the DGLAP-evolved gluon distribution in every cell of every event would be expensive. The code instead reads the adjoint $Q_s^2(T, y)$ from a table (input \texttt{nucleusQsTableFileName}) as a function of the thickness $T$ and the rapidity $y = \ln(x_0/x)$, with $x_0 = 0.01$, the largest $x$ of the table. The table distributed with the code, \texttt{qs2Adj\_vs\_Tp\_vs\_Y\_240.in}, has 240 values of $T$, logarithmically spaced by a factor $10^{1/40}$ from $10^{-4}$ to $94.4$~GeV$^2$, and 44 values of $y$ from 0 to 10.75 in steps of 0.25, i.e.\ $2 \times 10^{-7} \lesssim x \leq 0.01$. 

For every $T$ and $x$ of the table, the fundamental saturation scale is found from Eq.~\eqref{eq:ipsat} with $T_p(\mathbf{b})$ replaced by $T$, and the table stores $Q_s^2 = \frac{9}{4} Q_{s,F}^2$, Eq.~\eqref{eq:qsadj} (hence ``Adj'' in its name). The gluon distribution is evolved with leading-order DGLAP for the gluon alone, with the full splitting function $P_{gg}$ and the coupling given below Eq.~\eqref{eq:ipsat}. The distributed table was generated with the code of one of us (P.T.), which uses the DGLAP library of F.~Gelis based on the Laguerre-expansion method of Ref.~\cite{Schoeffel:1998tz}; its first 200 values of $T$ are those of the earlier table distributed with the code.

The repository also contains a standalone generator of the table, \texttt{utilities/qs\_table/} (C++17, no external libraries, built separately from IP-Glasma). It is an independent reimplementation that solves the same leading-order evolution in closed form in Mellin space and inverts it numerically along a contour in the complex plane~\cite{Vogt:2004ns}, so that no intermediate table of the gluon distribution is needed. With its default parameters it reproduces every entry of the distributed table with a relative difference in $Q_s^2$ of at most $5.1\times10^{-4}$ (median $4\times10^{-5}$), mostly from the root finding of the original calculation. All parameters (fit, coupling, grid) can be changed, and each generated table is written with a file of the parameters that reproduces it. IP-Glasma itself reads only the $240\times44$ grid described above.

Between the tabulated points, $Q_s^2$ is interpolated linearly in $T$ and in $y$. At the edges of the table the code proceeds as follows:
\begin{itemize}
  \item Below the smallest tabulated thickness, $T < 10^{-4}$~GeV$^2$, the saturation scale is set to zero, so the cell carries no color charge. This sets the transverse extent of the color charges of a nucleus. At the smallest tabulated thickness and $y=0$, $Q_s\approx0.04$~GeV, well below the infrared regulator of the Wilson lines (Section~\ref{sec:wilsonlines}), so the step at this edge is small.
  \item Above the largest tabulated thickness, the value at $T = 94.4$~GeV$^2$ is used, with a warning.
  \item Above the largest tabulated rapidity, $y > 10.75$, the value at $y = 10.75$ is used, with a warning.
  \item A fixed $x$ above $0.01$ ($y < 0$) is rejected when the input is read. With fluctuating $x$, larger values of $x$ are handled by an extrapolation, see below.
\end{itemize}

\paragraph{Choice of $x$.}
The code offers three ways to set the $x$ at which $Q_s$ is evaluated:
\begin{enumerate}
  \item \emph{Fixed $x$.} Each nucleus has one $x$ for the whole event, $x_A$ = \texttt{projectileX} and $x_B$ = \texttt{targetX}, both at most $0.01$.
  \item \emph{JIMWLK.} With \texttt{useJIMWLK 1}, $Q_s$ of both nuclei is evaluated at the starting point of the JIMWLK evolution, $x_0$ = \texttt{jimwlkInitialX} $\leq 0.01$, and the Wilson lines are then evolved to \texttt{projectileX} and \texttt{targetX} as described in Section~\ref{sec:jimwlk}.
  \item \emph{Fluctuating $x$.} With \texttt{useFluctuatingX 1}, 
 $x$ is determined locally in every cell by an effective scale prescription applied separately to each nucleus~\cite{Lappi:2011gu,Schenke:2013dpa}, using its own scaled saturation scale $\kappa_x Q_s$ and the specified rapidity $Y$:
  \begin{equation}
    x_{A,B}(\xt) = \frac{\kappa_x\, Q_{s,A,B}(\xt)}{\sqrt{s}}\, e^{\pm Y}, \qquad
    Q_{s,A,B}(\xt) = Q_s\big(T_{A,B}(\xt), x_{A,B}(\xt)\big)\,,
    \label{eq:fluctx}
  \end{equation}
  with $\kappa_x$ = \texttt{xQsFactor}, $\sqrt{s}$ = \texttt{sqrtS}, and $Y$ = \texttt{rapidity}, with the upper sign for the projectile. This is a model choice for the effective momentum fractions. Exact kinematics of one produced massless gluon would use the same transverse momentum in both expressions, whereas $Q_{s,A}$ and $Q_{s,B}$ generally differ. Thin regions (small $T$) of a nucleus, with a small $Q_s$, are thus probed at smaller $x$, where $Q_s$ grows, which reduces the difference between central and peripheral cells compared with a fixed $x$~\cite{Mantysaari:2024qmt}. Since $Q_s$ depends on $x$, Eq.~\eqref{eq:fluctx} is solved by a fixed-point iteration in $y$,
  \begin{equation}
    y^{(n+1)} = \ln\frac{0.01\, \sqrt{s}}{\kappa_x\, Q_s\big(T, y^{(n)}\big)\, e^{\pm Y}}\,, \qquad y^{(0)} = Y,
  \end{equation}
  which stops when $|y^{(n+1)} - y^{(n)}| < 10^{-3}$. For $x > 0.01$, outside the table, the saturation scale is extrapolated from $x = 0.01$ as
  \begin{equation}
    Q_s^2(T, x) = Q_s^2(T, x=0.01) \left(\frac{1-x}{1-0.01}\right)^{5.6} \left(\frac{0.01}{x}\right)^{0.2},
  \end{equation}
  with the large-$x$ behavior $(1-x)^{5.6}$ of the IP-Sat gluon distribution in the applied fit~\cite{Rezaeian:2012ji}; in this branch, $x$ is computed from the saturation scale of the previous iteration, starting from $Q_s = 1$~GeV. Since $Q_s$ vanishes at $x = 1$, the self-consistent $x$ lies below 1, and the solution is unique. The code finds the solution by bisection in $\ln x$ instead where the iteration jumps to $x \geq 1$ or does not converge in 1000 iterations (it oscillates for solutions above $x \approx 0.24$), and when $Y<0$ and the iteration satisfies its stopping criterion after the first step. That first step starts from $Q_s=1$~GeV, so this apparent convergence need not give a self-consistent solution. Fluctuating $x$ cannot be combined with the JIMWLK evolution, which needs one starting $x$ for the whole nucleus~\cite{Lappi:2011gu}.
\end{enumerate}

If \texttt{rapidity} is given as a pseudorapidity $\eta$ (\texttt{usePseudoRapidity 1}), it is first converted to a rapidity,
\begin{equation}
  Y = \frac{1}{2} \ln\frac{\sqrt{\cosh^2\eta + m_h^2/P^2} + \sinh\eta}{\sqrt{\cosh^2\eta + m_h^2/P^2} - \sinh\eta}\,, \qquad
  P = \left[0.13 + 0.32 \left(\frac{\sqrt{s}}{\mathrm{TeV}}\right)^{0.115}\right] \mathrm{GeV},
\end{equation}
for a particle of mass $m_h$ = \texttt{jacobianMass} and a typical transverse momentum $P$, Eq.~(16) of Ref.~\cite{Schenke:2013dpa}, which follows the parametrization of Ref.~\cite{Albacete:2012xq}. The same Jacobian converts the gluon and hadron spectra to pseudorapidity (Section~\ref{sec:observables}). 

\paragraph{Color-charge density.}
The saturation scale sets the color-charge density  of the MV model, $g^2\mu$, through
\begin{equation}
  g^2\mu_{A,B}(\xt) = \frac{Q_{s,A,B}(\xt)}{c}\,. 
  \label{eq:g2mu}
\end{equation}
Here $A$ and $B$ refer to the projectile and target nuclei. The constant $c$ is set by the parameter \texttt{QsMuRatio} and is the same for both nuclei. The ratio of the saturation scale to $g^2\mu$ is not universal and depends on the definition of $Q_s$~\cite{Lappi:2007ku} and on the other model parameters such as infrared regulators. Here $Q_s$ is the tabulated adjoint saturation scale of Eq.~\eqref{eq:qsadj}.
The default value used is $c = 0.643$, fixed by the normalization of exclusive \jpsi{} photoproduction at HERA with fluctuating proton shapes in Ref.~\cite{Mantysaari:2022sux} ($c = 0.638$ without shape fluctuations).
 The code stores $g^2\mu^2 = (g^2\mu)^2/g^2$ in each cell, in lattice units, i.e.\ multiplied by $a^2/(\hbar c)^2$; Section~\ref{sec:wilsonlines} shows that $g$ drops out again when the color charges are sampled.

In the case of infinite nuclei (\texttt{useNucleus 0}), the color-charge density is constant: $g^2\mu$ = \texttt{g2muGeV} in GeV. The lattice is then periodic as discussed in Sec.~\ref{sec:conventions}. 

\section{Wilson lines of the incoming nuclei}
\label{sec:wilsonlines}

In the MV model, a nucleus moving along $x^+$ is a thin sheet of random color charges extended in the longitudinal ($x^-$) direction. Introduce a nonnegative longitudinal profile $f(x^-)$ with $\int \dd{x^-} f(x^-)=1$, so that $g^2\mu(\xt)$ from Eq.~\eqref{eq:g2mu} remains the longitudinally integrated color-charge scale. The Gaussian source then has the correlator~\cite{Lappi:2007ku}
\begin{equation}
  \left\langle g\rho^a(\xt,x^-)\,g\rho^b(\mathbf y_\perp,y^-)\right\rangle
  =\left(g^2\mu(\xt)\right)^2 f(x^-)\,
  \delta^{ab}\,\delta^2(\xt-\mathbf y_\perp)\,\delta(x^--y^-),
  \label{eq:rhocorrelator_continuum}
\end{equation}
where $f$ carries the inverse-length dimension needed by the continuum source correlator. With this source convention, the covariant-gauge field satisfies $-\nabla_\perp^2 A^{+,a}=\rho^a$; its regulated form is $(-\nabla_\perp^2+\tilde m^2)A^{+,a}(x^-,\xt)=\rho^a(\xt,x^-)$. The Wilson line of this field is
\begin{equation}
  V(\xt)=\mathcal P\exp\left[-ig\int\dd{x^-} A^{+,a}(x^-,\xt)t^a\right].
  \label{eq:wilsonline_continuum}
\end{equation}
The infrared regulator $\tilde m$ removes the long-range Coulomb tails of the field of each color charge and mimics confinement on the nucleon scale. Its numerical value (in GeV) is set by the input parameter \texttt{m}.

\paragraph{Discretization.}
Following Ref.~\cite{Lappi:2007ku}, the code represents the longitudinal ordering by $N_y$ layers (input \texttt{Ny}) with equal integrated variance, $\int_{\text{layer }k}\dd{x^-} f(x^-)=1/N_y$. The integrated sources $\rho_k^a(\xt)=\int_{\text{layer }k}\dd{x^-} \rho^a(\xt,x^-)$, for $k=1,\ldots,N_y$, are Gaussian random variables with correlator
\begin{equation}
  \left\langle g\rho^a_k(\xt)\, g\rho^b_l(\mathbf{y}_\perp) \right\rangle
  = \frac{\left(g^2\mu(\xt)\right)^2}{N_y}\, \delta^{ab}\, \delta_{kl}\, \delta^2(\xt - \mathbf{y}_\perp)\,,
  \label{eq:rhorho_corrleator_Ny}
\end{equation}
with $g^2\mu$ from Eq.~\eqref{eq:g2mu}, the same in all layers. The variance per layer is $1/N_y$ of the total, and summing the layer correlator over $k$ and $l$ reproduces the longitudinally integrated form of Eq.~\eqref{eq:rhocorrelator_continuum}. The Wilson line is the ordered product
\begin{equation}
  V(\xt)
  = \exp\left(-i \Lambda^a_{N_y}(\xt)\, t^a\right) \cdots \exp\left(-i \Lambda^a_1(\xt)\, t^a\right),
  \label{eq:wilsonlinelattice}
\end{equation}
where $\Lambda_k^a=g\int_{\text{layer }k}\dd{x^-} A^{+,a}$ solves $(-\nabla_\perp^2+\tilde m^2)\Lambda_k^a=g\rho_k^a$ before the optional UV filtering described below, and each new layer multiplies from the left. This is the discretization of Eq.~\eqref{eq:wilsonline_continuum}; $N_y\to\infty$ is the continuum limit of the longitudinal ordering. In the non-Abelian case the layers do not commute, so Eq.~\eqref{eq:wilsonlinelattice} differs from a single exponential of the total charge and approaches the path-ordered result as $N_y\to\infty$~\cite{Lappi:2007ku}. The adequacy of a choice such as $N_y=50$ depends on the observable and the required accuracy; the dipole and observable-level convergence checks in Sections~\ref{sec:val:dipole} and~\ref{sec:val:numerical} should be used to assess it.

With $\delta^2(\xt - \mathbf{y}_\perp) \to \delta_{\mathbf{x}\mathbf{y}}/a^2$ on the lattice, the dimensionless lattice charge $\hat\rho^a_k(\mathbf{x}) = a^2 g\rho^a_k(\mathbf{x})$ has the correlator
\begin{equation}
  \langle \hat\rho^a_k(\mathbf{x})\, \hat\rho^b_l(\mathbf{y}) \rangle
  = \frac{(g^2\mu(\mathbf{x})\, a)^2}{N_y}\, \delta^{ab}\, \delta_{kl}\, \delta_{\mathbf{x}\mathbf{y}}\,.
  \label{eq:rhocorrelator}
\end{equation}
The Wilson lines are constructed layer by layer, repeating the following steps for $k = 1, \dots, N_y$ and accumulating the product~\eqref{eq:wilsonlinelattice}:
\begin{enumerate}
  \item Sample the color charges $\hat\rho^a_k(\mathbf{x}) = g^2\mu(\mathbf{x})\,a\,\xi^a_k(\mathbf{x})/\sqrt{N_y}$ with independent standard normal numbers $\xi^a_k(\mathbf{x})$, so that $\langle \hat\rho^a_k\,\hat\rho^b_l\rangle$ equals Eq.~\eqref{eq:rhocorrelator}. The prefactor is computed as $g\sqrt{g^2\mu^2/N_y}$ from the stored $g^2\mu^2$ (Section~\ref{sec:ipsat}), so $g$ cancels and the Wilson lines depend only on $Q_s/c$.
  \item Form the matrix-valued charge density $\rho_k(\mathbf{x}) = \hat\rho^a_k(\mathbf{x})\,t^a$.
  \item Fourier transform to momentum space: $\rho_k(\mathbf{x}) \to \tilde\rho_k(\mathbf{k})$.
  \item Solve the regulated Poisson equation in momentum space,
    \begin{equation}
      \tilde\Lambda_k(\mathbf{k}) = K(\mathbf{k})\,\tilde\rho_k(\mathbf{k})\,, \qquad
      K(\mathbf{k}) = \frac{e^{-|\tilde k|\,\ell_\text{UV}}}{(\tilde k\,a)^2 + (\tilde m\,a)^2}\,,
      \label{eq:poissonkernel}
    \end{equation}
    where $\tilde k$ is the lattice momentum of Eq.~\eqref{eq:latticemomentum}. We have furthermore introduced a UV damping factor $\ell_\text{UV}$ following Ref.~\cite{Mantysaari:2018zdd} that mimics the anomalous dimension in MV-model-based parametrizations~\cite{Albacete:2009fh}; $\ell_\text{UV}$ = \texttt{UVDamp} in GeV$^{-1}$, with the default $\ell_\text{UV} = 0$ disabling it.
  \item Transform back to position space: $\tilde\Lambda_k(\mathbf{k}) \to \Lambda_k(\mathbf{x})$.
  \item Multiply the Wilson line from the left: $V(\mathbf{x}) \leftarrow \exp(-i\Lambda_k(\mathbf{x}))\cdot V(\mathbf{x})$.
\end{enumerate}
The Fourier transforms are computed using FFT. The kernel $K(\mathbf{k})$ depends only on the momentum and the inputs, so it is computed once per event and reused for all layers of both nuclei. The eight color components of a layer are transformed in one batched call. The Fourier transforms make this step periodic (see discussion in Sec.~\ref{sec:conventions}), so the Coulomb tails $\propto e^{-\tilde m r}$ of charges near one edge would reappear at the opposite edge; the lattice has to be large compared with $1/\tilde m$ ($0.5$~fm for $\tilde m = 0.4$~GeV) plus the size of the nucleus.

\paragraph{Details of the momentum-space kernel.}
Three details of Eq.~\eqref{eq:poissonkernel} matter in practice:
\begin{itemize}
  \item \emph{Lattice momentum.} The kernel uses $\tilde k^2$ of Eq.~\eqref{eq:latticemomentum}. For $\ell_\text{UV}=0$, it exactly inverts the discrete regulated Poisson operator on the retained modes, $(-\nabla^2_\text{lat}+\tilde m^2)\Lambda_k=\hat\rho_k/a^2$. If the zero mode is removed, the right-hand side must be replaced by its zero-mode-projected form. For $\ell_\text{UV}>0$, the right-hand side is additionally filtered by the multiplier $e^{-|\tilde k|\ell_\text{UV}}$; it is no longer the original unsmoothed charge. With $\mathbf{k}^2$, the high-momentum modes, which carry most of the fluctuations of the local Gaussian charges, would be suppressed by up to a factor $2\pi^2/8 \approx 2.5$ compared with the lattice operator.
  \item \emph{Zero mode.} For $\tilde m > 0$, the zero mode is kept, $K(0) = 1/(\tilde m a)^2$, unless \texttt{removeZeroMode 1}, which sets $K(0) = 0$ also then (Section~\ref{sec:val:dipole}). For $\tilde m = 0$, the code sets $K(0) = 0$, which removes the total color charge on the lattice instead of regulating the infrared.
  \item \emph{UV damping.} The optional factor $e^{-|\tilde k| \ell_\text{UV}}$ suppresses momenta above $1/\ell_\text{UV}$, both with and without the infrared regulator.
\end{itemize}

Since each charge coefficient $\hat\rho_k^a$ is real and $K(-\mathbf k)=K(\mathbf k)$, the Lie-algebra coefficients $\Lambda_k^a$ are real. The matrix $\Lambda_k=\Lambda_k^a t^a$ is Hermitian and traceless, but is not generally a real matrix. The code keeps the real part of each coefficient after the backward transform to remove imaginary contributions from rounding. For the screened kernel with $\tilde m>0$, $\ell_\text{UV}=0$ and the zero mode retained, the field is exponentially suppressed at large distance from the nucleus, up to the screened Green function's algebraic prefactor and periodic images, so $V$ approaches the identity when these tails are negligible. The zero-mode projection and UV filtering modify this behavior and require checking the fields near the boundaries for the chosen settings. Section~\ref{sec:val:dipole} compares the dipole correlator of these Wilson lines with its exact value for the kernel of Eq.~\eqref{eq:poissonkernel}.

\paragraph{Exponentiation.}
Each factor of Eq.~\eqref{eq:wilsonlinelattice} is the exponential of an element of the Lie algebra. The code evaluates it with the closed form of Ref.~\cite{Morningstar:2003gk}, based on the Cayley--Hamilton theorem, with limiting expansions for small arguments. The analytic identity is unitary with unit determinant in exact arithmetic; Appendix~\ref{app:su3exp} gives the formulas, limiting prescriptions and tested range of floating-point accuracy. The same routine is used for the gauge links in the forward light cone (Section~\ref{sec:collision}), for the link update of the Yang--Mills evolution (Section~\ref{sec:evolution}) and for the gauge transformations of the Coulomb gauge fixing (Section~\ref{sec:spectra}).

\paragraph{Random numbers.}
The $8 N^2$ normal numbers of a layer are drawn in one block, ordered by site and, within a site, by color; the layers of the projectile are drawn first, then those of the target. By default, they come from the random-number stream of the run, after the nuclear geometry of the event, so they cannot be changed without changing the geometry. With \texttt{colorChargeSeed} $\geq 0$, they come from a generator of their own instead, seeded with a mix of this value and the event id, and the noise of the JIMWLK evolution (Section~\ref{sec:jimwlk}) from a further generator, seeded from the seed of the color charges. The geometry then still follows \texttt{seed}, so the color charges and the JIMWLK noise can be varied at a fixed geometry (Section~\ref{sec:val:numerical}), and different values of \texttt{colorChargeSeed} give independent evolutions. The stream of the run is then not used for either, so the following events of the run differ from those of a run without \texttt{colorChargeSeed}. Section~\ref{sec:code} describes the random-number generator and why the block generation gives the same numbers for any number of threads.

\section{JIMWLK evolution}
\label{sec:jimwlk}

The JIMWLK equation~\cite{Jalilian-Marian:1997qno,Jalilian-Marian:1997jhx,Weigert:2000gi,Iancu:2000hn,Ferreiro:2001qy} describes how the distribution of Wilson lines of a nucleus changes with the evolution rapidity $y = \ln(x_0/x)$, at leading logarithmic accuracy. It can be written as a Langevin equation for the Wilson lines themselves, which is a form suitable for numerical solutions on a lattice~\cite{Weigert:2000gi,Blaizot:2002np,Rummukainen:2003ns,Lappi:2012vw,Cali:2021tsh}. In this formulation every configuration performs a random walk in the space of SU(3) fields. IP-Glasma uses this formulation to evolve the Wilson lines of both nuclei from the initial condition of Section~\ref{sec:wilsonlines}, built at $x_0$ = \texttt{jimwlkInitialX}, to $x_A$ = \texttt{projectileX} and $x_B$ = \texttt{targetX}~\cite{Mantysaari:2018zdd,Mantysaari:2025tcg,Mantysaari:2025kls}. The two nuclei are evolved independently, one after the other, centered on the lattice and before the impact parameter is applied.

\paragraph{Evolution step.}
The code uses the update of Ref.~\cite{Lappi:2012vw}, in which one step in the evolution variable $s$ multiplies the Wilson line from both sides,
\begin{equation}
  V_{s+\Delta s}(\mathbf{x}) =
  \exp\left\{-i\sqrt{\Delta s} \sum_{\mathbf{z}} K_i(\mathbf{x}-\mathbf{z})\, V_s(\mathbf{z})\, \xi_i(\mathbf{z})\, V_s^\dagger(\mathbf{z})\right\}
  V_s(\mathbf{x})\,
  \exp\left\{i\sqrt{\Delta s} \sum_{\mathbf{z}} K_i(\mathbf{x}-\mathbf{z})\, \xi_i(\mathbf{z})\right\},
  \label{eq:jimwlkstep}
\end{equation}
with a sum over $i = x, y$.
The noise $\xi_i = \xi_i^a t^a$ is Gaussian and white, $\langle \xi^a_i(\mathbf{x})\, \xi^b_j(\mathbf{y}) \rangle = \delta^{ab} \delta_{ij} \delta_{\mathbf{x}\mathbf{y}}$, and is drawn anew in every step, 16 real numbers per site; the same noise enters both exponentials. Splitting the step this way removes the drift term of the Langevin equation, which would otherwise have to be computed separately~\cite{Lappi:2012vw}. In the continuum, the sums are integrals $\int \dd[2]{\mathbf{z}}$ with noise normalized to $\delta^2(\mathbf{x} - \mathbf{y})$ and the kernel $K_i(\mathbf{r}) = r_i/\mathbf{r}^2$ (modified below to suppress long-distance Coulomb tails); on the lattice, with $\mathbf{r}$ in units of $a$ and the noise of unit variance, the factors of $a$ cancel and Eq.~\eqref{eq:jimwlkstep} contains no explicit lattice spacing.

The evolution variable is related to the evolution rapidity by $\Delta s = \as \Delta y/\pi^2$ for a fixed coupling $\as$ = \texttt{jimwlkAlphaS}. With a running coupling (\texttt{jimwlkAlphaS 0}), the coupling is part of the kernel or of the noise correlator (see below) and $\Delta s = \Delta y/\pi^2$. The step size $\Delta s$ = \texttt{jimwlkDs} is an input. The update has first-order weak accuracy in $\Delta s$, referring to the convergence of ensemble-averaged observables. In the setups tested in Section~\ref{sec:val:jimwlk}, $Q_s$ grows faster with a larger step.
For typical evolutions over up to about 5 units of rapidity, with input parameters similar to those of the example input (Section~\ref{sec:example}), we recommend $\Delta s = 0.003$ with running coupling and $\Delta s = 0.0005$ with fixed coupling. Sensitivity of different observables to the step size is discussed in more detail in Sec.~\ref{sec:val:jimwlk}.

The convolutions $\sum_{\mathbf{z}} K_i(\mathbf{x}-\mathbf{z})\,f(\mathbf{z})$ of Eq.~\eqref{eq:jimwlkstep} are evaluated as products in momentum space. The kernel is defined and Fourier transformed using FFT once per event, as described in the next paragraph. 

The number of steps $n$ is the integer closest to $\as \ln(x_0/x_A)/(\pi^2 \Delta s)$ (without $\as$ for running coupling), so the evolution ends at $x_0\, e^{-n \pi^2 \Delta s/\as}$, which can differ from $x_A$ by up to half a step in $\ln x$; the output is labeled with the requested $x_A$.

\paragraph{Kernel.}
The kernel is defined in coordinate space and Fourier transformed once per event. For a separation $\mathbf{x} - \mathbf{z} = a\mathbf{n}$ with $\mathbf{n} \in [-N/2, N/2)^2$, it is
\begin{equation}
  \begin{gathered}
  K_i(\mathbf{n}) = \sqrt{\aeff(r)}\; m_\text{J} \tilde r K_1(m_\text{J} \tilde r)\;
  \cos\frac{\pi n_x}{N} \cos\frac{\pi n_y}{N}\; \frac{s_i}{s_x^2 + s_y^2}\,, \\
  s_i = \frac{N}{\pi} \sin\frac{\pi n_i}{N}\,, \qquad
  \tilde r = a \sqrt{s_x^2 + s_y^2}\,,
  \end{gathered}
  \label{eq:jimwlkkernel}
\end{equation}
and $K_i(0) = 0$. The kernel is written here with the ``square root'' running-coupling prescription; see the discussion of the running-coupling prescriptions below. With fixed coupling the term $\sqrt{\aeff(r)}$ is removed, since $\as$ is absorbed into the step size $\Delta s$. 

For $|\mathbf{n}| \ll N$, $s_i \to n_i$ and the cosines go to one, so the geometric factor approaches $n_i/\mathbf{n}^2$, the continuum kernel in lattice units. The running-coupling factor, when present, and the mass regulator remain; the latter approaches one when $m_\text{J}\tilde r \ll 1$. Further away, the sines and cosines keep the kernel odd under $\mathbf{n}\to-\mathbf{n}$ and continuous across the periodic boundaries: it vanishes on the lines $n_x = -N/2$ and $n_y = -N/2$, where the separation wraps around, instead of having a jump there. Setting $K_i(0) = 0$ removes the self-interaction $\mathbf{z} = \mathbf{x}$, where the continuum kernel is singular. 

The convolutions in Eq.~\eqref{eq:jimwlkstep} are computed as products in momentum space: the color components of $\sum_{\mathbf{z}} K_i \xi_i$ from the Fourier transforms of the 16 noise fields, and the matrix $\sum_{\mathbf{z}} K_i V \xi_i V^\dagger$ from the transforms of its nine complex entries for each direction. One step thus takes 51 two-dimensional Fourier transforms (67 with the noise running coupling, see below), which makes the evolution periodic in both directions.

The infrared regulator $m_\text{J}$ = \texttt{jimwlkMass} enters through the factor $m_\text{J} \tilde r K_1(m_\text{J} \tilde r)$ of Ref.~\cite{Mantysaari:2022sux}, with the modified Bessel function $K_1$. It goes to one at short distances and suppresses the kernel as $e^{-m_\text{J} r}$ at distances beyond $1/m_\text{J}$, which keeps the evolution from generating Coulomb tails of color fields at large distances; $m_\text{J} = 0$ switches it off. The regulator uses the same distance $\tilde r$ as the kernel of Eq.~\eqref{eq:jimwlkkernel}.

\paragraph{Running coupling.}
The JIMWLK equation at leading logarithmic accuracy does not specify the scale of a running coupling, and IP-Glasma implements the two prescriptions of Ref.~\cite{Lappi:2012vw}, selected by \texttt{jimwlkRunningCoupling}. With the default \texttt{jimwlkRunningCoupling 1}, the kernel \eqref{eq:jimwlkkernel} carries $\sqrt{\aeff(r)}$ of the distance between $\mathbf{x}$ and $\mathbf{z}$. This is referred to as the ``square root prescription'' in Ref.~\cite{Lappi:2012vw}. 

The effective coupling is
\begin{equation}
  \aeff(r) = \frac{4\pi}{\beta_0 \ln\left\{\left[\left(\frac{\mu_0^2}{\Lambda^2}\right)^{1/\zeta} + \left(\frac{4}{r^2 \Lambda^2}\right)^{1/\zeta}\right]^\zeta\right\}}\,, \qquad
  \beta_0 = \frac{11 N_c - 2 N_f}{3}\,,
  \label{eq:jimwlkalphas}
\end{equation}
with $\mu_0$ = \texttt{jimwlkMu0}, $\Lambda$ = \texttt{jimwlkLambdaQCD}, $\zeta$ = \texttt{jimwlkC} and $N_f$ = \texttt{nFlavors}~\cite{Mantysaari:2022sux}. At short distances it has the form of the one-loop coupling at the scale $4/r^2$; at large distances it freezes smoothly to $4\pi/[\beta_0 \ln(\mu_0^2/\Lambda^2)]$, e.g.\ $0.36$ for $\mu_0 = 0.28$~GeV, $\Lambda = 0.04$~GeV and $N_f = 3$, and $\zeta$ controls how sharp the transition is. Here $\mu_0$ and $\Lambda$ are fit parameters: $\mu_0$ sets the infrared value of $\aeff$ and $\Lambda$ controls the evolution speed. We therefore call $\aeff$ an effective coupling and $\Lambda$ an effective evolution scale: they model together the effects of the running of the coupling and of other higher-order corrections to the evolution, which are known to slow it down~\cite{Lappi:2016fmu}.
A theoretically motivated scale of the one-loop coupling is $4e^{-2\gamma_E}/r^2$~\cite{Lappi:2012vw,Kovchegov:2006vj,Gardi:2006rp}, which corresponds to $\Lambda = e^{\gamma_E}\Lambda_\text{QCD}$, but fits to DIS data prefer smaller values~\cite{Mantysaari:2025ltq,Mantysaari:2022sux}.
Here $r = a|\mathbf{n}|$ is the Euclidean distance between the two sites on the periodic lattice, while the kernel and the regulator use $\tilde r$; the two differ only at separations comparable to $L/2$. The code evaluates the logarithm as $\max(\ell_\mu, \ell_r) + \zeta \ln\left(1 + e^{-|\ell_\mu - \ell_r|/\zeta}\right)$, with $\ell_\mu = \ln(\mu_0^2/\Lambda^2)$ and $\ell_r = \ln[4/(r^2 \Lambda^2)]$, without forming the two powers, which exceed the range of double-precision numbers for $\zeta \lesssim 0.02$ at the shortest distances of fine lattices. The same function gives $\aeff$ of the noise prescription below and the running coupling of the outputs (Section~\ref{sec:observables}).

\paragraph{Noise running coupling.}
With \texttt{jimwlkRunningCoupling 2}, $\aeff$ instead depends on the transverse momentum of the emitted gluon following the ``noise running coupling'' prescription of Ref.~\cite{Lappi:2012vw}. The kernel of Eq.~\eqref{eq:jimwlkkernel} then carries no coupling (it keeps the infrared regulator), and the white noise $\xi$ in both exponentials of Eq.~\eqref{eq:jimwlkstep} is replaced by a noise $\eta$ correlated in the transverse plane,
\begin{equation}
  \langle \eta^a_i(\mathbf{x})\, \eta^b_j(\mathbf{y}) \rangle = \delta^{ab} \delta_{ij} \int \frac{\dd[2]{\mathbf{k}}}{(2\pi)^2}\, e^{i\mathbf{k}\cdot(\mathbf{x}-\mathbf{y})}\, \aeff(k)\, ,
  \label{eq:jimwlknoise}
\end{equation}
see Eqs.~(24) and (25) of Ref.~\cite{Lappi:2012vw}. The effective coupling $\aeff(k)$ is that of Eq.~\eqref{eq:jimwlkalphas}, with the same parameters, at the scale $k^2$ instead of $4/r^2$ (Eq.~(39) of Ref.~\cite{Lappi:2012vw}). For a constant coupling, $\eta = \sqrt{\as}\, \xi$ and the two prescriptions coincide. Since the scale is $k^2$ itself, \texttt{jimwlkLambdaQCD} and \texttt{jimwlkMu0} are the $\Lambda$ and $\mu_0$ of Ref.~\cite{Lappi:2012vw} without the factor $e^{\gamma_E}$ of the square-root coupling (Section~\ref{sec:val:jimwlk}). For $k \to 0$, $\aeff$ freezes at the same value $4\pi/[\beta_0 \ln(\mu_0^2/\Lambda^2)]$, which is finite because the input requires $\Lambda < \mu_0$. In the benchmark of Ref.~\cite{Lappi:2012vw}, reproduced in Section~\ref{sec:val:jimwlk} with the corresponding scale conventions for each prescription, the noise prescription evolves more slowly than the square-root one. 
The parameters of Refs.~\cite{Mantysaari:2022sux,Mantysaari:2025ltq,Mantysaari:2026vgx} were fitted with the square-root prescription, which is the default choice. 

The correlated noise is built in momentum space. With $\mathcal{F}$ the discrete Fourier transform over the $N^2$ sites and $\mathcal{F}^{-1}$ its inverse, including the factor $1/N^2$, every color and spatial component of the white noise is filtered as
\begin{equation}
  \eta = \mathcal{F}^{-1}\left[\sqrt{\aeff(\tilde k)}\; \mathcal{F}\xi\right], \qquad
  \tilde k^2 = \frac{4}{a^2}\left[\sin^2\frac{k_x a}{2} + \sin^2\frac{k_y a}{2}\right], \qquad
  k_i = \frac{2\pi n_i}{N a}\,,
  \label{eq:jimwlknoisefilter}
\end{equation}
with $\mathbf{n} \in [-N/2, N/2)^2$, the same momenta as those of the kernel in momentum space. Since $\langle \mathcal{F}\xi(\mathbf{k})\, [\mathcal{F}\xi(\mathbf{k}')]^* \rangle = N^2 \delta_{\mathbf{k}\mathbf{k}'}$, the filtered noise has the correlator $\langle \eta(\mathbf{x})\, \eta(\mathbf{y})\rangle = N^{-2} \sum_{\mathbf{k}} \aeff(\tilde k)\, e^{i\mathbf{k}\cdot(\mathbf{x}-\mathbf{y})}$, the lattice form of Eq.~\eqref{eq:jimwlknoise} in lattice units, where the factors of $a$ cancel as for the white noise. The lattice momentum $\tilde k$ reduces to $|\mathbf{k}|$ for $|\mathbf{k}| a \ll 1$ and stays below $2\sqrt{2}/a$ at the edge of the Brillouin zone. Because $\aeff(\tilde k)$ is real and even, $\eta$ is real; the code discards the imaginary part, which is of the order of the rounding error. The filter $\sqrt{\aeff(\tilde k)}$ is computed once per event, together with the kernel.

The step of Eq.~\eqref{eq:jimwlkstep} needs the Fourier transform of the noise anyway, for the convolution $\sum_{\mathbf{z}} K_i \xi_i$. The noise prescription multiplies these 16 transforms by $\sqrt{\aeff(\tilde k)}$, which gives $\mathcal{F}\eta$ for that convolution directly, and transforms them back, 16 more inverse Fourier transforms, to obtain $\eta$ in coordinate space for $\sum_{\mathbf{z}} K_i V \eta_i V^\dagger$. A step thus takes 67 Fourier transforms instead of the 51 of the other coupling prescriptions, and is otherwise unchanged. 

\paragraph{Exponentiation and unitarity.}
The two exponentials of Eq.~\eqref{eq:jimwlkstep} are evaluated with a Pad\'e approximant with scaling and squaring (Appendix~\ref{app:su3exp}). For an anti-Hermitian argument this approximant is exactly unitary up to rounding, so the Wilson lines stay unitary although the code never reunitarizes them; their determinant deviates from one only by the error of the approximant. On a GPU (Section~\ref{sec:gpu}), the device computes these exponentials in double precision in closed form (Appendix~\ref{app:su3exp}), which is exactly unitary for the Hermitian generators it builds from the coefficients, and in single precision with the same Pad\'e approximant; in single precision it also pulls the Wilson lines back toward SU(3) after every step.

\paragraph{Workflow.}
With \texttt{jimwlkSaveSnapshots~1}, the code also writes the Wilson lines during the evolution: it saves them after the step closest in $\ln x$ to each value in \texttt{jimwlkXSnapshotList}, at most half a step away, in files labeled with the requested $x$, together with the initial Wilson lines. Wilson lines written by an earlier run can be read back (\texttt{readInitialWilsonLines}) at the $x$ given by \texttt{readWilsonLinesX} and evolved further from there, e.g.\ to compute several final values of $x$ from one initial condition. Reading Wilson lines of nuclei also requires the geometry files written with them, which contain the nucleon positions, thicknesses and color-charge densities of the initial condition; the event geometry, e.g.\ $N_\text{part}$, therefore always refers to the initial condition, not to the evolved fields. Section~\ref{sec:code} describes the file formats.

\section{The collision: fields in the forward light cone}
\label{sec:collision}

Before the collision, the field of each nucleus is a pure gauge outside its light-cone sheet, $A^i_{(A,B)}(\mathbf{x}) = \frac{i}{g} V_{A,B}(\mathbf{x})\, \partial_i V_{A,B}^\dagger(\mathbf{x})$. Matching the solutions of the Yang--Mills equations in the four regions of the light cone at $\tau = 0$ gives the fields just after the collision~\cite{Kovner:1995ja,Kovner:1995ts,Gyulassy:1997vt}:
\begin{equation}
A^i(\mathbf{x}) = A^i_{(A)}(\mathbf{x}) + A^i_{(B)}(\mathbf{x})\,, \qquad
A^{\eta_s}(\mathbf{x}) = \frac{ig}{2} \left[A^i_{(A)}(\mathbf{x}),\, A^i_{(B)}(\mathbf{x})\right], \qquad
\partial_\tau A^i = \partial_\tau A^{\eta_s} = 0\,.
  \label{eq:matchingcontinuum}
\end{equation}
At $\tau = 0^+$ the transverse electric fields vanish, $E^i = 0$, and so does $\phi = A_{\eta_s} = -\tau^2 A^{\eta_s}$. The only nonzero fields are the transverse gauge field $A^i$ and the longitudinal electric field $E^{\eta_s}$, which is proportional to $[A^i_{(A)}, A^i_{(B)}]$; together with the longitudinal magnetic field, it makes up the initial energy density of the glasma~\cite{Lappi:2006hq}.

\paragraph{Impact parameter.}
The Wilson lines of both nuclei are computed centered on the lattice (Sections~\ref{sec:wilsonlines} and~\ref{sec:jimwlk}) and only now moved apart. Since the fields live on lattice sites, the code moves them by whole lattice vectors: the sampled impact parameter $\mathbf{b}$ is replaced by the closest lattice vector, $\mathbf{D} = \mathrm{round}(\mathbf{b}/a)$ component by component, and the projectile is moved by $\mathbf{D}/2$, rounded toward zero in each component, and the target by $\mathbf{D}/2 - \mathbf{D}$, in the opposite direction, so that the two are $\mathbf{D}$ apart. The realized impact parameter $a|\mathbf{D}|$ and its direction replace the sampled ones everywhere, including $N_\text{part}$, $N_\text{coll}$ and the output files, so the geometry stays consistent with the fields. Sites that a shift moves in from beyond the edge of the lattice get $V = \mathbb{1}$.
\paragraph{Pure-gauge links.}
On the lattice, each nucleus defines the pure-gauge links
\begin{equation}
  U^{(A)}_i(\mathbf{x}) = V_A(\mathbf{x})\, V_A^\dagger(\mathbf{x} + a\hat\imath)\,, \qquad
  U^{(B)}_i(\mathbf{x}) = V_B(\mathbf{x})\, V_B^\dagger(\mathbf{x} + a\hat\imath)\,,
\end{equation}
which reduce to the continuum pure gauges for $a \to 0$. 
At the upper edges of the clamped lattice of nuclei (Section~\ref{sec:conventions}), these links are the identity; on the periodic lattice of \texttt{useNucleus 0}, they connect to the opposite edge.

\paragraph{Matching condition on the lattice.}
Krasnitz and Venugopalan derived the lattice version of Eq.~\eqref{eq:matchingcontinuum} from the lattice action~\cite{Krasnitz:1998ns}. The links $U_i$ after the collision must satisfy, for each site, direction $i$ and color $a$,
\begin{equation}
  F_a\left[U_i\right] \equiv -\,\mathrm{Im}\, \Tr\left\{ t^a \left[ \left(U^{(A)}_i + U^{(B)}_i\right)\left(\mathbb{1} + U_i^\dagger\right) - \left(\mathbb{1} + U_i\right)\left(U^{(A)\dagger}_i + U^{(B)\dagger}_i\right) \right] \right\} = 0\,,
  \label{eq:kvmatching}
\end{equation}
where we have used that the matrix in the brackets is anti-Hermitian, so its trace with $t^a$ is imaginary. In the continuum limit, Eq.~\eqref{eq:kvmatching} reduces to $A^i = A^i_{(A)} + A^i_{(B)}$ (Appendix~\ref{app:matching}). On the lattice, it is a nonlinear system of eight real equations for each link, which has no closed-form solution and has to be solved numerically, independently for each site and direction.

\paragraph{Solver.}
The code solves Eq.~\eqref{eq:kvmatching} with Newton's method on the group. It starts from the abelian solution $U_i = U^{(A)}_i U^{(B)}_i$, which solves Eq.~\eqref{eq:kvmatching} when the two fields commute, and rotates the estimate from the left,
\begin{equation}
  U_i \to e^{i\Delta\alpha^a t^a}\, U_i\,,
\end{equation}
with eight real parameters $\Delta\alpha^a$, so that it stays in SU(3). Each iteration
\begin{enumerate}
  \item computes the residuals $F_a$ of Eq.~\eqref{eq:kvmatching} and checks for convergence, $\sum_a |F_a| \leq 10^{-6}$;
  \item computes the Jacobian of the rotation, the derivative of $F_a$ with respect to $\Delta\alpha^b$ at $\Delta\alpha = 0$,
  \begin{equation}
    J_{ab} = 2\, \mathrm{Re}\, \Tr\left[t^a \left(U^{(A)}_i + U^{(B)}_i\right) U_i^\dagger\, t^b\right],
  \end{equation}
  which is exact and needs no exponential; the residual and the Jacobian share the matrix $(U^{(A)}_i + U^{(B)}_i)\, U_i^\dagger$;
  \item solves $J \Delta\alpha = -F$ by LU decomposition (GSL), shortens the step to unit length if its length $|\Delta\alpha|$, the Euclidean norm of the eight $\Delta\alpha^a$, exceeds one, and rotates $U_i$ with the SU(3) exponential of Appendix~\ref{app:su3exp}.
\end{enumerate}
Once the residual meets the tolerance, the step computed in the same iteration refines the link one last time; the refined link is kept only if it still meets the tolerance, since close to a singular Jacobian a step can amplify rounding errors. If the residual has not yet converged, a singular Jacobian or a divergent step ($|\Delta\alpha^a| > 10^5$) triggers a restart from $e^{i\alpha^a t^a} U^{(A)}_i U^{(B)}_i$ with standard normal random numbers $\alpha^a$. It also restarts after each block of 2000 iterations without convergence. Only these completed blocks increment the limiting counter; early restarts within a block do not reset its iteration count. After 200 unsuccessful blocks, it returns the link with the smallest residual found and prints a warning. The random numbers of the restarts come from a separate, stateless generator (SplitMix64 with the Box--Muller transform) keyed by the run's seed, the event, the site and the direction, so the result is reproducible and independent of the order in which OpenMP threads process the sites, and the main random-number stream is not touched.

In practice, the abelian starting point is close to the solution. In central Pb+Pb events ($L = 30$~fm), the solver needs on average 1.9 iterations per link with $a = 0.12$~fm and 1.6 with $a = 0.06$~fm. For about 60\% of the links, mostly where one of the nuclei is dilute, $U^{(A)}_i U^{(B)}_i$ already meets the tolerance; since the residual is checked before the update, these take one iteration. Most of the others converge within a few Newton steps, and fewer than 0.2\% of all links need more than ten iterations. With $a = 0.12$~fm, two of the $131\,072$ links needed restarts, and with $a = 0.06$~fm none of the $524\,288$. The whole step takes a fraction of a second with 24 OpenMP threads.

\paragraph{Several solutions.}
The solution is not always unique. In strong-field cells, where the fields vary on the scale of the lattice spacing and the solution lies far from $U^{(A)}_i U^{(B)}_i$, Eq.~\eqref{eq:kvmatching} can have several solutions in SU(3), all of which satisfy it to the tolerance; this happens in 0.03--0.7\% of the cells in Pb+Pb events, fewer on finer lattices. Which solution the iteration finds depends on its path. A full Newton step far from the solution, where the linearization does not hold, can jump to an arbitrary point of the group; this is why the step length is limited to one. With this limit, no cell changes its solution when the links are perturbed at the level of $10^{-12}$, reruns change $\dd{N}/\dd{y}$ by at most $0.04\%$, and the solution found is mostly the one closer to $U^{(A)}_i U^{(B)}_i$. Since the restart numbers depend on the site and the direction, a link that needs restarts can also find another solution when the event is transposed, $x \leftrightarrow y$, and the exchange of the nuclei changes the starting point to $U^{(B)}_i U^{(A)}_i$; the lattice symmetries of Section~\ref{sec:val:symmetries} therefore hold to rounding only outside these cells.

A small matching residual alone does not establish the physical equivalence of different roots: the selected branch should approach the correct vacuum and continuum limits. The present solver starts from $U^{(A)}_i U^{(B)}_i$ and limits the rotation step to favor a nearby branch, but this is not a proof of uniqueness. The remaining branch dependence at finite lattice spacing must therefore be assessed through the symmetry and lattice-refinement checks, and included as a numerical systematic uncertainty where it is resolved. The solver of version 1.x finds a different solution in some of these cells; \texttt{CHANGELOG.md} gives how much single events and event averages change with respect to it.

\paragraph{Initial electric field.}
The longitudinal electric field $\pi = E^{\eta_s}$ at $\tau = 0^+$ follows from the same lattice action~\cite{Krasnitz:1998ns}. With $\Delta_i = U^{(A)}_i - U^{(B)}_i$, the code computes
\begin{equation}
  \pi(\mathbf{x}) = -\frac{i}{4g} \sum_{i=x,y} \Big\{
  \left[\Delta_i (U_i^\dagger - \mathbb{1}) - \text{h.c.}\right](\mathbf{x})
  - \left[(U_i^\dagger - \mathbb{1})\, \Delta_i - \text{h.c.}\right](\mathbf{x} - a\hat\imath)
  \Big\}\,,
  \label{eq:initialpi}
\end{equation}
which combines the links that start and end at $\mathbf{x}$ and reduces to $\pi \propto -i g [A^i_{(A)}, A^i_{(B)}]$ in the continuum limit (Appendix~\ref{app:matching}); the overall sign depends on which nucleus is labeled $A$ and does not affect observables. Here $\pi$ is in lattice units, as needed by the evolution. The matrix in Eq.~\eqref{eq:initialpi} is Hermitian, but in SU(3) its trace does not vanish exactly, since $\Tr[\Delta_i (U_i^\dagger - 1)]$ is complex. The resulting U(1) component is a lattice artifact, which vanishes in the continuum limit (Appendix~\ref{app:matching}). It decouples from the color fields, and since the evolution keeps only the traceless part of $E^i$ (Section~\ref{sec:evolution}), it would evolve as a decoupled free field and add a spurious contribution to the energy-momentum tensor. The code therefore projects $\pi$ onto its traceless part; the evolution then keeps $\pi$ and $\phi$ traceless. In Pb+Pb events, the U(1) component $\frac{1}{3}(\Tr\pi)\,\mathbb{1}$ removed by the projection contributes $\frac{1}{3}\sum|\Tr\pi|^2 / \sum\Tr\pi^2 = 1.6\times10^{-3}$ at $a=0.12$~fm and $2.7\times10^{-4}$ at $a=0.06$~fm. The transverse electric fields and $\phi$ start at zero, and the links $U_i$ from the solver are the initial gauge links of the evolution.

\section{Classical Yang--Mills evolution}
\label{sec:evolution}

After the collision, the boost-invariant fields evolve according to the classical Yang--Mills equations in $\tau$-$\eta_s$ coordinates. On the lattice, the code uses the Hamiltonian formulation of Refs.~\cite{Krasnitz:1998ns,Lappi:2003bi} in temporal gauge, with the transverse links $U_i$, their conjugate electric fields $E^i$, the longitudinal gauge field $\phi = A_{\eta_s}$ and its conjugate momentum $\pi$ (Section~\ref{sec:conventions}). In lattice units, the fields are normalized such that the equations of motion read
\begin{align}
  \frac{\dd{\pi}}{\dd{\tau}} &= \frac{1}{\tau} \sum_{i=x,y} \left[\tilde\phi_{+i} + \tilde\phi_{-i} - 2\phi\right], \label{eq:eompi}\\
  \frac{\dd{E^i}}{\dd{\tau}} &= \frac{i\tau}{2 g^2} \left[ M_i - M_i^\dagger \right]_\text{tl} + \frac{i}{\tau} \left[\tilde\phi_{+i}, \phi\right], \label{eq:eome}\\
  \frac{\dd{\phi}}{\dd{\tau}} &= \tau\, \pi\,, \label{eq:eomphi}\\
  \frac{\dd{U_i}}{\dd{\tau}} &= \frac{i g^2}{\tau} E^i U_i\,, \label{eq:eomu}
\end{align}
where all fields are at site $\mathbf{x}$, $[\cdot]_\text{tl}$ is the traceless part, and
\begin{equation}
  \tilde\phi_{+i}(\mathbf{x}) = U_i(\mathbf{x})\, \phi(\mathbf{x} + \hat\imath)\, U_i^\dagger(\mathbf{x})\,, \qquad
  \tilde\phi_{-i}(\mathbf{x}) = U_i^\dagger(\mathbf{x} - \hat\imath)\, \phi(\mathbf{x} - \hat\imath)\, U_i(\mathbf{x} - \hat\imath)
\end{equation}
are the neighbors of $\phi$ parallel transported to $\mathbf{x}$. The first term of Eq.~\eqref{eq:eome} is the magnetic force of the two plaquettes that contain the link,
\begin{equation}
  M_x = U_{xy}(\mathbf{x}) + U_{x,-y}(\mathbf{x})\,, \qquad
  M_y = U_{y,-x}(\mathbf{x}) + U_{yx}(\mathbf{x})\,,
\end{equation}
with $U_{ij}(\mathbf{x}) = U_i(\mathbf{x})\, U_j(\mathbf{x}+\hat\imath)\, U_i^\dagger(\mathbf{x}+\hat\jmath)\, U_j^\dagger(\mathbf{x})$, $U_{xy} = U_\square$ of Eq.~\eqref{eq:plaquette}, $U_{yx} = U_\square^\dagger$, and links in negative directions defined as $U_{-j}(\mathbf{x}) = U_j^\dagger(\mathbf{x} - \hat\jmath)$. The coupling enters only through the normalization of $E^i$, $\phi$ and $\pi$, and the links do not depend on it (Section~\ref{sec:conventions}).

\paragraph{Leapfrog integrator.}
The code integrates Eqs.~\eqref{eq:eompi}--\eqref{eq:eomu} with a centered leapfrog scheme, which is second order in the time step $\Delta\tau$, also with the start at $\tau = 0^+$ described below. The coordinates $U_i$ and $\phi$ live at the times $\tau_n = n \Delta\tau$, the momenta $E^i$ and $\pi$ at $\tau_{n+1/2}$. One step from $\tau_n$ to $\tau_{n+1}$ updates, in this order,
\begin{enumerate}
  \item $\pi$ from $\tau_{n-1/2}$ to $\tau_{n+1/2}$, with the force of Eq.~\eqref{eq:eompi} at $\tau_n$;
  \item $E^i$ in the same way, followed by a projection onto the traceless part;
  \item $\phi \to \phi + \tau_{n+1/2}\, \Delta\tau\, \pi$;
  \item $U_i \to \exp\left(i g^2 \Delta\tau\, E^i/\tau_{n+1/2}\right) U_i$, with the exact SU(3) exponential of Appendix~\ref{app:su3exp}.
\end{enumerate}
Each of the four updates is one parallel loop over the sites; one OpenMP thread team performs all four, with the implicit barriers between the loops keeping the order. Using the exact exponential in the last step keeps the links in SU(3) to rounding.

\paragraph{Start at $\tau = 0$.}
The equations of motion contain $1/\tau$, which the scheme never evaluates at $\tau = 0$. The coordinates start at $\tau_0 = 0^+$ with the fields of Section~\ref{sec:collision}, where $E^i = 0$ and $\phi = 0$. The momenta at $\tau_{1/2}$ follow from the small-$\tau$ expansion of the solution. Since the commutator in Eq.~\eqref{eq:eome} vanishes at $\tau = 0^+$, $E^i(\tau) = \frac{1}{2}\tau^2 F^i + O(\tau^4)$, with the force $F^i = \frac{i}{2g^2}\left[M_i - M_i^\dagger\right]_\text{tl}$ of the links at $\tau = 0^+$, and the code sets $E^i(\tau_{1/2}) = \frac{1}{8}\Delta\tau^2 F^i$. The longitudinal momentum is set to $\pi(\tau_{1/2}) = \pi(0^+)$, so that the first update of the coordinates gives $\phi(\tau_1) = \frac{1}{2}\Delta\tau^2 \pi(0^+)$, the leading behavior $\phi \approx \frac{1}{2}\tau^2\pi$ of Eq.~\eqref{eq:eomphi}. After that, the momentum updates evaluate $1/\tau$ at $\tau_n \geq \Delta\tau$ and the coordinate updates at $\tau_{n+1/2}$. With this start, the error of a weak transverse or longitudinal plane wave falls as $\Delta\tau^2$.%

\paragraph{Time step and measurements.}
The time step is chosen close to $a/n_a$, with $n_a$ = \texttt{timeStepsPerLatticeSpacing} (default 10), such that the final time $\tau_\text{max}$ (\texttt{maxTime}) is a whole number of steps: $\Delta\tau = \tau_\text{max}/(n a)$ in lattice units, with $n = \lfloor n_a \tau_\text{max}/a \rfloor$ steps. Requested intermediate \texttt{outputTimes} are rounded down to a whole number of time steps; requests mapping to the same step are combined, and only steps strictly between zero and the final step are retained. Observables need the coordinates and the momenta at the same time. At each measurement time $\tau_n$ (\texttt{outputTimes} and $\tau_\text{max}$), the code therefore copies the momenta, advances them by half a step to $\tau_n$ without moving the coordinates, computes the observables (Section~\ref{sec:observables}), and restores the copies, so that the measurements do not change the evolution. After the last step, the momenta are advanced by half a step for good, and the gluon spectrum and Gauss's law are evaluated at $\tau_\text{max}$. With \texttt{inverseQsForMaxTime 1}, the evolution instead stops at $\hbar c/\langle Q_s \rangle$ of the event, with $\langle Q_s \rangle^2$ the average over the overlap region of the larger of $Q_{s,A}^2$ and $Q_{s,B}^2$ in each cell (with JIMWLK, of the initial condition), rounded down to a whole number of the steps chosen for \texttt{maxTime}.

\paragraph{Boundaries.}
The evolution uses the neighbor tables of Section~\ref{sec:conventions}. For nuclei, a link to a neighbor outside the lattice connects the site to itself, so the evolution is not periodic, and the fields spread by at most $\tau_\text{max}$ at the speed of light, which the lattice has to accommodate; for \texttt{useNucleus 0}, it is periodic.

\paragraph{Checks.}
The leapfrog scheme with exact SU(3) links conserves the lattice version of Gauss's law,
\begin{equation}
  \mathcal{G}(\mathbf{x}) = \sum_{i} \left[ U_i^\dagger(\mathbf{x} - \hat\imath)\, E^i(\mathbf{x} - \hat\imath)\, U_i(\mathbf{x} - \hat\imath) - E^i(\mathbf{x}) \right] - i [\phi, \pi] = 0\,,
\end{equation}
which holds at $\tau = 0^+$. The code evaluates it at the end of the evolution and prints its largest violation, the maximum of $\frac{1}{2} \Tr \mathcal{G}^\dagger \mathcal{G}$, in the interior and, for nuclei, separately on the outermost sites. In a central Pb+Pb event with $a = 0.12$~fm, evolved to $0.5$~fm, the norm $|\mathcal{G}| = (\Tr \mathcal{G}^\dagger \mathcal{G})^{1/2}$ stays below $3 \times 10^{-14}$ at all interior sites, and the links stay in SU(3) to $3 \times 10^{-14}$ (the largest element of $U U^\dagger - \mathbb{1}$). Only on the outermost sites, where the neighbor tables of nuclei end (Section~\ref{sec:conventions}), does $|\mathcal{G}|$ grow, to $9 \times 10^{-8}$ (the printed values are $4 \times 10^{-28}$ for the interior and $4 \times 10^{-15}$ for the outermost sites). With JIMWLK evolution and an impact parameter of 7~fm, as in the event of Fig.~\ref{fig:example}, the printed values are $2.0 \times 10^{-4}$ on the outermost sites and $3.9 \times 10^{-27}$ in the interior.

Energy-momentum conservation in Milne coordinates, $\nabla_\mu T^{\mu\nu} = 0$, integrated over the transverse plane, requires for boost-invariant fields and vanishing net transverse boundary flux
\begin{equation}
  \frac{\dd}{\dd{\tau}} \left(\tau \int \dd[2]{\xt} T^{\tau\tau}\right) = -\int \dd[2]{\xt} \tau^2 T^{\eta_s\eta_s}\,,
\end{equation}
i.e.\ the energy per unit rapidity changes by the work of the longitudinal pressure. With the lattice $T^{\mu\nu}$ of Section~\ref{sec:observables}, measured at every step, this holds to $4 \times 10^{-4}$ ($a = 0.06$~fm) and $7 \times 10^{-4}$ ($a = 0.12$~fm) of $\tau \int_\xt T^{\tau\tau}$ when both sides are integrated in $\tau$ from the first step to $\tau_\text{max}=0.5$~fm. The largest deviations, up to $10^{-2}$, arise in the first few steps, where $\tau \int_\xt T^{\tau\tau}$ is still small and the longitudinal pressure changes rapidly, from $-\varepsilon$ at $\tau = 0^+$ to about zero after roughly $0.1$~fm; afterwards the local balance holds to about $10^{-4}$. These deviations do not decrease with the time step, so they come from the lattice definition of $T^{\mu\nu}$, which the lattice equations of motion conserve only approximately, not from the integration.

In the central Pb+Pb time-step benchmark without JIMWLK ($256^2$, $L=30$~fm), $\tau \int T^{\tau\tau}$ at the default $\Delta\tau \approx a/10$ deviates by at most $0.2\%$ from its extrapolation to $\Delta\tau \to 0$ at all times between $0.05$ and $0.4$~fm, and $\dd{N}/\dd{y}$ at $0.4$~fm by $0.1\%$. Both deviations fall by a factor of four per halving of the time step.%
On a finer lattice ($768^2$, $L = 22.5$~fm) they are $0.11\%$ and $0.03\%$ at $a/10$. The run time grows in proportion to $n_a$. These measurements do not give a universal accuracy guarantee for other setups; the required step should be checked for the observables and parameters used. Section~\ref{sec:val:numerical} discusses the dependence on the lattice spacing.

\section{Energy-momentum tensor and observables}
\label{sec:observables}

The evolved fields are measured at $\tau_\text{max}$ and, optionally, at earlier times (Section~\ref{sec:evolution}). This section describes the quantities computed from them: the energy-momentum tensor and the quantities that initialize hydrodynamics, the eccentricities and the gluon and hadron spectra. Section~\ref{sec:code} lists the output files; \texttt{OUTPUT.md} in the repository describes their formats.

\subsection{Energy-momentum tensor}
\label{sec:tmunu}

In the continuum, the energy density of the boost-invariant fields is
\begin{equation}
  T^{\tau\tau} = \Tr\left[\frac{1}{\tau^2}\left((E^x)^2 + (E^y)^2\right) + \pi^2 + F_{xy}^2 + \frac{1}{\tau^2}\left((D_x\phi)^2 + (D_y\phi)^2\right)\right],
\end{equation}
the sum of the transverse and longitudinal electric and magnetic fields~\cite{Krasnitz:1998ns,Lappi:2003bi}, with the continuum fields of Section~\ref{sec:conventions}. On the lattice, the fields live at different places: the $E^i$ on the links, $\pi$ and $\phi$ on the sites, and the longitudinal magnetic field on the plaquette. The code defines all ten components of $T^{\mu\nu}$ at the center of the plaquette $\mathbf{x} + (\hat x + \hat y)/2$, by averaging each quantity over the positions around it. For the energy density, in lattice units and with the lattice fields $E^i = E^i_\text{cont}/g$,
\begin{multline}
  T^{\tau\tau}(\mathbf{x} + \tfrac{\hat x + \hat y}{2}) = \frac{g^2}{2\tau^2} \Tr\left[E^x(\mathbf{x})^2 + E^x(\mathbf{x}+\hat y)^2 + E^y(\mathbf{x})^2 + E^y(\mathbf{x}+\hat x)^2\right] + \frac{1}{4} \sum_{\text{corners}} \Tr\pi^2 \\
  + \frac{2}{g^2}\left(3 - \mathrm{Re}\Tr U_\square(\mathbf{x})\right) + \frac{1}{2\tau^2} \sum_{\text{4 links}} \Tr\left(\phi - \tilde\phi\right)^2,
  \label{eq:tautaulattice}
\end{multline}
where the last sum runs over the four links of the plaquette, with $\phi$ at the start of each link and $\tilde\phi$ its neighbor parallel transported to it. Appendix~\ref{app:tmunu} gives all components. The diagonal components cancel exactly in $T^{\tau\tau} - T^{xx} - T^{yy} - \tau^2 T^{\eta_s\eta_s}$, so the lattice $T^{\mu\nu}$ is traceless like the continuum one. The code converts $T^{\mu\nu}$ to fm$^{-4}$ by dividing by $a^4$ (by $a^5$ and $a^6$ for the components with one and two indices $\eta_s$, which then carry powers of fm$^{-1}$), and, for nuclei, sets it to zero on the outermost ring of sites, where the averaging would need sites beyond the clamped edge (Section~\ref{sec:conventions}). For the same reason, the four off-diagonal components whose stencils reach two sites ahead are also zero on the last interior column or row (Appendix~\ref{app:tmunu}).

\paragraph{Landau matching.}
Hydrodynamics needs the energy density $\varepsilon$ and the flow velocity $u^\mu$ in the local rest frame, defined by $T^\mu{}_\nu u^\nu = \varepsilon u^\mu$. The code solves this eigenvalue problem in every cell, with $T^\mu{}_\nu = T^{\mu\alpha} g_{\alpha\nu}$ in the Milne metric, using the solver for real nonsymmetric matrices of GSL. Among the four eigenvectors, the timelike one, with $u^\mu u_\mu > 0$, is the flow velocity; it is normalized to $u^\mu u_\mu = 1$ with $u^\tau > 0$, and its eigenvalue is $\varepsilon$. Several fallbacks handle cells where this fails:
\begin{itemize}
  \item if the eigenvalue is complex, with an imaginary part above $10^{-3}$, $\varepsilon = T^{\tau\tau}$, while the flow velocity is still taken from the eigenvector;
  \item if the eigenvector is complex, with an imaginary part above $10^{-3}$ in one of its components, and $\varepsilon > 0.001$~fm$^{-4}$, the flow velocity is not defined, and the cell is left at rest with $\varepsilon = T^{\tau\tau}$;
  \item if $\varepsilon \leq 0.1$~fm$^{-4}$ ($0.02$~GeV/fm$^3$), the cell is left at rest, $u^\mu = (1, 0, 0, 0)$;
  \item if no timelike eigenvector exists, the cell is likewise left at rest with $\varepsilon = T^{\tau\tau}$.
\end{itemize}
On a lattice with edges, the first two checks are made only at least five or ten sites, respectively, from every edge.
The cells without a timelike eigenvector are common in the dilute periphery: in the Pb+Pb event of the example input in Figure~\ref{fig:example} ($800^2$ lattice, $\tau = 0.4$~fm, $b = 7$~fm), they are 1.2\% of the cells but carry only about $0.01\%$ of the sum of $T^{\tau\tau}$, and the densest of them has 13\% of the largest $T^{\tau\tau}$. The code reports their number, their share and the $T^{\tau\tau}$ of the densest of them once per output time, as a warning if they carry more than 1\% of the sum.
For a cell with a valid Landau eigenvector, the shear-stress tensor is defined using the conformal reference pressure $P_{\rm ref} = \varepsilon/3$,
\begin{equation}
  \pi^{\mu\nu} = T^{\mu\nu} - \frac{4}{3} \varepsilon\, u^\mu u^\nu + \frac{1}{3} \varepsilon\, g^{\mu\nu}\,,
\end{equation}
which is transverse and traceless for an exact Landau eigenvector. The bulk pressure vanishes in the conformal glasma. %
In cells left at rest by a fallback, and in those with $\varepsilon \le 0.1$~fm$^{-4}$, $\pi^{\mu\nu}$ is set to zero.

\paragraph{Output for hydrodynamics.}
With \texttt{writeHydro 1}, the code writes $\varepsilon$, $u^\mu$ and $\pi^{\mu\nu}$ on an output grid of $N_\text{out}^2$ points (\texttt{sizeOutput}) with spacing $L_\text{out}/N_\text{out}$ (where $L_\text{out}$ is set by \texttt{LOutput}), which may differ from the simulation lattice. The values at the output points are interpolated bilinearly from the plaquette centers, where they are defined. The running-coupling factor $g_f$, which multiplies $\varepsilon$ and $\pi^{\mu\nu}$ (Eq.~\eqref{eq:gf} in the paragraph on the running coupling below), is defined at the sites and interpolated from them. The component $u^\tau$ is recomputed from the interpolated spatial components so that $u^\mu u_\mu = 1$. The independent interpolation of the shear components does not, in general, preserve $\pi^{\mu\nu}u_\nu=0$ exactly. Points within $0.5$~fm of the lattice edge, or with $\varepsilon \leq 10^{-10}$~GeV/fm$^3$, are written as vacuum.

The files \texttt{epsilon-u-Hydro-*-<id>.dat} contain coordinate components in Milne coordinates: $\varepsilon$ is in GeV/fm$^3$, $u^{\eta_s}$ in fm$^{-1}$, and shear components without an $\eta_s$ index in fm$^{-4}$. Each $\eta_s$ index adds a factor of fm$^{-1}$, so $\pi^{\tau\eta_s}$, $\pi^{x\eta_s}$ and $\pi^{y\eta_s}$ are in fm$^{-5}$ and $\pi^{\eta_s\eta_s}$ in fm$^{-6}$. Multiplication by $\tau$ for each longitudinal index converts to the local orthonormal components; multiplication by $\hbar c$ then gives GeV/fm$^3$.

In the reader of the hydrodynamics code MUSIC~\cite{Schenke:2010nt} (function \texttt{initial\_IPGlasma\_XY\_with\_pi} in \texttt{src/init.cpp}, branch \texttt{public\_stable} at commit \texttt{85f4351} of 13 October 2026, the latest version at the time of writing), \texttt{Initial\_profile 9} reads this file as a boost-invariant initial condition, converts the longitudinal components, and reconstructs $\pi^{\eta_s\eta_s}$ and $\pi^{\tau\mu}$ from the five independent spatial shear components and the flow velocity to enforce tracelessness and transversality. It also initializes the bulk pressure as $\Pi=\varepsilon/3-P_{\rm EOS}(\varepsilon)$, with the pressure evaluated from MUSIC's equation of state after the energy normalization. The option \texttt{Initial\_profile 93} imports energy, flow and shear but omits this bulk pressure. Thus zero bulk pressure in IP-Glasma's conformal decomposition does not mean zero bulk pressure in the standard full-tensor MUSIC initialization.
Boost invariance means that the fields do not depend on $\eta_s$, not that these longitudinal components vanish: $T^{\tau\eta_s}$, $T^{x\eta_s}$ and $T^{y\eta_s}$, and with them $u^{\eta_s}$, $\pi^{\tau\eta_s}$, $\pi^{x\eta_s}$ and $\pi^{y\eta_s}$, are in general nonzero in every cell. They change sign when projectile and target are exchanged ($\eta_s \to -\eta_s$, Section~\ref{sec:val:symmetries}), so that they vanish on average over events only in collisions of identical nuclei.

As a diagnostic, the code also prints $\mathcal E_{\rm L}=\tau\int\dd[2]{\xt} \varepsilon$, the transverse integral of the local-rest-frame energy density. The energy per unit spatial rapidity used in Section~\ref{sec:val:numerical} is instead $\dd{E}/\dd{\eta_s}=\tau\int\dd[2]{\xt} T^{\tau\tau}$; these two integrals generally differ in the presence of flow.

The components of $T^{\mu\nu}$ themselves can be written by setting \texttt{writeTmunu 1}, at the same output times, to \texttt{Tmunu-t<$\tau$>-<id>.ipgt} in a binary format (default) or, with \texttt{writeTmunuBinary 0}, to \texttt{Tmunu-t<$\tau$>-<id>.dat} as text, in GeV/fm$^3$ and in the local frame with $z = \tau\eta_s$. This file follows the format of the kinetic pre-equilibrium code K\o{}MP\o{}ST~\cite{Kurkela:2018wud,Kurkela:2018vqr}, which reads it unchanged: besides $T^{\tau\tau}$, $T^{xx}$, $T^{yy}$ and $\tau^2 T^{\eta_s\eta_s}$, it holds the off-diagonal components with flipped signs, $-T^{\tau x}$, $-T^{\tau y}$, $-\tau T^{\tau\eta_s}$, $-T^{xy}$, $-\tau T^{y\eta_s}$ and $-\tau T^{x\eta_s}$. 

The code can also write the energy density of the IP-Jazma model~\cite{Nagle:2018ybc}, $\varepsilon_J \propto g^2\mu_A^2\, g^2\mu_B^2$, normalized to the same total energy, at rest and without shear stress. This is enabled by setting \texttt{writeJazma 1}, and the files are \texttt{Jazma-Hydro-t<$\tau$>-<id>.dat}.

At fixed Wilson lines, $\varepsilon$ and $\pi^{\mu\nu}$ scale as $1/g^2$, while $u^\mu$ does not depend on $g$ (Section~\ref{sec:conventions}). An overall normalization of $\varepsilon$ and $\pi^{\mu\nu}$ in the hydrodynamic code, such as the factor \texttt{s\_factor} of MUSIC~\cite{Schenke:2010nt}, is therefore equivalent to a change of $g$:  $g^2 \to g^2/\mathtt{s\_factor}$.

\paragraph{Running coupling.}
The classical fields are computed with a fixed coupling $g$. Since the energy density and the gluon number of the evolved fields scale as $1/g^2$ at fixed Wilson lines, a running coupling can be introduced afterwards by multiplying the outputs by
\begin{equation}
  g_f = \frac{g^2}{4\pi \as(Q)}\,, \qquad
  \as(Q) = \frac{4\pi}{\beta_0 \ln\left\{\left[\left(\frac{\mu_0'^2}{\Lambda'^2}\right)^{1/\zeta'} + \left(\frac{Q^2}{\Lambda'^2}\right)^{1/\zeta'}\right]^{\zeta'}\right\}}\,,
  \label{eq:gf}
\end{equation}
the form of Eq.~\eqref{eq:jimwlkalphas} with its own parameters $\mu_0'$ = \texttt{mu0}, $\Lambda'$ = \texttt{LambdaQCD}, $\zeta'$ = \texttt{c} and $N_f$ = \texttt{nFlavors} (\texttt{runningCoupling 1}). The scale is $Q = \kappa Q_s$ with $\kappa$ = \texttt{runningCouplingQsFactor} and either the event-averaged saturation scale in the overlap region, the smaller, the average or the larger of the two nuclei (\texttt{runWithQs}), or the local one of each cell (\texttt{runWithLocalQs 1}); for the gluon spectrum, it can also be the momentum of each mode, $Q = \kappa k_\perp$ (\texttt{runWithKt 1}). With JIMWLK evolution, the $Q_s$ used for this rescaling is the initial saturation scale inferred from the color-charge densities before the evolution, rather than a scale extracted from the evolved Wilson lines. The factor multiplies $\varepsilon$, $\pi^{\mu\nu}$ and $T^{\mu\nu}$ in the output files and the weights of the eccentricities. For the gluon spectrum, a spatially varying $g_f(\mathbf x)$ is applied by multiplying the real-space field amplitudes by $\sqrt{g_f(\mathbf x)}$ before the Fourier transform; it therefore changes the momentum dependence through the transform. With \texttt{runWithKt 1}, the unrescaled fields are transformed and the resulting occupation $n(\mathbf k)$ is multiplied by $g_f(k_\perp)$ mode by mode. These prescriptions do not change the classical evolution itself.

\subsection{Eccentricities}

The spatial eccentricities of the energy density characterize the initial geometry that hydrodynamics converts into flow.
With \texttt{computeEccentricities 1}, they are computed once per event, at the end of the Yang--Mills evolution, and written as one line to \texttt{eccentricities<id>.dat}: $\varepsilon_n$ and $\Psi_n$ for $n = 1, \dots, 6$, the cutoff and the further quantities described below (\texttt{OUTPUT.md} lists all columns). The weights need $\varepsilon$ and $u^\tau$ from the Landau matching (Section~\ref{sec:tmunu}), which the code then performs at $\tau_\text{max}$ also without \texttt{writeHydro 1}.
The code computes them at $\tau_\text{max}$ with the weight $w = \varepsilon u^\tau g_f$ of each cell, leaving out cells with $\varepsilon g_f$ below \texttt{eccentricityCutoff} (default 0.01~GeV/fm$^3$), relative to the weighted centroid:
\begin{equation}
  \varepsilon_n e^{i n \Psi_n} = -\frac{\sum_{\mathbf{x}} w\, r^n e^{i n \varphi}}{\sum_{\mathbf{x}} w\, r^n}\,, \qquad n = 2, \dots, 6\,,
\end{equation}
with $r^3$ instead of $r$ for $n = 1$ following Ref.~\cite{Teaney:2010vd}. The code computes $\varepsilon_n$ as the modulus and the participant-plane angle as $\Psi_n = [\mathrm{atan2}(\langle r^n \sin n\varphi\rangle, \langle r^n \cos n\varphi\rangle) + \pi]/n$, in $[0, 2\pi/n)$. It also writes the rms radius, the area of the cells above the cutoff and the average energy density over them. Since $\varepsilon$ falls off exponentially at the edge of the nuclei, these depend on the cutoff, while the $\varepsilon_n$ hardly do: in the central Pb+Pb event of the example input, the area is 285, 183 and 159~fm$^2$ for cutoffs of $10^{-6}$, 0.01 and 0.1~GeV/fm$^3$, while $\varepsilon_2$ and $\varepsilon_3$ change by less than $3\times10^{-5}$ from 0 to 0.01~GeV/fm$^3$. A cutoff of 0, the default of version 1.x, counts the cells of the vacuum by the sign of the rounding of their energy density.

\subsection{Gluon and hadron spectra}
\label{sec:spectra}

\paragraph{Coulomb gauge.}
The gluon spectrum is defined by the Fourier modes of the fields in Coulomb gauge. The temporal gauge leaves the freedom of $\tau$-independent gauge transformations. At $\tau_\text{max}$ the code uses it to fix the transverse Coulomb gauge, $\partial_i A_i = 0$ ($i = x, y$), so the fields remain in temporal gauge. The code fixes it with the Fourier-accelerated steepest-descent method~\cite{Davies:1987vs}: in each iteration, it computes the lattice divergence $\Delta(\mathbf{x}) = \sum_i [U_i(\mathbf{x}) - U_i(\mathbf{x} - \hat\imath)]$, projects it onto the Lie algebra, $\Gamma = [(\Delta - \Delta^\dagger)/(4i)]_\text{tl}$, and divides it in momentum space by the square of the lattice momentum, computing
\begin{equation}
\tilde\chi(\mathbf{k}) = -\frac{\alpha}{\tilde k^2 + \epsilon}\, \tilde\Gamma(\mathbf{k})\,.
\end{equation}
Here $\alpha=1.5$ is a relaxation factor and $\epsilon=10^{-9}$ regulates the zero mode. Next, all fields are  gauge transformed with $e^{i\chi(\mathbf{x})}$. 

The iteration stops when the average residual $\langle \Tr \Gamma^\dagger \Gamma \rangle/3$ of the projected divergence, before the division by $\tilde k^2$, falls below $10^{-12}\,(a/0.1~\mathrm{fm})^4$. For smooth fields the residual is $\langle \sum_b (g a^2 \partial_i A_i^b)^2 \rangle/24$, so for given physical fields it falls like $a^4$, and this threshold fixes the gauge equally well on every lattice: $\dd{N}/\dd{y}$ of a central Pb+Pb event with hot spots and JIMWLK lies within $0.05\%$ of its converged value from $N = 256$ to 1024 ($L = 30$~fm), after typically 100--600 iterations. A fixed threshold of $10^{-9}$, as in version 1.x, gave errors of $-0.5\%$, $-1.1\%$, $+5.7\%$ and $-3.6\%$ for $N = 256$, 512, 768 and 1024. The iteration also stops with a warning in two further cases: if the residual has not reached a new minimum in 500 consecutive iterations, the algorithm has stagnated and stops early; and after 4000 iterations in total, as a hard cap, if convergence is extremely slow. In neither case has the gauge been fixed to the required precision. Like all steps with Fourier transforms, the gauge fixing is periodic also for nuclei (Section~\ref{sec:conventions}), which speeds up its convergence.

\paragraph{Gluon spectrum from electric fields.}
The code counts the gluons in transverse Coulomb gauge in one of two ways. In the first, that of version 1.x (\texttt{gluonSpectrum}\allowbreak\texttt{Estimator 0}), the number of gluons in a mode follows from its electric field and, assuming equipartition with the magnetic field, is twice the electric energy divided by the frequency, as for free fields~\cite{Krasnitz:1999wc,Lappi:2003bi}. The code then computes, at $\tau_\text{max}$ and with the Fourier transform of Eq.~\eqref{eq:fourier},
\begin{equation}
  n(\mathbf{k}) = \frac{2}{\omega(\mathbf{k}) N^2} \left[ \frac{g^2}{\tau} \sum_i \Tr\left(\tilde E_i(\mathbf{k})\, \tilde E_i(-\mathbf{k})\right) + \tau \Tr\left(\tilde\pi(\mathbf{k})\, \tilde\pi(-\mathbf{k})\right) \right],
\end{equation}
with the lattice dispersion relation of massless gluons, $\omega = \tilde k$ of Eq.~\eqref{eq:latticemomentum}. This estimator leaves out the modes on the edge of the Brillouin zone, $k_x = -\pi/a$ or 
$k_y = -\pi/a$ (array indices $m_x = 0$ or $m_y = 0$ of 
Eq.~\eqref{eq:fourier}), since the code pairs each mode with 
the one at index $(N - m_x, N - m_y)$, which lies outside the 
array for $m_x = 0$ or $m_y = 0$. 

The gluon multiplicity and energy per unit rapidity are $\dd{N}/\dd{y} = \sum_{\mathbf{k}} n(\mathbf{k})$ and $\dd{E}/\dd{y} = \sum_{\mathbf{k}} \omega(\mathbf{k})\, n(\mathbf{k})$; we write $\dd{E}/\dd{y}$ for this energy of the gluons and $\dd{E}/\dd{\eta_s}$ for the energy from $T^{\mu\nu}$ (Section~\ref{sec:tmunu}). The spectrum $\dd{N}/\dd{y}\dd[2]{k_\perp} = 
(L/2\pi)^2 \langle n(\mathbf{k}) \rangle$ is the average of 
$n(\mathbf{k})$ over the modes in 100 bins of $\tilde k$ up to 
$2\sqrt{2}/a$, the corner of the Brillouin zone. The physical transverse momentum of a mode is its lattice momentum, $k_\perp = \tilde k$. With \texttt{usePseudoRapidity 1}, the multiplicities are converted to pseudorapidity with the Jacobian of Section~\ref{sec:ipsat}.
The ultraviolet sensitivity after JIMWLK evolution, and the distinction between a finite-window spectral slope and an asymptotic convergence criterion, are discussed in Section~\ref{sec:val:numerical}.

\paragraph{Projection onto the free Bjorken modes.}
The electric-field estimator above assumes that electric and magnetic 
energy are in equipartition, which holds only on average over the 
oscillation of a mode, i.e.\ for $k\tau \gg 1$. The glasma fields, 
however, start in phase at $\tau = 0$, so the modes oscillate 
coherently. For the free boost-invariant modes regular at $\tau = 0$, 
the transverse mode $A_T \propto J_0(k\tau)$ and the longitudinal mode 
$\phi \propto \tau J_1(k\tau)$, so the estimator gives $\pi k\tau\, 
J_1^2(k\tau)$ and $\pi k\tau\, J_0^2(k\tau)$ times the true gluon 
number, respectively, which oscillate between 0 and 2 for $k\tau\gg1$, rather than staying constant.

With \texttt{gluonSpectrumEstimator 1} (the default), the code 
avoids this bias by projecting the fields onto the positive-frequency 
free Bjorken modes, following the definition of the gluon number used 
in classical-statistical simulations of the expanding 
glasma~\cite{Berges:2013eia,Berges:2013fga} for rapidity wave number 0. 
The idea is to decompose each mode into its positive- and 
negative-frequency parts; the occupation number is the squared modulus 
of the positive-frequency amplitude, which is $\tau$-independent for 
free fields and therefore free of the coherent oscillation.

Concretely, for each lattice momentum $\mathbf{k}$ one defines canonical coordinates $(q,p)$. The transverse potential is extracted from each gauge-fixed link as
\begin{equation}
  q_i = \frac{1}{g}\left[\frac{U_i-U_i^\dagger}{2i}\right]_{\rm tl}\,,
\end{equation}
which equals $\theta_i/g$ to leading order for $U_i=e^{i\theta_i}$, rather than using an exact matrix logarithm. Together with $p^i=gE^i$, it is projected transverse to the lattice momentum $(1-e^{-ik_j a})/a$ of the Coulomb condition to give $(q_T,p_T)$. The longitudinal pair is $(q_{\eta_s},p_{\eta_s})=(\phi,\pi)$.
With $H_n \equiv H_n^{(2)}(\tilde{k}\tau)$ the Hankel functions of 
the second kind, which describe the positive-frequency (outgoing) 
free Bjorken modes, the positive-frequency Wronskians
\begin{equation}
  W_T = \frac{\sqrt\pi}{2} \left[ -\tilde k\tau\, H_1^*\, q_T - H_0^*\, p_T \right], \qquad
  W_{\eta_s} = \frac{\sqrt\pi}{2} \left[ -\tilde k H_0^*\, q_{\eta_s} + \tau H_1^*\, p_{\eta_s} \right]
\end{equation}
give the gluon occupation number
\begin{equation}
  n(\mathbf{k}) = \frac{1}{N^2}\sum_a \left(|W_T^a|^2 + |W_{\eta_s}^a|^2\right),
\end{equation}
where the sum runs over the eight color components $a$.
For free fields $n(\mathbf{k})$ is independent of $\tau$ at all $k\tau$. At $k\tau\gg1$ it agrees with the electric-field estimator after averaging over the coherent oscillations; an individual electric-field mode continues to oscillate at late times.
In the dilute limit (Section~\ref{sec:val:dilute}), its spectrum lies $1.2 \pm 0.2\%$ above the late-time leading order at $\tau = 0.1$, 0.2 and 0.5~fm alike, and $\dd{N}/\dd{y}$ is the same at all three times to six digits, while $2|E|^2/\omega$ gives $0.8 \pm 0.2\%$, $20.0 \pm 0.1\%$ and $14.8 \pm 0.4\%$ more.

\paragraph{Hadron spectra.}
Charged-hadron spectra are computed with \texttt{writeHadronSpectrum 1} (requires \texttt{computeGluonMultiplicity 1}) and obtained by fragmenting the gluons with the KKP fragmentation functions at next-to-leading order~\cite{Kniehl:2000fe},
\begin{equation}
  \frac{\dd{N_h}}{\dd{y}\dd[2]{p_T}} = \int_{0.05}^{1} \frac{\dd{z}}{z^2}\, D_{g \to h}\!\left(z, Q = \frac{p_T}{z}\right) \frac{\dd{N_g}}{\dd{y}\dd[2]{k_\perp}}\bigg|_{k_\perp = p_T/z}\,,
\end{equation}
for $h^+ + h^-$ (or, if \texttt{usePseudoRapidity 1}, the sum of pions, kaons and protons, each with the Jacobian of its mass), with the fragmentation scale set to the gluon momentum and kept above the starting scale $\sqrt{2}$~GeV of the parametrization. The gluon spectrum is interpolated linearly between the bin centers, and the $z$ integral is computed with a cubic spline on 6001 points, for $p_T$ up to 20~GeV.

\paragraph{Multiplicity estimators.}
Before the evolution, the code also writes estimators of the gluon multiplicity from the initial state alone, such as $Q_{s,\min}^2 S_T$~\cite{Lappi:2011gu,Schenke:2013dpa}, the overlap area weighted with the smaller saturation scale (Section~\ref{sec:geometry}), which can be used to select high-multiplicity events without evolving them.

\section{Code structure and usage}
\label{sec:code}

IP-Glasma is written in C++17. It consists of 71 source files (34 \texttt{.cpp} files, 36 headers and one CUDA file) with about 16\,500 lines of code, not counting comments and blank lines, and depends on FFTW~\cite{Frigo:2005zln} and GSL~\cite{Galassi:2009}; the Message Passing Interface (MPI) and OpenMP are optional. This section describes how the code is built and run, with an example, how it is organized and parallelized, how runs are made reproducible, its input and output, and how it is tested. The repository documents every input parameter (\texttt{README.md}), every output file (\texttt{OUTPUT.md}) and every class and function (Doxygen); this documentation is also available online (Section~\ref{sec:intro}).

\subsection{Building and running}
\label{sec:building}

The code needs a C++17 compiler, CMake (3.10 or later), FFTW~3 and GSL; MPI is used if CMake finds it, and OpenMP with all compilers except Apple Clang. The script \texttt{compile\_IPGlasma.sh} builds the code with CMake and installs the executable in the root of the repository; the build can also be done with CMake directly. The build type is \texttt{Release} (\texttt{-O3}) by default. The CMake options \texttt{disableMPI}, \texttt{unittest} and \texttt{IPGLASMA\_DETERMINISTIC\_FFT} build the code without MPI, build the unit tests, and enable the reproducible Fourier transforms of Section~\ref{sec:random}, respectively. The nucleon configurations of Section~\ref{sec:geometry}, of the light nuclei and of Au and Pb, are downloaded separately, about 100~MB. The following commands build the code, download the configurations, and run one event, and then 4 MPI ranks with 10 events each:
\begin{cli}
git clone https://github.com/schenke/ipglasma.git
cd ipglasma
git checkout 2.0.0
./compile_IPGlasma.sh
(cd nucleusConfigurations && bash download_nucleusTables.sh)
./ipglasma --version
./ipglasma input
mpirun -np 4 ./ipglasma input 10
\end{cli}
The input file \texttt{input} of the repository is the example of Section~\ref{sec:example}. File names in an input file are relative to the working directory, where the output is written, except for the Wilson-line files, which are read from and written to the directory \texttt{wilsonLinePath} under names formed from the seed and the event. A Docker image with the compiled code and the configuration files, which can also be run with Apptainer, is built from \texttt{docker/Dockerfile}.

\paragraph{Version.}
The version of the code is set in \texttt{CMakeLists.txt}; it is 2.0.0 for the code described here. Builds from a git checkout also record, at every build, the output of \texttt{git describe -{}-tags -{}-always -{}-dirty}: the nearest tag, the number of commits since it, the abbreviated hash of the commit and the mark \texttt{dirty} for uncommitted changes, e.g.\ \texttt{IP-Glasma 2.0.0 (git 2.0.0-14-g1a2b3c4)}; a copy of the code without its own git history, e.g.\ a release archive, has only the version. \texttt{ipglasma -{}-version} prints this line and exits; the program also prints it at start-up and writes it into the header of \texttt{usedParameters<id>.dat}, so the outputs of a run can be traced back to the commit that produced them, also between releases.

\subsection{Example run}
\label{sec:example}

The input file \texttt{input} of the repository, run with \texttt{./ipglasma input} as above, describes Pb+Pb collisions at $\sqrt{s_{NN}} = 5.02$~TeV with the IP-Glasma parameters of Refs.~\cite{Mantysaari:2025tcg,Mantysaari:2022sux}, with impact parameters between 0 and 20~fm, sampled with a probability density $\propto b$ (Section~\ref{sec:geometry}). The nucleons are sampled from the Woods--Saxon profile of Pb, at least 0.9~fm apart, so the run does not need the configuration files, and each consists of three hot spots of width $B_q = 0.3$~GeV$^{-2}$, at least 0.2582~fm apart, with fluctuating saturation scales (\texttt{smearQs 1}, $\sigma = 0.7$). The Wilson lines are built at $x = 0.01$, with $N_y = 50$, $\tilde m = 0.4$~GeV and $Q_s/(g^2\mu) = 0.643$, and evolved with JIMWLK, with running coupling (square-root prescription) and $\Delta s = 0.003$, to $x = 1.29 \times 10^{-4}$, on a lattice with $N = 800$ and $L = 30$~fm ($a = 0.0375$~fm); the fields after the collision are evolved to $\tau_\text{max} = 0.4$~fm, where the initial condition for hydrodynamics is written. 

With \texttt{seed -1}, every run draws its own seed. A central event takes about 3.5 minutes with 8 OpenMP threads on a node with AMD EPYC 7643 processors (1.7 minutes with 48 threads), three quarters of it in the JIMWLK evolution, and 2.4~GiB of memory.

\begin{figure}[t]
\centering
\includegraphics[width=\linewidth]{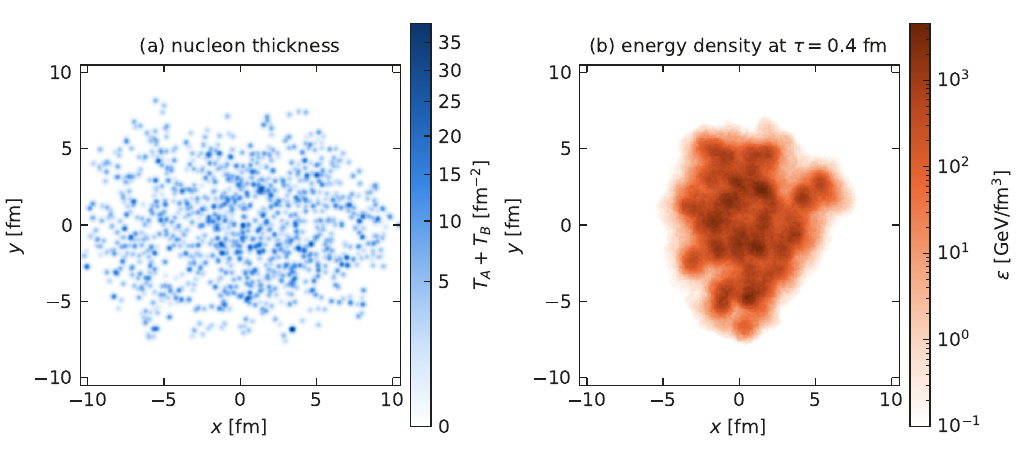}
\caption{One Pb+Pb event of the example input, with the \texttt{seed} 13  and the impact parameter fixed to 7~fm along $x$ ($b = 7.01$~fm on the lattice, setting \texttt{bMin} and \texttt{bMax} both equal to 7, \texttt{rotateReactionPlane 0} as in the input), $N_\text{part} = 238$. (a) The summed thickness $T_A + T_B$ of the nucleons of both nuclei at the lattice sites ($N = 800$, $L = 30$~fm), from the geometry files of the Wilson lines (\texttt{writeWilsonLines 1}), on a square-root color scale; each nucleon consists of three hot spots. (b) The Landau-matched energy density at $\tau_\text{max} = 0.4$~fm, after the JIMWLK evolution to $x = 1.29 \times 10^{-4}$, from \texttt{epsilon-u-Hydro-TauHydro-0.dat} on its $340^2$ grid, on a logarithmic color scale.}
\label{fig:example}
\end{figure}

The program prints the median $g^2\mu a$ of the event before the JIMWLK evolution, 0.48 for the event of Figure~\ref{fig:example}; the evolution raises $Q_s$ by a factor of about 1.8.
Which lattice spacing a run needs depends on the observables of interest (Section~\ref{sec:val:numerical}): for the hot spots of the example input, $\dd{N}/\dd{y}$ needs $a \lesssim 0.03$~fm to come within 5\% of the finest lattice studied, while $\dd{E}/\dd{\eta_s}$ with JIMWLK is not converged even on the finest lattices studied, so the lattice spacing has to be checked for the observables of each application.
An event with id \texttt{<id>} writes the following files, which \texttt{OUTPUT.md} describes in detail:
\begin{itemize}
  \item  \texttt{usedParameters<id>.dat}: the parameters of the event in input-file syntax, its seed, impact parameter, $N_\text{part}$ and $N_\text{coll}$;
  \item \texttt{NpartList\textit{I}.dat} and \texttt{NcollList\textit{I}.dat}: the positions of the nucleons, whether they are protons and whether they collided, and the positions of the binary collisions;
  \item \texttt{NgluonEstimators<id>.dat}: the multiplicity estimators of the initial state, e.g.\ $Q_{s,\min}^2 S_T$ (Section~\ref{sec:observables});
  \item \texttt{epsilon-u-Hydro-TauHydro-<id>.dat}: $\varepsilon$, $u^\mu$ and $\pi^{\mu\nu}$ at $\tau_\text{max}$ on a grid of $340^2$ points over 34~fm, which leaves room for the hydrodynamic expansion beyond the lattice, the initial condition for MUSIC (Section~\ref{sec:tmunu}), with \texttt{writeHydro 1}.
\end{itemize}
Further outputs are switched on in the input file: e.g.\ with \texttt{writeWilsonLines 2}, the Wilson lines of the projectile and the target at $x = 1.29 \times 10^{-4}$ in binary format (\texttt{WilsonLine\_x\_<x>\_<n>}, 92~MB each at $N = 800$; with \texttt{writeWilsonLines 1} as text, 235~MB; with \texttt{jimwlkSaveSnapshots 1} also at $x = 0.01$ and at the snapshots of the JIMWLK evolution) and the geometry files \texttt{WilsonLineGeometry\_<n>} with the nucleons, $g^2\mu^2$ and $T_p$ of each nucleus on the lattice; with \texttt{computeEccentricities 1}, $\varepsilon_n$ and $\Psi_n$ in \texttt{eccentricities<id>.dat} (Section~\ref{sec:observables}); and with \texttt{computeGluonMultiplicity 1}, $\dd{N}/\dd{y}$ and the gluon spectrum in \texttt{NpartdNdy-t<$\tau$>-<id>.dat} and \texttt{gluonMultiplicity\allowbreak <id>.json} (Section~\ref{sec:spectra}).
Figure~\ref{fig:example} shows one event of this input, with the impact parameter fixed to 7~fm. The energy density is produced where the two nuclei overlap, and the hot spots make it lumpy.

\subsection{Program flow and classes}

\paragraph{One event.}
The executable \texttt{ipglasma} reads and checks the input file once, seeds the random-number generator, and then generates the requested number of events one after the other. For each event, it
\begin{enumerate}
  \item reads or draws (with a posterior file) the parameter set of the event (Section~\ref{sec:geometry}), and writes the parameters of the event to \texttt{usedParameters<id>.dat};
  \item builds the Wilson lines of both nuclei: it samples the nuclei, with \texttt{runEvolution 1} together with the impact parameter until they collide (Section~\ref{sec:geometry}), computes the color-charge densities from the $Q_s$ table (Section~\ref{sec:ipsat}) and the Wilson lines from them (Section~\ref{sec:wilsonlines}); alternatively, it reads Wilson lines and their geometry from files;
  \item evolves the Wilson lines with JIMWLK, if requested, and writes them (Section~\ref{sec:jimwlk});
  \item with \texttt{runEvolution 1}, shifts the nuclei by the impact parameter, solves for the fields in the forward light cone (Section~\ref{sec:collision}) and evolves them, measuring the observables at the output times and at $\tau_\text{max}$ (Sections~\ref{sec:evolution} and~\ref{sec:observables});
  \item optionally collects the text output of the event in an HDF5 file.
\end{enumerate}
With \texttt{runEvolution 0}, an event ends after its Wilson lines are built, e.g.\ to produce Wilson lines for other codes.

\paragraph{Classes.}
Table~\ref{tab:classes} lists the classes and where they are used. Each stage of the calculation has its own class, which receives the lattice, the parameters and, where needed, the random-number generator from the main program. \texttt{Init} carries out the second step above; it owns the $Q_s$ table, the sampler of the nucleon positions and the collision geometry, and stores the nucleons of the event. The observables that do not need any state of their own, such as $T^{\mu\nu}$ and the eccentricities, are free functions in namespaces. 

The nucleon substructure is a small class hierarchy: \texttt{NucleonModel::create()} returns the model selected by \texttt{nucleonModel}, which samples a \texttt{NucleonProfile} for every nucleon, so a new model only needs a new subclass and an entry in \texttt{create()}. All parameters are held by one object of the class \texttt{Parameters}, whose public members are grouped by topic and named like their input keys, e.g.\ \texttt{param->lattice.size}; two further groups hold the values set during a run, e.g.\ the time step, and during an event, e.g.\ the impact parameter and $N_\text{part}$.

\begin{table}[t]
\centering
\caption{The classes of IP-Glasma by stage of the calculation, with the sections that describe them. \texttt{EnergyMomentumTensor}, \texttt{Eccentricity}, \texttt{Fragmentation} and \texttt{su3} are namespaces of free functions, and \texttt{RunningCoupling.cpp} is a file of free functions; all others are classes.}
\small
\begin{tabular}{>{\raggedright\arraybackslash}p{0.24\linewidth} >{\raggedright\arraybackslash}p{0.56\linewidth} l}
  \hline
  Stage & Classes and namespaces & Section \\
  \hline
  Input & \texttt{InputFile}, \texttt{Parameters} (\texttt{ParameterTable.cpp}) & \ref{sec:code} \\
  Nuclear geometry & \texttt{Glauber}, \texttt{NucleusSampler}, \texttt{NucleonModel}, \texttt{NucleonProfile}, \texttt{CollisionGeometry} & \ref{sec:geometry} \\
  Color-charge densities & \texttt{Init}, \texttt{NuclearQsTable} & \ref{sec:ipsat} \\
  Wilson lines & \texttt{Init}, \texttt{FFT} & \ref{sec:wilsonlines} \\
  JIMWLK evolution & \texttt{JIMWLK}, \texttt{WilsonLineIO} & \ref{sec:jimwlk} \\
  Forward light cone & \texttt{ForwardLightCone} & \ref{sec:collision} \\
  Yang--Mills evolution & \texttt{Evolution} & \ref{sec:evolution} \\
  Observables & \texttt{EnergyMomentumTensor}, \texttt{MyEigen}, \texttt{RunningCoupling.cpp}, \texttt{Eccentricity}, \texttt{GluonMultiplicity}, \texttt{GaugeFix}, \texttt{Fragmentation} & \ref{sec:observables} \\
  Lattice and SU(3) & \texttt{Lattice}, \texttt{Cell}, \texttt{Matrix}, \texttt{su3}, \texttt{Group} & \ref{sec:conventions}, \ref{app:su3exp} \\
  GPU & \texttt{Backend} (CUDA, OpenCL, host), \texttt{WilsonLineDevice}, \texttt{JimwlkDevice}, \texttt{YangMillsDevice}, \texttt{GaugeFixDevice} & \ref{sec:gpu} \\
  Infrastructure & \texttt{Random}, \texttt{FFT}, \texttt{PrettyOstream}, \texttt{Profiler} & \ref{sec:code} \\
  \hline
\end{tabular}
\label{tab:classes}
\end{table}

\paragraph{Data layout.}
The class \texttt{Lattice} holds the fields of Section~\ref{sec:conventions} as eight contiguous arrays of SU(3) matrices, nine complex numbers in double precision (144 bytes) per site, in the site order of Section~\ref{sec:conventions}; arrays are reused between the stages of an event, e.g.\ those of $V_A$ and $V_B$ for $E^x$ and $E^y$. The eight fields take $1152\, N^2$ bytes, 75~MB for $N = 256$ and 300~MB for $N = 512$. The scalar quantities of each site, $g^2\mu^2$ and $T_p$ of both nuclei, the components of $T^{\mu\nu}$, $\varepsilon$, $u^\mu$ and $\pi^{\mu\nu}$, are stored in one object of the class \texttt{Cell} per site, and the lattice also holds the neighbor tables.

\subsection{Parallelization}

\paragraph{OpenMP.}
Within an event, the code is parallelized with OpenMP. Almost all of the work is done in loops over the lattice sites with independent iterations, e.g.\ the light-cone initial condition for each link, the updates of the evolution, the computation of $T^{\mu\nu}$ and the Landau matching of each cell; the threads share these loops. FFTW runs single-threaded; instead, the code transforms up to 16 independent components of a field with one plan, e.g.\ the eight color components of a layer of color charges, and parallelizes the copying to and from the FFTW buffers. The normal random numbers are drawn in parallel blocks (Section~\ref{sec:random}). Without OpenMP the code runs serially. 

Several steps, e.g.\ the computation of the Wilson lines, alternate short parallel loops with short serial sections, during which idle threads fall asleep with the default wait policy of GCC's OpenMP runtime. With one thread per physical core, \texttt{OMP\_WAIT\_POLICY=active}, \texttt{OMP\_PROC\_BIND=close} and \texttt{OMP\_PLACES=cores}, a central Pb+Pb event with hot spots at $N = 256$ without JIMWLK takes 1.8--1.9~s with 8 threads, compared with 2.0--2.5~s with the default policy and 8~s with one thread, with identical results. Active waiting keeps the idle cores busy, so it should not be used when the threads of all ranks together exceed the number of cores.

\paragraph{MPI.}
MPI distributes events. Each of the $n_\text{ranks}$ ranks generates the requested number of events per rank, so a run produces $n_\text{ranks}$ times this number of events. The ranks do not exchange data. Event $i_\text{ev} = 0, 1, \dots$ of rank $r$ gets the event id $r + i_\text{ev}\, n_\text{ranks}$, which labels its output files, and each rank has its own random-number stream (see below), so they independently sample the full event. The ranks wait for each other only at the end of the run, before rank 0 merges the HDF5 files, so a run takes as long as its slowest rank. With several ranks of several threads on one node, each rank has to be bound to cores of its own, since otherwise the threads of all ranks are bound to the same cores; \texttt{README.md} gives the options of Open MPI and SLURM.

\subsection{Running on a GPU}
\label{sec:gpu}
The four stages that take almost all of the time of an event can run on a GPU: the computation of the Wilson lines of the nuclei (Section~\ref{sec:wilsonlines}), the JIMWLK evolution (Section~\ref{sec:jimwlk}), the time steps of the classical Yang--Mills evolution and the Coulomb gauge fixing of the gluon spectrum. Everything else, the nuclei, the light-cone fields, $T^{\mu\nu}$, the Landau matching, the spectra and all output, stays on the CPU, and the input and output files do not change. The kernels of these stages are written once, in the common subset of C, CUDA C++ and OpenCL C, and compiled for three backends: CUDA for NVIDIA GPUs, with cuFFT for the Fourier transforms; OpenCL for other devices, among them the GPUs of Apple M processors, with a mixed-radix FFT of its own; and the CPU itself, which runs the same kernels to test them. 

The backend, the precision (double or single) and the stages on the GPU are chosen at run time with environment variables; without them the code runs on the CPU.
The CUDA and OpenCL backends are built with the CMake options \texttt{-DIPGLASMA\_CUDA=ON} and \texttt{-DIPGLASMA\_OPENCL=ON}, and a run uses the GPU with \texttt{IPGLASMA\_DEVICE=cuda} or \texttt{opencl}; the README describes the other environment variables.

By default, the Gaussian random numbers of the color charges and of the JIMWLK noise are drawn on the CPU from the random-number stream of the run, as in a CPU run, and copied to the GPU, so that a GPU run gives the same event as the CPU run with the same seed. They can instead be drawn on the GPU with a counter-based generator (Threefry-2$\times$32~\cite{Salmon:2011}), which gives statistically equivalent events but not the same ones. The environment variable \texttt{IPGLASMA\_DEVICE\_NOISE} chooses between the two (\texttt{host}, the default, or \texttt{device}; see the README).

The fields of the JIMWLK evolution, the gauge-fixing field and the color charges are real fields, or the eight real coefficients of Hermitian traceless matrices, so two of them are transformed together as one complex field: with $Z = \mathcal{F}(A + iB)$, $\mathcal{F}(A)(\mathbf{k}) = [Z(\mathbf{k}) + Z(-\mathbf{k})^*]/2$ and $\mathcal{F}(B)(\mathbf{k}) = [Z(\mathbf{k}) - Z(-\mathbf{k})^*]/(2i)$. A JIMWLK step then takes 24 complex Fourier transforms on the GPU instead of the 51 of the CPU code (Section~\ref{sec:jimwlk}). In single precision, the GPU moves the Wilson lines and links back toward SU(3) after every step, and the fields it returns are projected onto SU(3) in double precision on the CPU, since a non-unitary error of the links gives the vacuum a spurious energy density.

\subsection{Random numbers and reproducibility}
\label{sec:random}

\paragraph{Random-number generator.}
The principal random-number generator on each MPI rank is the 64-bit Mersenne Twister MT19937-64~\cite{Matsumoto:1998,Nishimura:2000}; additional generators for specific tasks are described below and in Section~\ref{sec:gpu}. Rank 0 is seeded with \texttt{seed}, and rank $r > 0$ with a seed derived from \texttt{seed} and $r$ by SplitMix64, kept to 53 bits so that it can itself be given as \texttt{seed} to repeat the stream of that rank in one process; a run with one process therefore uses \texttt{seed} directly. The mixing avoids the systematic overlaps of a simple additive rank seed, but does not guarantee globally distinct seeds or nonoverlapping random-number streams across arbitrary runs. In particular, supplying a derived rank seed to rank 0 deliberately reproduces that rank's stream. With \texttt{seed -1}, rank 0 draws one seed for the run from the system's entropy source and prints it, and it takes the place of $-1$ everywhere, also in the file names and in \texttt{usedParameters<id>.dat}, so that a run with this seed repeats the run. Alternatively, rank $r$ takes the $(r+1)$-th number of a file of seeds (\texttt{useSeedList 1}). 

Normal random numbers are generated with the polar Box--Muller method, which uses two uniform numbers per pair of normal numbers and rejects pairs outside the unit circle. The events of a rank use consecutive parts of its stream, so an event depends on the events generated before it on the same rank. The Poisson-distributed numbers of hot spots (\texttt{NqFluc}) come from a second generator of GSL, seeded with the same seed, and the restarts of the light-cone solver from a separate, stateless generator (Section~\ref{sec:collision}). With \texttt{colorChargeSeed} $\geq 0$, the color charges come from a further MT19937-64 generator, seeded with $s_c = h(h(s_\text{cc} \oplus k) \oplus e)$ of the 
\texttt{colorChargeSeed} value $s_\text{cc}$, a fixed constant $k$ 
and the event id $e$, and the JIMWLK noise from another one, seeded with $h(s_c)$ (Section~\ref{sec:wilsonlines}). Here $h$ is the SplitMix64 mixing function and $\oplus$ the bitwise exclusive or. Even when \texttt{colorChargeSeed} and \texttt{seed}
have the same value, the color-charge and JIMWLK generators use the
separately derived seeds $s_c$ and $h(s_c)$, respectively. This helps
avoid accidental reuse of the main generator's random-number stream,
but does not guarantee that the resulting sequences never overlap.

\paragraph{Block generation.}
The Wilson lines need $8 N^2 N_y$ normal numbers per nucleus and the JIMWLK evolution $16 N^2$ per step. They are drawn in blocks, in parallel except for the cheap serial recurrence of the generator, such that a block contains exactly the numbers that single draws would give, in the same order, for any number of threads, and leaves the generator in the same state (the algorithm is documented with \texttt{Random::gaussBulk} in the code).

\paragraph{Bit-identical runs.}
Apart from the random numbers, results can depend on the order of floating-point operations. In everything the code writes to files, each iteration of a parallel loop writes only its own site, and sums over the lattice are computed in a fixed order; only diagnostic averages printed to the screen use OpenMP reductions. The remaining source of differences is FFTW, which by default chooses the algorithm for each transform by timing candidates when a plan is made (\texttt{FFTW\_MEASURE}). Its choice can differ from run to run, and different algorithms round differently, at the level of $10^{-14}$. With the CMake option \texttt{IPGLASMA\_DETERMINISTIC\_FFT}, the first run stores the chosen plans in a wisdom file in its working directory, and later runs that find the file reuse them. For CPU runs with identical inputs and seeds, the same MPI rank count and event ordering, the same executable and floating-point environment, the same FFTW version and build, the same machine, and the same wisdom file, the reported checks give bit-identical output files independent of the number of OpenMP threads. This is not a bitwise-reproducibility guarantee across CPU and GPU backends or across different builds or machines.
Otherwise, reruns differ at the level of rounding, which changes $\dd{N}/\dd{y}$ by up to $0.04\%$ through the light-cone solver (Section~\ref{sec:collision}). To compare runs, with the environment variable \texttt{IPGLASMA\_FINGERPRINT} the code writes a fingerprint of the final lattice of every event to the file \texttt{ipglasma\_fingerprint\_rank<rank>.tsv}: a hash of the raw bits of every field, with its mean, rms, minimum and maximum. 

By default the code is compiled without fast-math optimizations, which would change the rounding and disable the checks for NaN.

\subsection{Input}
\label{sec:input}

\paragraph{Input file.}
The input file lists one parameter per line as \texttt{key value}; \texttt{\#} starts a comment, and physical quantities are given in the units of Section~\ref{sec:conventions}. The input is checked completely before the first event: unknown keys, keys given twice, missing required keys, malformed values (e.g.\ \texttt{256.0} for an integer, or \texttt{2} for an on/off switch), values outside their allowed range and inconsistent combinations of parameters are errors. All errors are reported at once, with their line numbers, and the run stops. For an unknown key, the code suggests the closest valid one, and keys renamed or removed in version 2.0 are reported with their replacement.

\paragraph{Parameter table.}
The file \texttt{src/ParameterTable.cpp} defines all input parameters in one table, with their key, the member of \texttt{Parameters} they set, their default value, the condition under which they are used, and the checks of their values; for example, the entry of the lattice size requires a positive even integer. Of the 113 parameters, 22 are optional with a default value, and 63 are only read when the setting they belong to is on, e.g.\ the parameters of the JIMWLK evolution with \texttt{useJIMWLK 1}; otherwise they can be left out, and are ignored if given. Reading, checking, the detection of unknown keys and the output of the used parameters all follow from this table, so a new parameter needs only a table entry and its documentation. Checks that involve several parameters, e.g.\ that a fluctuating $x$ is not combined with JIMWLK or that the output times lie before $\tau_\text{max}$, are made once all values are read.

\paragraph{Used parameters.}
Each event writes the values of all parameters it used to the file \texttt{usedParameters<id>.dat}, in input-file syntax and with every value written such that it reads back exactly, after a header with the version of the code that wrote it (see below) and followed by its random seed and collision geometry as comments. The file is a valid input file, which gives a run with the same parameters (with \texttt{seed -1}, the seed that was drawn), but it does not reproduce the event, since the random numbers also depend on the rank and on the events generated before it on the same rank.

\subsection{Output}

\paragraph{Output files.}
Table~\ref{tab:outputs} lists the output files; each of them except \texttt{usedParameters<id>.dat} has its own switch, and \texttt{OUTPUT.md} describes when it is written, its layout, columns and units. The names of the files of an event contain its id, or for the Wilson lines a number derived from it, and those written at several proper times also the time. Most files are text; the $T^{\mu\nu}$ files, \texttt{initialWilsonLines<id>.ipgw} and the geometry files have binary formats that start with a format name and a JSON header describing the content, in little-endian byte order, while the binary Wilson-line files, also those written during the JIMWLK evolution, have the plain header described below. The Python scripts in \texttt{utilities/} read the $T^{\mu\nu}$ files into arrays and compute the eccentricities of an energy-density grid.

\begin{table}[t]
\centering
\caption{The output files of IP-Glasma, with the input parameter that switches them on and their content. \texttt{<id>} is the event id, \texttt{<$\tau$>} the proper time in fm, \texttt{<x>} the Bjorken $x$ and \texttt{<n>} the number of the Wilson-line file. The files are described in Sections~\ref{sec:geometry}--\ref{sec:observables} and in \texttt{OUTPUT.md}.}
\small
\begin{tabular}{>{\raggedright\arraybackslash}p{0.37\linewidth} >{\raggedright\arraybackslash}p{0.33\linewidth} >{\raggedright\arraybackslash}p{0.19\linewidth}}
  \hline
  File & Switch & Content \\
  \hline
  \texttt{usedParameters<id>.dat} & always & parameters, seed, geometry \\
  \texttt{WilsonLine[\_x\_<x>]\_<n>[.txt]} & \texttt{writeWilsonLines} & $V_A$ or $V_B$ \\
  \texttt{WilsonLineGeometry\_<n>} & \texttt{writeWilsonLineGeometry} & nucleons, $g^2\mu^2$, $T_p$ \\
  \texttt{initialWilsonLines<id>.ipgw} & \texttt{writeWilsonLineSnapshot} & $V_A$ and $V_B$ \\
  \texttt{NpartList<id>.dat}, \texttt{NcollList<id>.dat} & \texttt{writeNpartList}, \texttt{writeNcollList} & nucleons, binary collisions \\
  \texttt{NgluonEstimators<id>.dat} & \texttt{writeNgluonEstimators} & multiplicity estimators \\
  \texttt{epsilon-u-Hydro-*-<id>.dat} & \texttt{writeHydro} & $\varepsilon$, $u^\mu$, $\pi^{\mu\nu}$ \\
  \texttt{Tmunu-t<$\tau$>-<id>.ipgt} (\texttt{.dat}) & \texttt{writeTmunu} & $T^{\mu\nu}$ \\
  \texttt{Jazma-Hydro-t<$\tau$>-<id>.dat} & \texttt{writeJazma} & $\varepsilon_J$ \\
  \texttt{eccentricities<id>.dat} & \texttt{computeEccentricities} & $\varepsilon_n$, $\Psi_n$ \\
  \texttt{NpartdNdy-t<$\tau$>-<id>.dat}, \texttt{gluonMultiplicity<id>.json} & \texttt{computeGluonMultiplicity} & $\dd{N}/\dd{y}$, gluon spectrum \\
  \texttt{multiplicityHadrons<id>.dat} & \texttt{writeHadronSpectrum} & hadron spectra \\
  \texttt{RESULTS.h5} & \texttt{writeOutputsToHDF5} & collected text files \\
  \hline
\end{tabular}
\label{tab:outputs}
\end{table}

\paragraph{Wilson-line files.}
The Wilson lines are written to the directory \texttt{wilsonLinePath}, in text or binary format (\texttt{writeWilsonLines 1} or \texttt{2}). A binary file holds a header with $N$, $N_c$, $L$, $a$ and $x$, followed by the $9 N^2$ complex matrix elements of $V$ in double precision, in the site order of Section~\ref{sec:conventions} and in the byte order of the machine; a text file holds one line per site with its indices $i$, $j$ and the 18 real numbers of $V$, with a blank line after each $i$. A file is named after its $x$ and the number $n = 2\,(s\, N_\text{ev} + i) + i_A$, with the seed $s$ (with \texttt{seed -1}, the drawn one), the number of events $N_\text{ev}$ of the run, the event id $i$, and $i_A = 1$ for the projectile and 2 for the target, so the files of different events of a run, and of runs with different seeds and the same number of events, have different names. A run that reads them back therefore needs the seed of the run that wrote them; \texttt{seed -1} is rejected there, and \texttt{useSeedList 1} gives other random numbers with the same files. For $N = 256$, a binary file takes 9.4~MB. Next to them, a geometry file of each nucleus holds its nucleons and its $g^2\mu^2$ and $T_p$ on the lattice (1.1~MB for $N = 256$). A later run can read both back (\texttt{readInitialWilsonLines}), e.g.\ to evolve the Wilson lines further with JIMWLK (Section~\ref{sec:jimwlk}), and it then samples the impact parameter and computes $N_\text{part}$, $N_\text{coll}$ and all outputs as for sampled nuclei. Runs that only produce Wilson lines for other codes, e.g.\ for exclusive vector-meson production, can leave out the geometry files.

\paragraph{HDF5 collection.}
For runs with many events, \texttt{writeOutputsToHDF5 1} collects the text files of each event, among them the parameters, the nucleon lists, the multiplicities and the hydro files at the output times, into one HDF5 file per rank and deletes them; at the end of the run, rank 0 merges these into \texttt{RESULTS.h5}. A script in \texttt{utilities/combine\_events\_into_hdf5.py} writes the hydro or $T^{\mu\nu}$ file of one event back out of this file. The collection is done by a Python script with \texttt{h5py}, which the program calls after each event.

\paragraph{Diagnostics.}
The program prints its progress, with the peak memory usage so far, and its warnings. With the environment variable \texttt{IPGLASMA\_PROFILE}, it measures the wall-clock time of each stage of every event, e.g.\ the light-cone step, the Fourier transforms or the random numbers, and appends it to a file per rank, with MPI also the time the rank waits at the end of the run for the others; Section~\ref{sec:val:performance} uses these profiles.

\subsection{Quality assurance}

\paragraph{Unit tests.}
The code comes with a suite of unit tests, based on doctest~\cite{doctest}, which test the individual parts of the code with small, deterministic inputs rather than whole events. Its 313 test cases run in a few seconds. They test, for example, that the SU(3) exponentials are unitary and accurate also for degenerate eigenvalues (Appendix~\ref{app:su3exp}), that the Jacobian of the light-cone solver is the derivative of the residual and that its solution does not change with rounding-level changes of the links (Section~\ref{sec:collision}), and that the leapfrog started at $\tau = 0^+$ converges with the second order of the time step (Section~\ref{sec:evolution}). They further test that the block generation reproduces single draws of normal numbers, that the sampled nucleon positions and hot spots follow their distributions (Section~\ref{sec:geometry}), that the eccentricities of analytic energy densities come out right (Section~\ref{sec:observables}), that the checks of the input report their errors, and that the files have their documented formats and are read back unchanged.

\paragraph{Continuous integration.}
GitHub Actions run on every push to and pull request for the development and main branches. They build the code and run the unit tests on Linux and macOS, each with and without MPI, run two validation setups end to end in their quick modes, the lattice symmetries and the dilute limit (Section~\ref{sec:validation}), and check that the Doxygen documentation is complete, i.e.\ that every class, function and member variable is documented. The code is formatted with clang-format, which is applied automatically to pull requests from branches of the repository, and the documentation is published from the main branch.

\paragraph{Documentation.}
Besides the Doxygen documentation of the code, which states the units of the physical quantities, the repository documents every input parameter, with its default value and the settings it is used with (\texttt{README.md}), and every output file (\texttt{OUTPUT.md}). \texttt{CHANGELOG.md} lists the changes since version 1, including how the corrections of errors change the results, and \texttt{CONTRIBUTING.md} describes how to add an input parameter or an output file and the conventions of the code. These files, and the descriptions of the shipped posterior files (\texttt{tables/README.md}, Section~\ref{sec:geometry}) and of the validation setups (\texttt{validations/README.md}), are also pages of the Doxygen documentation. The validation of the code against published results is described in the next section.

\section{Validation and performance}
\label{sec:validation}

While the unit tests of Section~\ref{sec:code} test individual parts of the code, the validation setups in the folder \texttt{validations/} test the complete calculation. Each is a Python script that runs IP-Glasma for a set of inputs, analyzes the output, checks it against the expected result, and writes a summary (JSON) and a figure. Table~\ref{tab:validations} lists them. They compare with exact properties of the lattice equations, with limits in which the result is known and with published results of the same model, and they quantify the dependence on the numerical parameters. Except for the \jpsi{} cross sections, each runs on a laptop within minutes to a few hours, and a quick mode tests a setup in a few minutes.

\begin{table}[t]
\centering
\caption{The validation setups in \texttt{validations/}, with what they test and what they are compared with.}
\small
\begin{tabular}{>{\raggedright\arraybackslash}p{0.30\linewidth} >{\raggedright\arraybackslash}p{0.36\linewidth} >{\raggedright\arraybackslash}p{0.24\linewidth}}
  \hline
  Setup & Tests & Compared with \\
  \hline
  \texttt{dipole\_correlator} & color charges, Poisson kernel, Fourier transforms, $N_y$ layers & exact lattice dipole correlator, Ref.~\cite{Lappi:2007ku} \\
  \texttt{lattice\_symmetries} & index bookkeeping from the light cone to the observables & transposition, exchange of the nuclei \\
  \texttt{dilute\_limit} & light-cone matching, evolution and $T^{\mu\nu}$ at second order in $g^2\mu$ & $(g^2\mu)^4/g^2$ scaling \\
  \texttt{gluon\_spectrum\_}\allowbreak\texttt{estimator} & the two definitions of the gluon number & each other at $k\tau \gg 1$ \\
  \texttt{constant\_glasma} & normalization and time dependence of the glasma & Ref.~\cite{Lappi:2003bi} \\
  \texttt{jimwlk\_step\_size} & JIMWLK step & $\Delta s \to 0$, Ref.~\cite{Lappi:2012vw}, BK~\cite{Balitsky:1995ub,Kovchegov:1999yj} \\
  \texttt{numerical\_parameters} & dependence on $a$ and $N_y$ & --- \\
  \texttt{eccentricity\_}\allowbreak\texttt{regression} & regression of $\varepsilon_2$ & stored distribution \\
  \texttt{vector\_meson\_}\allowbreak\texttt{production} & JIMWLK, Wilson lines for other codes, in the setup of Ref.~\cite{Mantysaari:2022sux} & stored reference \\
  \texttt{performance} & time per stage and memory & --- \\
  \hline
\end{tabular}
\label{tab:validations}
\end{table}

\subsection{Wilson lines: the dipole correlator of the MV model}
\label{sec:val:dipole}

With a constant color-charge density, the Wilson lines of Section~\ref{sec:wilsonlines} can be compared with an exact result on the lattice. For $N_y\to\infty$, averaging over the independent infinitesimal Gaussian layers as in Ref.~\cite{Jalilian-Marian:1996mkd} (see also Ref.~\cite{Lappi:2007ku}), the dipole correlator
\begin{equation}
  D(\mathbf{r}) = \frac{1}{N_c}\, \mathrm{Re} \left\langle \Tr\, V^\dagger(\mathbf{x})\, V(\mathbf{x} + \mathbf{r}) \right\rangle
\end{equation}
becomes $D_G(\mathbf{r}) = \exp\{-C_F [G(0) - G(\mathbf{r})]\}$ with $C_F = 4/3$, where
\begin{equation}
  G(\mathbf{r}) = \frac{(g^2\mu a)^2}{N^2} \sum_{\mathbf{k}} K(\mathbf{k})^2 \cos(\mathbf{k}\cdot\mathbf{r})
\end{equation}
is the two-point function of $\sum_k \Lambda_k$, per color component and in lattice units, with the kernel of Eq.~\eqref{eq:poissonkernel}. The derivation uses only the Gaussian distribution of the layers and their ordering, not the form of the kernel, so this holds exactly on the periodic lattice, without a continuum or infinite-volume approximation. In the continuum and infinite-volume limit with $\ell_\text{UV}=0$ and $\tilde m>0$, $G(\mathbf{r}) = (g^2\mu)^2 \int \frac{\dd[2]{k}}{(2\pi)^2}\, e^{i\mathbf{k}\cdot\mathbf{r}}/(k^2+\tilde m^2)^2 = (g^2\mu)^2\, r K_1(\tilde m r)/(4\pi\tilde m)$, so that
\begin{equation}
  D_G(r) = \exp\left\{-C_F\,\frac{(g^2\mu)^2}{4\pi\tilde m^2}\left[1-\tilde m r\,K_1(\tilde m r)\right]\right\}.
\end{equation}
We define the (fundamental) saturation scale $Q_s^2$ by $D(r_s^2=2/Q_s^2) = e^{-1/2}$.
This is the $Q_s$ used in the rest of this section, except in the comparison with Ref.~\cite{Lappi:2007ku} below.

\begin{figure}[t]
\centering
\includegraphics[width=0.5\linewidth]{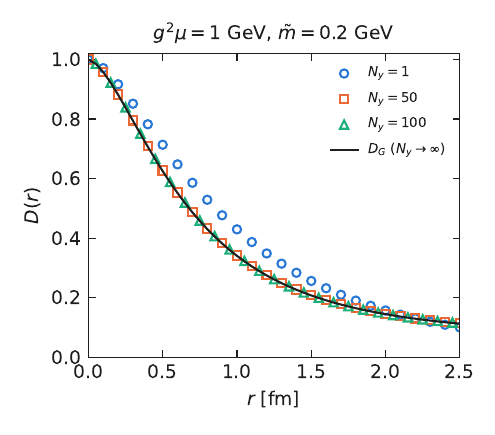}
\caption{Dipole correlator $D(r)$ of the MV model along the lattice axes for $N_y = 1$, 50 (the value of the example input) and 100, against its exact value $D_G$ for $N_y \to \infty$, on a $512^2$ lattice with $L = 25.6$~fm, $g^2\mu = 1$~GeV and $\tilde m = 0.2$~GeV, with 128 configurations per point.}
\label{fig:dipole}
\end{figure}

For the Wilson lines of both nuclei of each run, the validation script \texttt{validations/\allowbreak dipole\_correlator/\allowbreak dipole\_correlator.py} computes $D(\mathbf{r})$ for all lattice separations $\mathbf{r}$ with Fourier transforms, averaging over all sites  of the lattice, and compares it with $D_G(\mathbf{r})$ for $\mathbf{r}$ along the lattice axes and diagonals. We use a $512^2$ lattice with $L = 25.6$~fm, $g^2\mu = 0.5$, 1 and 2~GeV, $\tilde m = 0$, 0.2 and 0.4~GeV, $N_y = 1$--100 and 128 configurations per point. In all settings, $D$ approaches $D_G$ as $N_y$ grows, as shown for one setting in Fig.~\ref{fig:dipole}.

The deviation from $D_G$ falls as $1/N_y$ once $N_y \gtrsim G(0)$, the two-point function at zero separation, which measures the strength of the field of the summed layers in lattice units.
With an infrared regulator, $G(0) \approx (g^2\mu/\tilde m)^2/(4\pi)$ does not depend on the lattice; without one, it grows as $(g^2\mu L)^2$, and the script then doubles the largest $N_y$ of the scan (here up to 3200) until at least three values satisfy $N_y \geq 2\,G(0)$. In all settings, a fit $d_\infty + d_1/N_y$ to $D - D_G$ in this range gives $d_\infty$ consistent with zero. 
Note that the explicit value of the coupling $g$ drops out of the Wilson lines. This validation script tests the normalization of the color charges, the kernel with the lattice momenta and the infrared regulator, the Fourier conventions and the product over the layers.

Ref.~\cite{Lappi:2007ku} also computed $Q_s/g^2\mu$ of the MV model with the same discretization on a periodic $200^2$ lattice with $g^2\mu L = 100$, for $\tilde m = 0$ and $0.1\, g^2\mu$. Following the code and analysis scripts of Ref.~\cite{Lappi:2007ku} (T.~Lappi, private communication; details in \texttt{validations/README.md}), we compute from the Wilson lines of each configuration the fundamental correlator $S(\mathbf{r})$ and the adjoint correlator in the factorized form $C(\mathbf{r})$,
\begin{equation}
  S(\mathbf{r}) = \frac{1}{N^2} \sum_{\mathbf{x}} \Tr\, V^\dagger(\mathbf{x})\, V(\mathbf{x} + \mathbf{r})\,, \qquad
  C(\mathbf{r}) = |S(\mathbf{r})|^2 - 1\,,
\end{equation}
with $\langle S \rangle = N_c D$, $S(0) = N_c$ and $C(0) = d_A = 8$. The factorized form replaces the average of $|\Tr V^\dagger(\mathbf{x}) V(\mathbf{x} + \mathbf{r})|^2$ by the square of the average, which holds at large $N_c$. For comparison, we also compute the unfactorized adjoint correlator
\begin{equation}
  C_U(\mathbf{r}) = \frac{1}{N^2} \sum_{\mathbf{x}} \left|\Tr\, V^\dagger(\mathbf{x})\, V(\mathbf{x} + \mathbf{r})\right|^2 - 1 = \frac{1}{N^2} \sum_{\mathbf{x}} \Tr\, U^\dagger(\mathbf{x})\, U(\mathbf{x} + \mathbf{r})\,,
\end{equation}
where $U^{ab} = 2 \Tr (t^a V^\dagger t^b V)$ are the adjoint Wilson lines. Their Fourier transforms in lattice units, e.g.\ $C(\tilde k) = \sum_{\mathbf{r}} e^{-i\mathbf{k}\cdot\mathbf{r}}\, C(\mathbf{r})$, are binned in the lattice momentum $\tilde k$ of Eq.~\eqref{eq:latticemomentum}, which averages them over the polar angle. In momentum space, the adjoint saturation scale $Q_s^\text{adj}$ is the position of the maximum of $\tilde k^2 C(\tilde k)$, and the fundamental one, $Q_s^\text{fund}$, that of $\tilde k^2 S(\tilde k)$. 

As in Ref.~\cite{Lappi:2007ku}, we quote the fundamental saturation scale multiplied by $\sqrt{C_A/C_F}$. This is a Casimir-rescaling convention motivated by the Gaussian continuous-layer relation $D_A(r)=D(r)^{C_A/C_F}$ for normalized dipoles (here $D_A$ is the adjoint dipole). 
The IP-Sat conversion in Section~\ref{sec:ipsat} uses this Casimir rescaling by definition. The factorized correlator $C$ and the unfactorized adjoint correlator $C_U$ remain distinct at $N_c=3$.
In coordinate space, $Q_s^2 = 2/r_s^2$ with $C(r_s) = d_A e^{-1/2}$.

With the option \texttt{-{}-lappi}, the script runs this setup for eight values of $N_y$ between 1 and 150, with 128 configurations each. As in Ref.~\cite{Lappi:2007ku}, it removes the $\mathbf{k} = 0$ mode of the kernel also for $\tilde m > 0$ (\texttt{removeZeroMode 1}), bins the spectra in the bins of that code, and takes $Q_s^\text{adj}$ and $Q_s^\text{fund}$ as the means over the configurations of the maxima of the single-configuration spectra, each from a parabola fitted around the largest bin. 
For the coordinate-space comparison with Fig.~7 of Ref.~\cite{Lappi:2007ku}, the script uses a separate reconstructed correlator $C_{\rm L}(r)$. It integrates the binned spectrum of $2|S|^2-1=2C+1$ with the radial kernel $J_0(\tilde k r)$ and the lattice momentum $\tilde k$, taking the magnitude of its $\mathbf k=0$ mode as in the reference spectrum files. The crossing is defined by $C_{\rm L}(r_s)/C_{\rm L}(0)=e^{-1/2}$, with $Q_s^2=2/r_s^2$. This normalization differs from the direct-coordinate definition $C(r_s)=d_Ae^{-1/2}$ above and is used specifically to reproduce the reference analysis.
Table~\ref{tab:lappi} shows that $Q_s^\text{adj}$ agrees with Fig.~4 of Ref.~\cite{Lappi:2007ku} within 0.4\% (2.4 standard errors) at every $N_y$, $\sqrt{C_A/C_F}\, Q_s^\text{fund}$ within two standard errors, and the coordinate-space $Q_s$ with its Fig.~7 within 2\%. 

\begin{table}[t]
\centering
\caption{$Q_s/g^2\mu$ of the MV model in the setup of Ref.~\cite{Lappi:2007ku}. %
Columns are labeled by the correlator used. Momentum space: $Q_s^\text{adj}$ from $C$ and $\sqrt{C_A/C_F}\, Q_s^\text{fund}$ from $S$, means over the configurations of the maxima of the single-configuration spectra (fits whose maximum lies more than 50\% away from the largest bin are dropped), against Fig.~4 of Ref.~\cite{Lappi:2007ku}; and $Q_s^\text{adj}$ from the maximum of the averaged spectrum of the unfactorized $C_U$. Coordinate space: $Q_s$ from $C_{\rm L}(r_s)/C_{\rm L}(0)=e^{-1/2}$, with $C_{\rm L}$ reconstructed from the binned spectrum of $2|S|^2-1$ and the zero-mode prescription specified in the text, against Fig.~7 of Ref.~\cite{Lappi:2007ku}. Errors: standard errors of the mean of the maxima, otherwise jackknife over the configurations.}
\small
\resizebox{\linewidth}{!}{\begin{tabular}{cc|ccccc|cc}
\hline
 & & \multicolumn{5}{c|}{momentum space} & \multicolumn{2}{c}{coordinate space} \\
 & & \multicolumn{2}{c}{$Q_s^\text{adj}$} & \multicolumn{2}{c}{$\sqrt{C_A/C_F}\, Q_s^\text{fund}$} & $Q_s^\text{adj}$ & \multicolumn{2}{c}{$Q_s$} \\
$\tilde m/g^2\mu$ & $N_y$ & $C$ & Ref.~\cite{Lappi:2007ku} & $S$ & Ref.~\cite{Lappi:2007ku} & $C_U$ & $C$ & Ref.~\cite{Lappi:2007ku} \\
\hline
$0$ & $1$ & $0.571(2)$ & $0.570(2)$ & $0.584(8)$ & $0.583(6)$ & $0.686(5)$ & $0.634(2)$ & $0.637$ \\
$0$ & $4$ & $0.696(1)$ & $0.695(2)$ & $0.690(6)$ & $0.690(10)$ & $0.735(3)$ & $0.768(1)$ &  \\
$0$ & $10$ & $0.841(1)$ & $0.842(1)$ & $0.844(8)$ & $0.845(6)$ & $0.899(2)$ & $0.924(1)$ & $0.921$ \\
$0$ & $50$ & $1.076(1)$ & $1.077(1)$ & $1.085(9)$ & $1.075(8)$ & $1.153(4)$ & $1.181(1)$ & $1.166$ \\
$0$ & $150$ & $1.148(1)$ & $1.143(2)$ & $1.140(11)$ & $1.147(14)$ & $1.225(3)$ & $1.263(1)$ &  \\
$0.1$ & $1$ & $0.521(1)$ & $0.519(2)$ & $0.495(6)$ & $0.502(9)$ & $0.584(2)$ & $0.627(1)$ & $0.623$ \\
$0.1$ & $4$ & $0.705(1)$ & $0.703(2)$ & $0.674(7)$ & $0.674(8)$ & $0.759(2)$ & $0.837(1)$ &  \\
$0.1$ & $10$ & $0.794(1)$ & $0.794(1)$ & $0.764(8)$ & $0.755(12)$ & $0.854(3)$ & $0.945(1)$ & $0.934$ \\
$0.1$ & $50$ & $0.857(1)$ & $0.856(2)$ & $0.825(9)$ & $0.815(10)$ & $0.922(3)$ & $1.020(1)$ & $1.003$ \\
$0.1$ & $150$ & $0.866(1)$ & $0.868(2)$ & $0.844(10)$ & $0.814(20)$ & $0.934(2)$ & $1.032(1)$ &  \\
\hline
\end{tabular}
}
\label{tab:lappi}
\end{table}

\subsection{Lattice symmetries}
\label{sec:val:symmetries}

The lattice equations are invariant under the transposition $x \leftrightarrow y$, and under the exchange of projectile and target, which corresponds to the reflection $\eta_s \to -\eta_s$. The script \texttt{validations/lattice\_symmetries/lattice\_symmetries.py} writes the Wilson lines and the geometry files of a Pb+Pb event at $b = 0$ (the example input without JIMWLK) and reads them back three times: unchanged, transposed (the Wilson lines, the nucleon positions and the maps of $g^2\mu^2$ and $T_p$), and with the nuclei exchanged. The unchanged read-back reproduces the event bit by bit. Under the transposition, all outputs must map onto those of the original event point by point, with $T^{xx} \leftrightarrow T^{yy}$, $T^{\tau x} \leftrightarrow T^{\tau y}$, $T^{x\eta_s} \leftrightarrow T^{y\eta_s}$, $u^x \leftrightarrow u^y$ (and likewise for $\pi^{\mu\nu}$), the same $\varepsilon_n$ with $\Psi_n \to \pi/2 - \Psi_n$, and the same gluon spectrum; under the exchange, the components with one index $\eta_s$ change sign and all others stay the same. This tests the index bookkeeping of the light-cone matching, the evolution, $T^{\mu\nu}$, the Landau matching, the interpolation to the output grid, the eccentricities and the gluon spectrum.

Table~\ref{tab:symmetries} shows the results. On the $800^2$ lattice of the example input, both symmetries hold everywhere to the precision of the output files. On a coarser $256^2$ lattice, which does not resolve the color-charge density of the example input (median $g^2\mu a \approx 3$), a small fraction of points differ. These are strong-field cells where the light-cone solver finds another of several solutions as discussed in Sec.~\ref{sec:collision}: the exchange of the nuclei changes its starting point, and the transposition the random numbers of its restarts. The differences then spread during the evolution, but change the integrated observables by at most about 1\%, whereas an error in the index bookkeeping would change about half of all points. With restart numbers that do not depend on the site, the transposition holds to rounding also on coarse lattices.

\begin{table}[t]
\centering
\caption{Largest relative difference between a central Pb+Pb event of the example input without JIMWLK ($L = 30$~fm, $\tau = 0.4$~fm) and the events computed from its Wilson lines read back unchanged, transposed and with the nuclei exchanged, mapped back by the symmetry, on a $256^2$ lattice and on the $800^2$ lattice of the example input. Differences of the fields are relative to the largest value of each component. $f_\text{diff}$ is the fraction of the grid points at which a component of $T^{\mu\nu}$ differs by more than $10^{-8}$ of the largest $T^{\tau\tau}$. $T^{\mu\nu}$ is written in single precision and the other quantities with six significant digits, which limits the comparison; zeros mean agreement to six digits.}
\footnotesize
\resizebox{\linewidth}{!}{\begin{tabular}{llccccccc}
\hline
lattice & event & $T^{\mu\nu}$ & hydro fields & gluon spectrum & $\mathrm{d}N/\mathrm{d}y$, $\mathrm{d}E/\mathrm{d}y$ & $\varepsilon_n$ & $\Psi_n$ [rad] & $f_\text{diff}$ \\
\hline
$256^2$ & read back unchanged & 0 & 0 & 0 & 0 & 0 & 0 & 0\% \\
 & transposed, $x \leftrightarrow y$ & $5.9 \times 10^{-1}$ & $5.8 \times 10^{-1}$ & $2.6 \times 10^{-1}$ & $1.4 \times 10^{-2}$ & $5.7 \times 10^{-3}$ & $7.6 \times 10^{-3}$ & 0.39\% \\
 & nuclei exchanged & $5.2 \times 10^{-1}$ & $6.8 \times 10^{-1}$ & $8.7 \times 10^{-2}$ & $8.7 \times 10^{-3}$ & $9.2 \times 10^{-3}$ & $2.6 \times 10^{-3}$ & 1.5\% \\
$800^2$ & read back unchanged & 0 & 0 & 0 & 0 & 0 & 0 & 0\% \\
 & transposed, $x \leftrightarrow y$ & $1.1 \times 10^{-8}$ & $9.4 \times 10^{-5}$ & $7.4 \times 10^{-12}$ & 0 & 0 & $8.4 \times 10^{-6}$ & 0\% \\
 & nuclei exchanged & $1.1 \times 10^{-8}$ & $1.5 \times 10^{-4}$ & $7.7 \times 10^{-11}$ & 0 & 0 & 0 & 0\% \\
\hline
\end{tabular}
}
\label{tab:symmetries}
\end{table}

\subsection{Dilute limit}
\label{sec:val:dilute}

\begin{figure}[t]
\centering
\includegraphics[width=\linewidth]{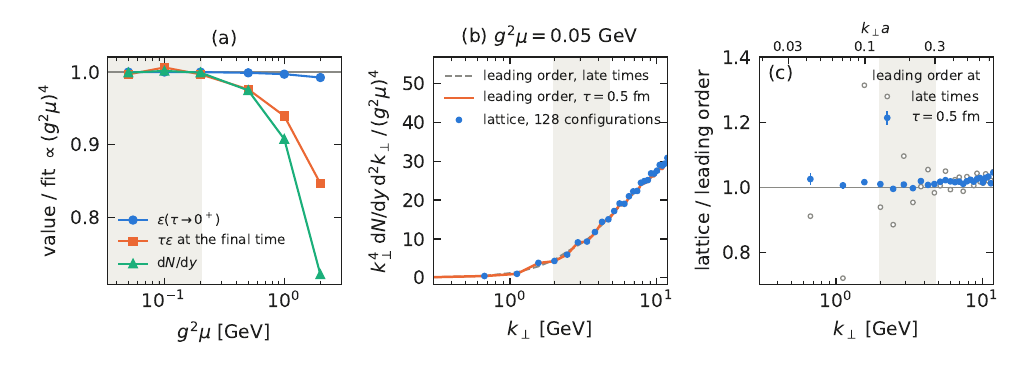}
\caption{The dilute limit ($256^2$, $L = 3.2$~fm, $\tilde m = 1$~GeV). (a) $\varepsilon$ at $\tau \to 0^+$, $\tau\varepsilon$ at $\tau = 0.5$~fm and $\dd{N}/\dd{y}$, divided by their $(g^2\mu)^4$ fit to the dilute range (shaded), against $g^2\mu$. (b) The gluon spectrum at $g^2\mu = 0.05$~GeV, counted with the electric fields (\texttt{gluonSpectrumEstimator 0}), the mean of 128 configurations, with the leading-order spectrum of Eq.~\eqref{eq:dilutespectrum} at $\tau = 0.5$~fm and at late times. (c) The ratio of the lattice spectrum to the leading order at $\tau = 0.5$~fm (filled, with the standard errors over the configurations) and at late times (open), against $k_\perp$ and $k_\perp a$; shaded: the window $2\tilde m < k_\perp < 0.3/a$.}
\label{fig:dilute}
\end{figure}

For a color-charge density small compared with the infrared regulator, $g^2\mu \ll \tilde m$, the Wilson lines are close to the identity and the fields of each nucleus are of first order in $g^2\mu$. The fields after the collision, Eq.~\eqref{eq:matchingcontinuum}, are then of second order, and the energy density and the gluon number scale as $(g^2\mu)^4/g^2$. The script \texttt{validations/dilute\_limit/dilute\_limit.py} runs a constant color-charge density with $\tilde m = 1$~GeV on a $256^2$ lattice with $L = 3.2$~fm, for $g^2\mu$ from $0.05$ to $2$~GeV, all with the same random numbers, and averages $T^{\mu\nu}$ over the whole periodic lattice. Figure~\ref{fig:dilute}a shows that $\varepsilon$ at the first time step, $\tau\varepsilon$ at $\tau = 0.5$~fm and $\dd{N}/\dd{y}$ follow the dilute scaling for $g^2\mu \lesssim 0.2$~GeV, with fitted exponents equal to 4 within $0.4\%$.
For larger $g^2\mu$ they fall below this scaling as saturation sets in. This tests the light-cone matching, the evolution, $T^{\mu\nu}$, the gauge fixing and the multiplicity at second order in the fields. The dilute range is bounded from below by the tolerance of the light-cone solver (Section~\ref{sec:collision}).

The gluon spectrum itself can be compared with its analytic dilute-limit result, which has no free parameter. To first order in each nucleus, the fields at $\tau = 0^+$ are the longitudinal fields
\begin{equation}
  E^{\eta_s}_c = \frac{1}{g} f^{abc}\, \partial_i \Lambda^a_A\, \partial_i \Lambda^b_B\,, \qquad
  B^{\eta_s}_c = \frac{1}{g} f^{abc}\, \epsilon_{ij}\, \partial_i \Lambda^a_A\, \partial_j \Lambda^b_B\,,
\end{equation}
with $\Lambda_{A,B}$ of Section~\ref{sec:wilsonlines} summed over the layers, which then evolve as free fields (Appendix~\ref{app:dilute}). For the electric estimator of Section~\ref{sec:spectra} (\texttt{gluonSpectrumEstimator 0}), which counts gluons with the electric fields at the time $\tau$ of the measurement, this gives, per transverse area,
\begin{equation}
  \begin{gathered}
  \frac{1}{S_\perp}\frac{\dd{N}}{\dd{y}\dd[2]{k}} = \frac{N_c (N_c^2 - 1)}{g^2}\, \frac{(g^2\mu)^4}{(2\pi)^2}\, \frac{\tau}{k}
  \left[ I_E(k)\, J_0^2(k\tau) + I_B(k)\, J_1^2(k\tau) \right], \\
  I_{E,B}(k) = \int \frac{\dd[2]{p}}{(2\pi)^2}\, \frac{\{(\mathbf{p}\cdot\mathbf{q})^2,\, (\mathbf{p}\times\mathbf{q})^2\}}{(p^2 + \tilde m^2)^2 (q^2 + \tilde m^2)^2}\,,
  \end{gathered}
  \label{eq:dilutespectrum}
\end{equation}
with $\mathbf{q} = \mathbf{k} - \mathbf{p}$ and $S_\perp=L^2$ for the uniform periodic lattice. %
At late times, $J_{0,1}^2(k\tau) \to 1/(\pi k\tau)$ on average, and Eq.~\eqref{eq:dilutespectrum} becomes the classical result~\cite{Kovner:1995ja,Gyulassy:1997vt}, $N_c (N_c^2 - 1)(g^2\mu)^4 (I_E + I_B)/(4\pi^3 g^2 k^2)$, which falls like $\ln(k/\tilde m)/k^4$ for $k \gg \tilde m$. The script evaluates Eq.~\eqref{eq:dilutespectrum} for the modes of the lattice, bins it like the lattice spectrum, and compares it with the mean of 128 configurations at $g^2\mu = 0.05$~GeV (Fig.~\ref{fig:dilute}b, c). In the window $2\tilde m < k < 0.3/a$, the lattice spectrum lies $0.7 \pm 0.2\%$ above it; at larger $k$, the ratio rises by a few percent due to lattice artifacts, such as the lattice dispersion of the estimator, which are not part of Eq.~\eqref{eq:dilutespectrum}. The late-time formula, in contrast, deviates by up to about 30\% in an oscillating pattern, since $k\tau$ is only a few units at $\tau = 0.5$~fm: the electric estimator gives the gluon number only on average over the oscillation of the fields. With the projection onto the free Bjorken modes (Section~\ref{sec:spectra}), the spectrum lies $1.2 \pm 0.2\%$ above the late-time formula at $\tau = 0.1$, 0.2 and 0.5~fm alike. This tests the absolute normalization of the whole chain, from the color charges to the gluon number.

\subsection{Glasma of a constant color-charge density}
\label{sec:val:glasma}

The energy and gluon number of the glasma of a constant color-charge density have been computed on periodic lattices in Refs.~\cite{Lappi:2003bi,Krasnitz:2001qu} in terms of
\begin{equation}
  f_E = \frac{g^2 \tau \varepsilon}{(g^2\mu)^3}\,, \qquad
  f_N = \frac{g^2}{(g^2\mu)^2}\, \frac{1}{L^2} \frac{\dd{N}}{\dd{\eta_s}}\,,
\end{equation}
which depend only on $g^2\mu L$ and $g^2\mu a$. The script \texttt{validations/\allowbreak constant\_glasma/\allowbreak constant\_glasma.py} runs this setup in SU(3) with $N_y = 1$ and $\tilde m = 0$, as in Ref.~\cite{Lappi:2003bi}, on the lattices of its Fig.~3, $N = 128$, 256 and 512 at $g^2\mu L = 72$, 120 and 192, with 128 configurations each and $T^{\mu\nu}$ and the gluon number taken from the whole periodic lattice. Both $f_E$ and $f_N$ are evaluated at $g^2\mu\tau = 20$, where the energy in Fig.~4 of Ref.~\cite{Lappi:2003bi} has reached its asymptotic value, with the gluons counted with the electric fields in Coulomb gauge and the free lattice dispersion (\texttt{gluonSpectrum}\allowbreak\texttt{Estimator 0}), the definition of Table~I of Ref.~\cite{Lappi:2003bi}.

\begin{figure}[t]
\centering
\includegraphics[width=\linewidth]{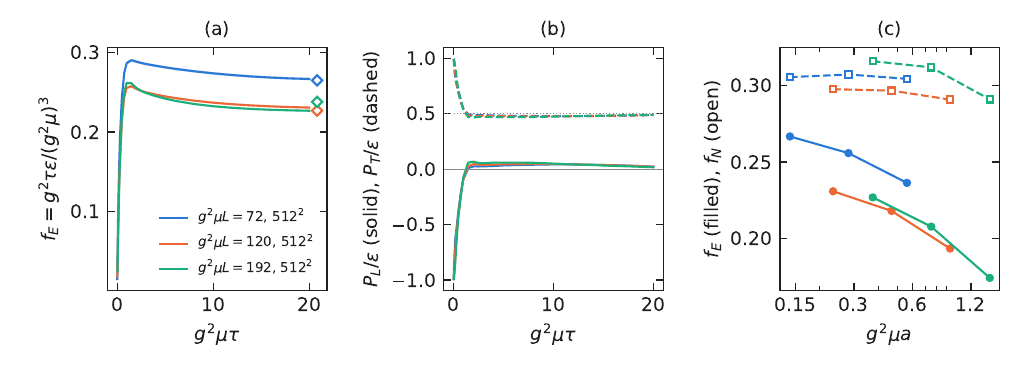}
\caption{Glasma of a constant color-charge density, 128 configurations per lattice. (a) $f_E$ against $g^2\mu\tau$ on the $512^2$ lattices, with the error of the mean as bands, and the values of Table~I of Ref.~\cite{Lappi:2003bi} (diamonds); (b) $P_L/\varepsilon$ (solid) and $P_T/\varepsilon$ (dashed) on the same lattices; (c) $f_E$ (filled) and $f_N$ (open) at $g^2\mu\tau = 20$ against $g^2\mu a$, for $g^2\mu L = 72$, 120 and 192, with the errors of the mean.}
\label{fig:constantglasma}
\end{figure}

Figure~\ref{fig:constantglasma}a shows that $f_E$ rises to a maximum at $g^2\mu\tau \approx 1$ and then decreases slowly, since $\dd(\tau\varepsilon)/\dd{\tau} = -P_L$ and the longitudinal pressure becomes slightly positive (Fig.~\ref{fig:constantglasma}b). $P_L/\varepsilon$ goes from $-1$ at $\tau = 0^+$, where only the longitudinal fields are present, to about $+0.02$, consistent with the field energies in Fig.~5 of Ref.~\cite{Lappi:2003bi}, while $P_T/\varepsilon$ goes from 1 to about $1/2$. Table~\ref{tab:constantglasma} and Fig.~\ref{fig:constantglasma}c compare $f_E$ and $f_N$ with Ref.~\cite{Lappi:2003bi}. On the $512^2$ lattices of its Table~I, $f_E$ agrees within 1.2 standard deviations for $g^2\mu L = 72$ and 120, and $f_N$ within 1.4 standard deviations for 72; $f_N$ lies 3\% (2.6 standard deviations) above for 120, and both lie about two standard deviations, 4--5\%, below for 192. On the coarser lattices they agree within 1.1 standard deviations, except $f_E$ for $g^2\mu L = 72$ on $256^2$, 3.5\% (2.2 standard deviations) below, and at the coarsest lattice spacing, $g^2\mu a = 1.5$, where our values lie 5--10\% below. Ref.~\cite{Lappi:2003bi} takes $f_E$ as the asymptotic value of a fit $A + B\,e^{-\tau/\tau_0}$ at $g^2\mu\tau \gtrsim 4$ instead of the value at a fixed time; applied to our results, this fit changes $f_E$ by less than 2\%, which does not explain the difference. The difference at $g^2\mu a = 1.5$ could be due to the solution of the matching condition, Eq.~\eqref{eq:kvmatching}, which is harder to find this far from the continuum limit and need not be unique (Section~\ref{sec:collision}), and which the two codes determine with different solvers (T.~Lappi, private communication). The energy density at $\tau \to 0^+$ is both ill-defined and ultraviolet divergent~\cite{Lappi:2006hq} and grows as $a$ decreases, whereas $f_E$ and $f_N$ at late times depend only weakly on $g^2\mu a$ for $g^2\mu a < 1$ (Fig.~\ref{fig:constantglasma}c). The energy of Ref.~\cite{Krasnitz:2001qu}, after the correction by a factor of two~\cite{Krasnitz:2003jw}, lies in the same range~\cite{Lappi:2003bi}.

\begin{table}[t]
\centering
\caption{$f_E$ and $f_N$ of the glasma of a constant color-charge density at $g^2\mu\tau = 20$, with the error of the mean over 128 configurations, compared with Table~I of Ref.~\cite{Lappi:2003bi} on the $512^2$ lattices and, on the coarser ones, with the values of its Fig.~3 provided by T.~Lappi (private communication).}
\small
\begin{tabular}{rrrcccc}
  \hline
  $g^2\mu L$ & $N$ & $g^2\mu a$ & $f_E$ (IP-Glasma) & $f_E$ (Ref.~\cite{Lappi:2003bi}) & $f_N$ (IP-Glasma) & $f_N$ (Ref.~\cite{Lappi:2003bi}) \\
  \hline
  72 & 128 & 0.56 & $0.236 \pm 0.001$ & $0.237 \pm 0.004$ & $0.304 \pm 0.002$ & $0.301 \pm 0.006$ \\
  72 & 256 & 0.28 & $0.256 \pm 0.001$ & $0.265 \pm 0.004$ & $0.307 \pm 0.002$ & $0.314 \pm 0.006$ \\
  72 & 512 & 0.14 & $0.267 \pm 0.002$ & $0.265 \pm 0.005$ & $0.306 \pm 0.002$ & $0.297 \pm 0.006$ \\
  120 & 128 & 0.94 & $0.193 \pm 0.001$ & $0.193 \pm 0.003$ & $0.291 \pm 0.002$ & $0.288 \pm 0.004$ \\
  120 & 256 & 0.47 & $0.218 \pm 0.001$ & $0.217 \pm 0.003$ & $0.297 \pm 0.001$ & $0.295 \pm 0.004$ \\
  120 & 512 & 0.23 & $0.231 \pm 0.001$ & $0.227 \pm 0.003$ & $0.298 \pm 0.002$ & $0.289 \pm 0.003$ \\
  192 & 128 & 1.50 & $0.174 \pm 0.001$ & $0.194 \pm 0.002$ & $0.291 \pm 0.001$ & $0.305 \pm 0.002$ \\
  192 & 256 & 0.75 & $0.208 \pm 0.001$ & $0.207 \pm 0.003$ & $0.312 \pm 0.001$ & $0.310 \pm 0.005$ \\
  192 & 512 & 0.38 & $0.227 \pm 0.001$ & $0.238 \pm 0.005$ & $0.316 \pm 0.002$ & $0.329 \pm 0.006$ \\
  \hline
\end{tabular}
\label{tab:constantglasma}
\end{table}

\subsection{JIMWLK step size}
\label{sec:val:jimwlk}

\begin{figure}[t]
\centering
\includegraphics[width=\linewidth]{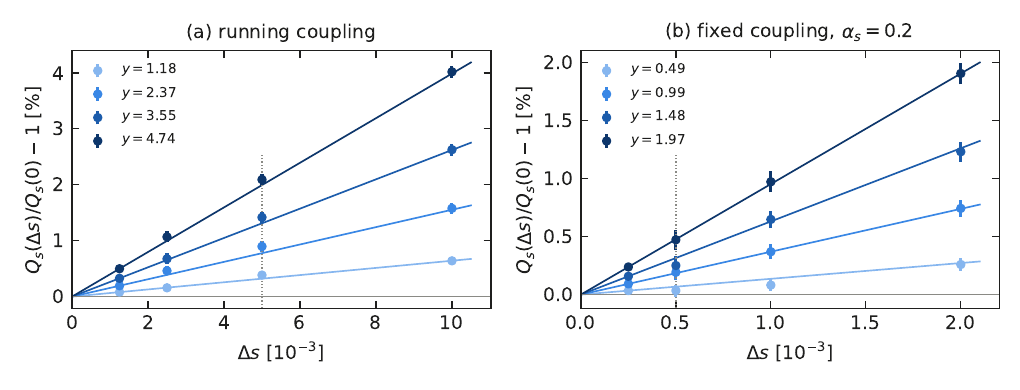}
\caption{Step size of the JIMWLK evolution in the MV model ($g^2\mu = 2$~GeV, $N_y = 50$, $\tilde m = 0.4$~GeV, $512^2$, $L = 10$~fm), 128 configurations: the deviation of $Q_s$ from $\Delta s \to 0$ at four rapidities, (a) with running coupling and (b) with $\as = 0.2$, with the fits linear in $\Delta s$. The error bars combine the statistical errors of the differences to the smallest step with that of the extrapolation. The dotted lines mark the step sizes that the script checks, $0.005$ and $0.0005$.}
\label{fig:jimwlkstep}
\end{figure}

The ensemble observables measured with the Langevin update of Eq.~\eqref{eq:jimwlkstep} exhibit a leading step-size bias proportional to $\Delta s$, consistent with weak first-order convergence. This statement concerns ensemble averages rather than the error of an individual stochastic trajectory. The script \texttt{jimwlk\_step\_size/jimwlk\_step\_size.py} evolves the MV model ($g^2\mu = 2$~GeV, $N_y = 50$, $\tilde m = 0.4$~GeV, $512^2$, $L = 10$~fm, 128 configurations) from $x_0 = 0.01$, with \texttt{jimwlkMass} $= 0.4$~GeV in the kernel: with the running coupling of the example input to $y = 4.74$ with $\Delta s = 0.01$, $0.005$, $0.0025$ and $0.00125$, and with $\as = 0.2$ to $y = 1.97$ with $\Delta s = 0.002$, $0.001$, $0.0005$ and $0.00025$. All step sizes start from the same Wilson lines and take their snapshots at the same $x$. Since each step size draws its own noise, the script fits the differences $Q_s(\Delta s) - Q_s(\Delta s_\text{min})$ with their covariance over the configurations. Figure~\ref{fig:jimwlkstep} shows an ensemble-estimated bias in $Q_s$ consistent with a linear dependence on $\Delta s$. In these setups a finite step makes the evolution too fast, and the bias grows approximately linearly with the rapidity.
The step of $0.003$ recommended with running coupling thus keeps the error of $Q_s$ at about $1\%$ over the evolution of the example input.

\begin{figure}[t]
\centering
\includegraphics[width=\linewidth]{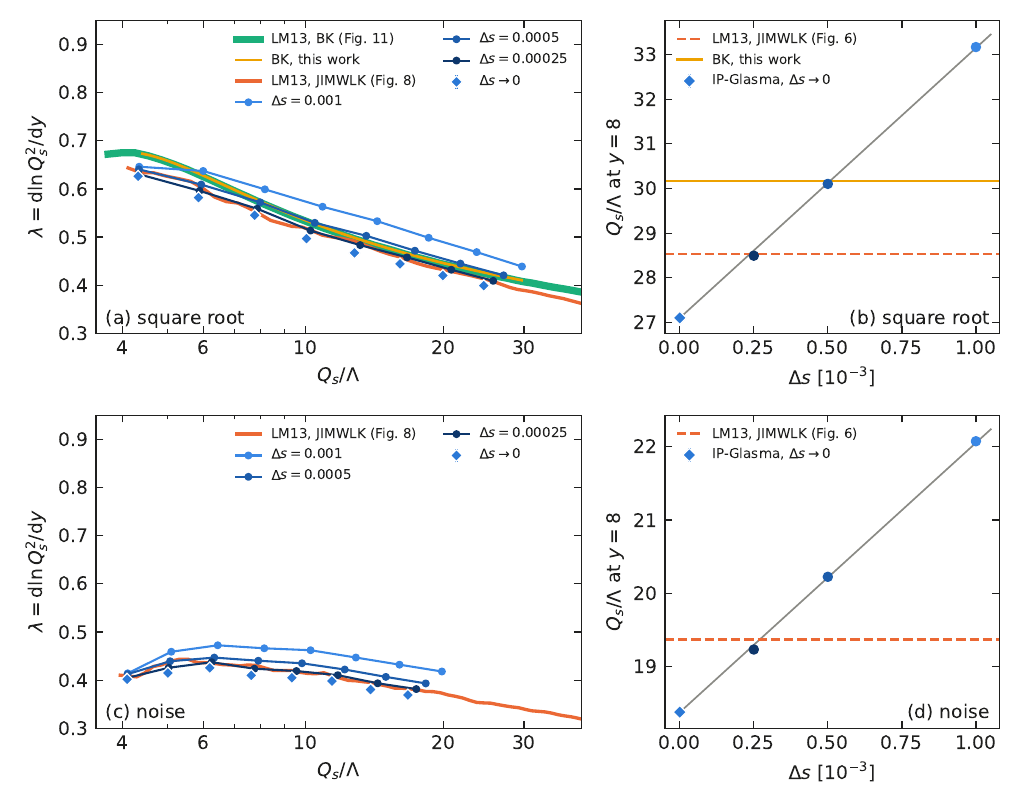}
\caption{JIMWLK evolution in the setup of Ref.~\cite{Lappi:2012vw} (LM13; MV model, $1024^2$, running coupling with $\zeta = 0.2$, no infrared regulator), 128 configurations, with the square-root (a, b) and the noise prescription (c, d). (a, c) The evolution speed $\lambda = \dd{\ln Q_s^2}/\dd{y}$, from $\Delta y = 1$, for three step sizes and extrapolated to $\Delta s \to 0$, against $Q_s/\Lambda$, compared with the JIMWLK curves of Ref.~\cite{Lappi:2012vw} with the same prescription (Fig.~8) and, in (a), with its BK curve (Fig.~11) and our solution of the BK equation with the same kernel and initial condition. (b, d) $Q_s/\Lambda$ at $y = 8$ against the step size, with the linear extrapolation, the value from Fig.~6 of Ref.~\cite{Lappi:2012vw} and, in (b), BK. Error bars: standard errors of the mean over the configurations.}
\label{fig:jimwlk}
\end{figure}

The error of the step depends strongly on the setup. We have also evolved the setup of Ref.~\cite{Lappi:2012vw} with its square-root prescription (\texttt{jimwlkRunningCoupling 1}, Section~\ref{sec:jimwlk}): the MV model with $g^2\mu L = 31$ and $N_y = 100$ on a $1024^2$ lattice, $\Lambda L = 6$, $\mu_0 L = 15$, $\zeta = 0.2$, $N_f = 3$ and no infrared regulator in the kernel. Its coupling has the scale $4e^{-2\gamma_E}/r^2$ instead of $4/r^2$, so \texttt{jimwlkLambdaQCD} and \texttt{jimwlkMu0} are $e^{\gamma_E}$ times its $\Lambda$ and $\mu_0$; $\aeff$ freezes at $0.76$, against $0.36$ in the example input. Here and below, $\Lambda$ and $\mu_0$ denote the parameters of Ref.~\cite{Lappi:2012vw}. 128 configurations are evolved to $y = 8$ with $\Delta s = 0.001$, $0.0005$ and $0.00025$ from the same initial Wilson lines (Fig.~\ref{fig:jimwlk}a, b). With this many configurations, the fit also resolves higher orders of the step, but they change $Q_s$ at zero step by less than 1\%. The bias is therefore again essentially linear in $\Delta s$, but its magnitude per unit of step and rapidity is about 30 times larger than above: even with $\Delta s = 0.00025$, $Q_s$ is 5\% too large after 8 units. With this step, IP-Glasma reproduces the results of Ref.~\cite{Lappi:2012vw}: $Q_s/\Lambda = 11.67$ and $28.50$ at $y = 4$ and 8, against 11.76 and 28.53 from its Fig.~6, and the evolution speed $\lambda = \dd{\ln Q_s^2}/\dd{y}$ follows its Fig.~8 within 1.5\% (Fig.~\ref{fig:jimwlk}a). As a reference, we solved the Balitsky--Kovchegov (BK) equation~\cite{Balitsky:1995ub,Kovchegov:1999yj} with the same kernel from the dipole correlator of the same initial Wilson lines; it reproduces the BK curve of Fig.~11 of Ref.~\cite{Lappi:2012vw}. Extrapolated to $\Delta s \to 0$, JIMWLK evolves more slowly than BK, as in Ref.~\cite{Lappi:2012vw}, though somewhat more so ($\lambda$ lies 5--8\% below BK). The recommended step sizes therefore hold for setups like that of the example input; evolutions without an infrared regulator, with a stronger coupling or over more units of rapidity need a convergence check in $\Delta s$ or an extrapolation to $\Delta s \to 0$.

With the noise prescription (\texttt{jimwlkRunningCoupling 2}), with the $\Lambda$ and $\mu_0$ of Ref.~\cite{Lappi:2012vw} and otherwise the same setup (Fig.~\ref{fig:jimwlk}c, d), the evolution is slower and the error of the step is about the same fraction of the growth of $\ln Q_s$, 3\% instead of 2.5\% at $\Delta s = 0.00025$. With $\Delta s = 0.00025$, IP-Glasma again reproduces Ref.~\cite{Lappi:2012vw} ($Q_s/\Lambda = 19.23$ at $y = 8$, against 19.37), and the ratio of the two prescriptions at $y = 8$ extrapolated to $\Delta s \to 0$, $0.68$, is that of its Fig.~6.

\subsection{\texorpdfstring{Lattice spacing and $N_y$}{Lattice spacing and Ny}}
\label{sec:val:numerical}

The continuum limit corresponds to $a\to 0$ and $N_y \to \infty$. The dependence on those numerical parameters is quantified by the script \texttt{validations/\allowbreak numerical\_parameters/\allowbreak numerical\_parameters.py}. It runs a Pb+Pb event of the example input without JIMWLK at a fixed geometry ($b = 0$, \texttt{seed} 3, $L = 22.5$~fm) for $N = 96$ to 1280 ($a = 0.234$ to 0.018~fm), and scans the dependence on $N_y$ (Section~\ref{sec:wilsonlines}), with 128 configurations of the color charges per setting. 
It reports $\dd{E}/\dd{\eta_s} = \tau \int \dd[2]{\xt} T^{\tau\tau}$ and $\dd{N}/\dd{y}$ at $\tau = 0.4$~fm and the eccentricities. As a reference without the nuclear geometry, it also runs a constant $g^2\mu = 5$~GeV case (\texttt{useNucleus 0}, $L = 3$~fm) on a periodic lattice.

\begin{figure}[t]
\centering
\includegraphics[width=\linewidth]{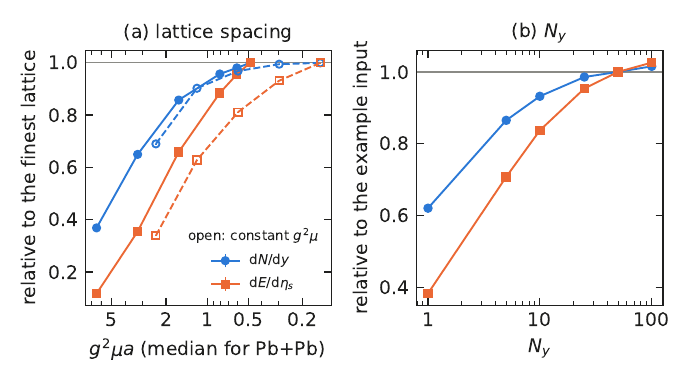}
\caption{Dependence of a central Pb+Pb event of the example input (without JIMWLK, $b = 0$) on the numerical parameters at a fixed geometry, with 128 configurations of the color charges per point. (a) $\dd{N}/\dd{y}$ and $\dd{E}/\dd{\eta_s}$ at $\tau = 0.4$~fm against the median $g^2\mu a$ of the event (filled, $N = 96$--1280 at $L = 22.5$~fm), relative to the finest lattice, and the same for a constant $g^2\mu = 5$~GeV (open). (b) $N_y$ at $N = 768$ ($a = 0.029$~fm), relative to the $N_y = 50$ of the example input. Error bars: standard errors of the mean over the configurations, divided by the reference value. The constant $g^2\mu$ reaches smaller $g^2\mu a$ since its lattice ($L = 3$~fm) needs fewer sites for the same $a$; the scans use $L = 22.5$~fm, so their lattice spacings differ from the $a = 0.0375$~fm of the example input.}
\label{fig:numerical}
\end{figure}

The lattice can resolve the color-charge density if $g^2\mu a \lesssim 1$. The hot spots of the example input are small and overlap in Pb, so $g^2\mu$ reaches 17~GeV in this event, with a median, weighted with $(g^2\mu)^2$ like the multiplicity, of 5.4~GeV. IP-Glasma prints the median $g^2\mu a$ of every event, with a warning if it is above 1. Figure~\ref{fig:numerical}a shows that $\dd{N}/\dd{y}$ levels off once $g^2\mu a < 1$, while $\dd{E}/\dd{\eta_s}$ converges much more slowly and still grows by 5\% (7\% for the constant $g^2\mu$) between the two finest lattices. For the constant $g^2\mu$, $\dd{N}/\dd{y}$ changes by only 0.5\% between $g^2\mu a = 0.3$ and 0.15; in the Pb+Pb event, it still grows by 2\% between the two finest lattices, where the median $g^2\mu a$ is 0.61 and 0.48 but the densest hot spots still have $g^2\mu a \approx 1.5$. The reason is that the gluon spectrum falls about as $1/k^4$ up to the lattice cutoff, so the energy converges only like $a$, while the number converges like $a^2$; at $\tau = 0^+$ the energy density even diverges~\cite{Lappi:2006hq} (Section~\ref{sec:val:glasma}). The script therefore checks the convergence of each observable between the two finest lattices and prints a warning, with the deviation from an extrapolation linear in $a$, for those that change by more than 1\% plus two standard deviations. Here it flags $\dd{E}/\dd{\eta_s}$, whose extrapolation lies 18\% above the finest lattice for the Pb+Pb event and 7\% for the constant $g^2\mu$, and the $\dd{N}/\dd{y}$ of the Pb+Pb event, whose change of $2.0 \pm 0.3\%$ exceeds the tolerance. For the example input, the multiplicity thus needs $a \lesssim 0.03$~fm to come within 5\% of the finest lattice, and the dependence of both observables on the lattice spacing, much larger for $\dd{E}/\dd{\eta_s}$, has to be quoted as a systematic uncertainty.

The dependence on $N_y$ is shown in Fig.~\ref{fig:numerical}b. Both observables grow with $N_y$; from the $N_y = 50$ of the example input to $N_y = 100$, $\dd{N}/\dd{y}$ still grows by $1.5 \pm 0.4\%$ and $\dd{E}/\dd{\eta_s}$ by $2.6 \pm 0.2\%$, less than between the two finest lattices in Fig.~\ref{fig:numerical}a.

\begin{figure}[t]
\centering
\includegraphics[width=\linewidth]{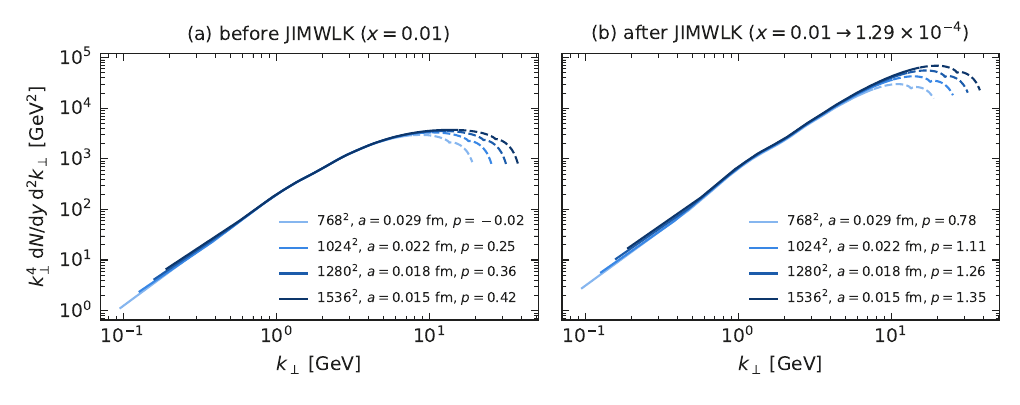}
\caption{Gluon spectrum $k_\perp^4\dd{N}/\dd{y}\dd[2]{k_\perp}$ of the Pb+Pb event of Fig.~\ref{fig:numerical} at $\tau = 0.4$~fm on lattices from $768^2$ to $1536^2$ ($L = 22.5$~fm): (a) with the Wilson lines at $x = 0.01$, without JIMWLK (128 configurations each), (b) after the JIMWLK evolution from $x = 0.01$ to $1.29 \times 10^{-4}$ (128 configurations each). The legends give the exponent $p$ of $k_\perp^4\dd{N}/\dd{y}\dd[2]{k_\perp} \propto k_\perp^p$ between 6 and 12~GeV.}
\label{fig:jimwlkspectra}
\end{figure}

With JIMWLK, continuum convergence of the energy has not been established over the lattice spacings tested. For the central event of the example input evolved from $x = 0.01$ to $1.29 \times 10^{-4}$ (128 configurations, $N = 768$--1536), $\dd{E}/\dd{\eta_s}$ grows by 20\%, 14\% and 11\% between successive lattices. Part of this is the error of the JIMWLK step, which grows on finer lattices, from 4\% of $\dd{E}/\dd{\eta_s}$ at $N = 768$ to 11\% at $N = 1536$. After extrapolating to $\Delta s \to 0$ with runs at half the step, the energy still grows by 18\%, 11\% and 8\%, about linearly in $a$, so that a linear extrapolation puts the continuum limit about 40\% above the finest lattice. $\dd{N}/\dd{y}$ changes by $3.5 \pm 0.5\%$ between the two finest lattices at $\Delta s = 0.003$, but only by $0.3 \pm 1.2\%$ after the extrapolation to zero step. Figure~\ref{fig:jimwlkspectra} shows the reason: the evolution hardens the spectrum, so that between 6 and 12~GeV $k_\perp^4\dd{N}/\dd{y}\dd[2]{k_\perp}$ grows with $k_\perp$ after the evolution, instead of being nearly flat for the Wilson lines at $x = 0.01$. Each finer lattice therefore adds energy above about 8~GeV, while the spectrum below about 5~GeV is the same on all lattices. Without the evolution, at $x = 0.01$, the energy converges like $a$ as above. The evolved high-momentum tail therefore controls the observed cutoff sensitivity of the energy; resolving $Q_s$ alone does not establish its convergence.

To interpret the spectral slope, suppose that within a scaling window $\dd{N}/(\dd{y}\dd[2]{k_\perp})\propto k_\perp^{-4\gamma_{\rm eff}}$. Then the fitted exponent of $k_\perp^4\dd{N}/(\dd{y}\dd[2]{k_\perp})$ is $p=4(1-\gamma_{\rm eff})$. The value $p=1.35$ on the finest lattice therefore gives $\gamma_{\rm eff}=0.6625$ over the fitted 6--12~GeV window. Identifying this effective spectral exponent with an anomalous dimension of the evolved dipoles requires the assumptions of $k_\perp$ factorization and control of logarithmic and lattice corrections. Subtracting the unevolved fitted slope does not, by itself, provide a universal anomalous dimension. Geometric scaling from small-$x$ evolution applies in a finite momentum window, rather than necessarily extending to arbitrarily large momentum~\cite{Iancu:2002tr,Mueller:2002zm}.

If a power law $\dd{N}/(\dd{y}\dd[2]{k_\perp})\propto k_\perp^{-4\gamma}$ persisted asymptotically, its high-momentum energy contribution would scale as $\int^\infty\dd{k_\perp} k_\perp^{2-4\gamma}$ and would converge only for $\gamma>3/4$; $\gamma=3/4$ is the logarithmic borderline. A slope measured in the finite window of Fig.~\ref{fig:jimwlkspectra} does not determine that asymptotic behavior. The present scan therefore establishes strong ultraviolet sensitivity, while leaving the existence and value of the continuum limit of the JIMWLK-evolved energy unresolved. The known ultraviolet divergence at $\tau=0^+$ in the MV model~\cite{Lappi:2006hq} is a separate statement and does not establish divergence at finite proper time here.

The gluon spectrum is only a diagnostic: the energy density passed to hydrodynamics is computed from $T^{\mu\nu}$ (Section~\ref{sec:observables}), not from the spectrum. Its transverse integral is, however, the $\dd{E}/\dd{\eta_s}$ of the scans above, so this cutoff sensitivity applies to the initial condition for hydrodynamics as well.

The eccentricities are tested at $b = 7.5$~fm ($L = 30$~fm, 128 configurations, $N = 128$--1536), where $\varepsilon_2$ is set by the geometry. From $a \approx 0.12$~fm ($N = 256$) on, $\varepsilon_2$ agrees within 1\% with its value on the finest lattice, also with the JIMWLK evolution of the example input ($N = 768$--1536), while $\dd{E}/\dd{\eta_s}$ still changes by $4\%$ ($12\%$ with JIMWLK) between the two finest lattices. For this tested geometry and resolution range, $\varepsilon_2$ is substantially less sensitive to the lattice cutoff than the total energy. This observation does not establish convergence of all eccentricities or for all collision systems.

For the example input ($a = 0.0375$~fm, $N_y = 50$, $\Delta s = 0.003$, $\Delta\tau \approx a/10$), the tests of this section and of Sections~\ref{sec:evolution} and~\ref{sec:val:jimwlk} give the following residual dependences on the numerical parameters for central Pb+Pb collisions. $\varepsilon_2$ is within 1\% of its value on the finest lattice. $\dd{N}/\dd{y}$ needs $a \lesssim 0.03$~fm to come within 5\% of the finest lattice, and changes by 1.5\% from $N_y = 50$ to 100 and by about 3\% between $\Delta s = 0.003$ and zero step. $\dd{E}/\dd{\eta_s}$ is not converged in the lattice spacing: even from the finest lattices, an extrapolation linear in $a$ lies 18\% higher without and about 40\% higher with JIMWLK, and the error of the JIMWLK step adds about 3\%. The time step contributes at most 0.2\%. The example input is therefore not a continuum-converged setting for every observable; for other systems and observables these dependences have to be checked with the scripts of this section, and the dependence on the lattice spacing has to be quoted as a systematic uncertainty.

\subsection{Regression tests}
\label{sec:val:regression}

Two further scripts check that the results do not change unintentionally. The first (\texttt{eccentricity\_regression/parallel\_test\_eccentricity.py}) runs Pb+Pb events at $b = 6$--$7$~fm ($128^2$, $L = 30$~fm), with fluctuating $x$ and without JIMWLK, and compares the distribution of $\varepsilon_2$ with a stored reference. It requires the mean and the width to agree within three combined statistical errors (from a bootstrap) and a Kolmogorov--Smirnov $p$-value above 0.01; the seeds of a run must differ from those of the reference. The second (\texttt{vector\_meson\_production/parallel\_test\_vector\_meson\_production.py}) evolves the Wilson lines of protons with JIMWLK from $x = 0.01$ to $0.001705$, passes them to the code \texttt{subnucleondiffraction}~\cite{subnucleondiffraction}, and compares the coherent and incoherent \jpsi{} photoproduction cross sections at $W = 75$~GeV with a stored reference. The proton model and its parameters are those of the calculation with proton shape fluctuations (``CGC + shape fluct'') in Fig.~1 of Ref.~\cite{Mantysaari:2022sux}. The test requires agreement within three times the error expected if the two agree, i.e.\ the relative error of the reference times $\sqrt{1 + N_\text{ref}/N}$ for $N$ configurations of the run and $N_\text{ref}$ of the reference; the error of the run itself is not used, since it shrinks with its cross section and would bias the test. It also fails if a configuration is an extreme outlier in its amplitude. Both references record the versions of the codes, the seeds and the settings they were made with.

\begin{figure}[t]
\centering
\includegraphics[width=\linewidth]{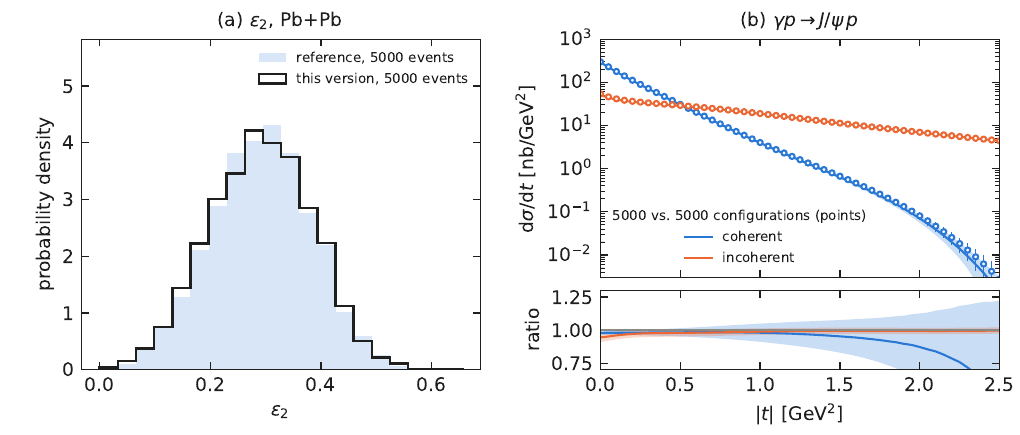}
\caption{Regression tests with the version described here. (a) Distribution of $\varepsilon_2$ in Pb+Pb events at $b = 6$--$7$~fm with fluctuating $x$ ($128^2$, $L = 30$~fm), 5000 events (line) against the 5000 of the stored reference (filled); (b) coherent and incoherent \jpsi{} photoproduction cross sections in $\gamma p$ against the squared momentum transfer $|t|$, at $x_\mathbb{P} = 0.001705$, from 5000 proton configurations (lines, with their statistical errors as bands) against the 5000 of the stored reference (points), and their ratio.}
\label{fig:regression}
\end{figure}

Figure~\ref{fig:regression} shows both tests for the version described here, each with 5000 events or configurations against references of the same size. The distributions of $\varepsilon_2$ and the \jpsi{} cross sections agree with the references within about one statistical error. The default of the first script, 1000 events (a few minutes on 16 cores), resolves a change of the mean $\varepsilon_2$ of about 3\%. The \jpsi{} cross sections fluctuate much more between configurations, and the default of 200 configurations resolves changes of about 20--25\%.

\subsection{Performance}
\label{sec:val:performance}

\begin{figure}[t]
\centering
\includegraphics[width=\linewidth]{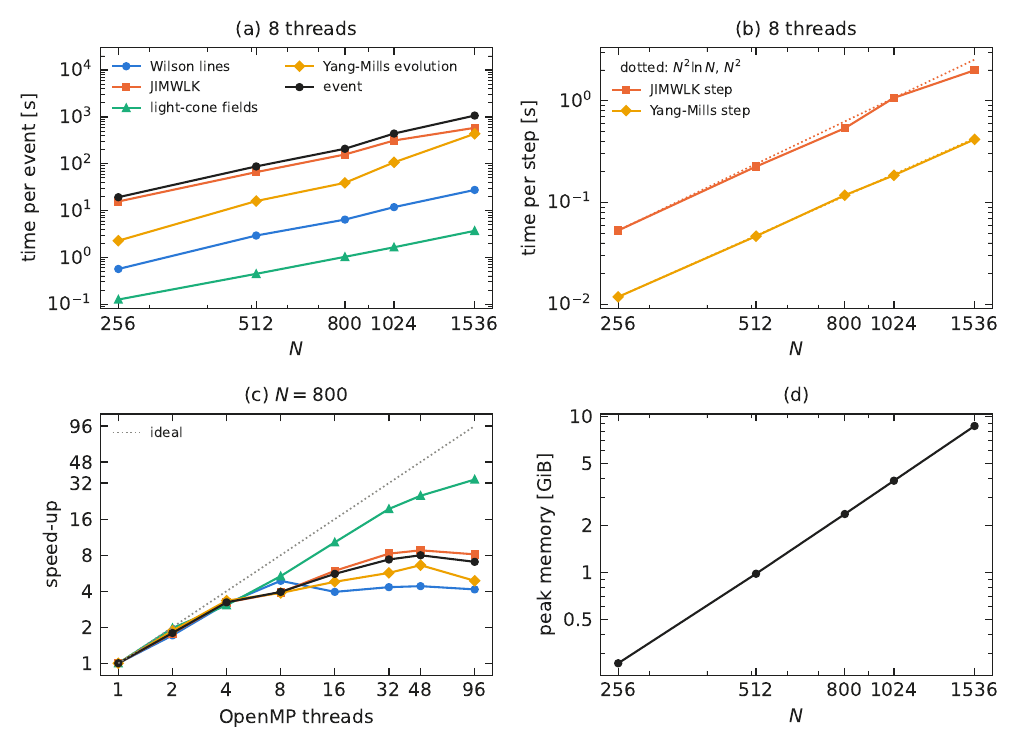}
\caption{Time and memory of a central Pb+Pb event of the example input with JIMWLK ($L = 30$~fm), from the profile of IP-Glasma, on a node with two AMD EPYC 7643 processors (48 cores each). (a) Time per stage against $N$ with 8 threads, where the Yang--Mills evolution includes the observables at $\tau_\text{max}$, among them the Coulomb gauge fixing; (b) time per step of JIMWLK and of the Yang--Mills evolution, with $N^2 \ln N$ and $N^2$ (dotted); (c) speed-up against the number of OpenMP threads at $N = 800$; (d) peak memory against $N$.}
\label{fig:performance}
\end{figure}

The script \texttt{performance/performance.py} times a central Pb+Pb event of the example input (JIMWLK from $x = 0.01$ to $1.29 \times 10^{-4}$, Yang--Mills evolution to $\tau = 0.4$~fm, gluon spectrum and eccentricities; \texttt{seed} 3, $b = 0$, $L = 30$~fm, no output of fields) using the profile that IP-Glasma writes with \texttt{IPGLASMA\_PROFILE=1} (Section~\ref{sec:code}). It runs $N = 256$ to 1536 with 8 OpenMP threads, and 1 to 96 threads at the $N = 800$ of the example input, on a node with two 48-core AMD EPYC 7643 processors. Each run is repeated and the faster repeat is kept. Figure~\ref{fig:performance} shows the results. With 8 threads, the example input takes about 3.5 minutes, with 48 threads 1.7 minutes. Most of this time is spent in the JIMWLK evolution, whose time per step grows like $N^2 \ln N$ as for the Fourier transforms. The Yang--Mills evolution costs $N^2$ per step, and its number of steps grows like $N$ at fixed $L$, so its share grows with $N$ but remains below 10\%. The Coulomb gauge fixing before the gluon spectrum (Section~\ref{sec:spectra}) needs an event-dependent number of iterations and takes 8--17\% of the time for $N \leq 1024$, but up to a third for $N = 1536$. The peak memory grows like $N^2$, about 4~kB per site, i.e.\ 2.4~GiB for the example input. With 48 threads, on one processor, the event runs 8 times faster than with one: the Yang--Mills evolution scales almost ideally, 42 times faster, while the JIMWLK evolution, dominated by the Fourier transforms, gains little beyond 32 threads. With 96 threads on both processors, the event is slower again.

\subsection{GPU}
\label{sec:val:gpu}
\begin{figure}
\includegraphics[width=\linewidth]{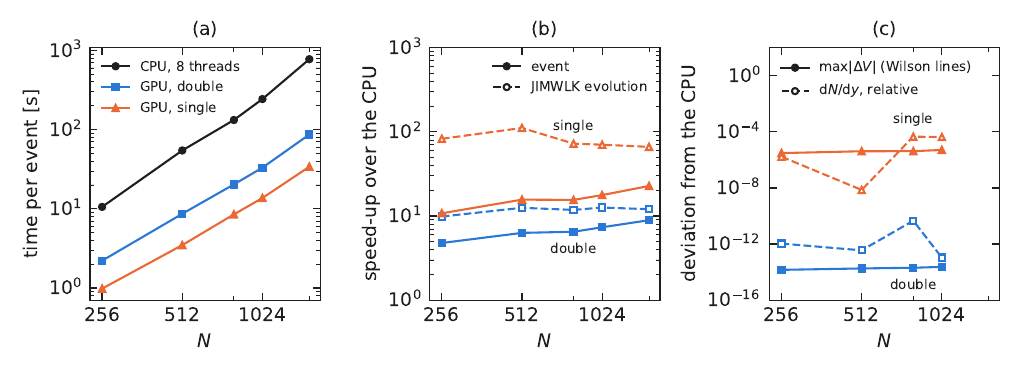}
\caption{A central Pb+Pb event of the example input with JIMWLK ($L = 30$~fm) on the CPU (Intel Core i7-13700HX, 8 threads) and on an NVIDIA RTX 4070 Laptop GPU in double and single precision. (a) Time per event against $N$, with the random numbers drawn on the GPU; (b) speed-up of the GPU over the CPU for the whole event (solid) and the JIMWLK evolution (dashed); (c) deviation of the GPU from the CPU for the same event, with the random numbers drawn on the CPU: the largest difference of the elements of the Wilson lines after the JIMWLK evolution (solid) and the relative difference of $\dd{N}/\dd{y}$ (dashed).}
\label{fig:gpu}
\end{figure}

The script \texttt{device\_vs\_cpu} runs a central Pb+Pb event of the example input on the CPU and on the GPU, from the same seed with the random numbers drawn on the CPU, and compares the Wilson lines after the JIMWLK evolution, $\dd{N}/\dd{y}$, $\dd{E}/\dd{\eta_s}$, the eccentricities, and the energy density and flow velocity of the hydrodynamic initial condition. In double precision, the GPU repeats the arithmetic of the CPU code up to rounding: on an NVIDIA RTX 4070 Laptop GPU from $256^2$ to $1024^2$ (Fig.~\ref{fig:gpu}c), the Wilson lines agree to $2\times10^{-14}$ and $\dd{N}/\dd{y}$ to $5\times10^{-11}$ or better. In single precision, the Wilson lines agree to $5\times10^{-6}$, $\dd{N}/\dd{y}$ to $5\times10^{-5}$ and the energy density to $3\times10^{-5}$ where it is above 1\% of its maximum; in the dilute cells below 10\% of the maximum, the Landau matching amplifies the rounding, and the flow velocity differs by up to $8\times10^{-3}$. The unit tests compare each stage on the GPU with the CPU code.

At $800^2$, the event takes 132~s on the CPU with 8 threads (Intel i7-13700HX) and, with the random numbers drawn on the GPU, 20~s in double and 8.5~s in single precision on the RTX 4070, 6.5 and 16 times faster; the JIMWLK evolution alone is 12 and 73 times faster (Fig.~\ref{fig:gpu}). From $256^2$ to $1536^2$, the speed-up of the event grows from 4.8 to 8.9 in double and from 11 to 23 in single precision. 
The GPU of the laptop, an RTX 4070, computes in double precision at 1/64 of its single-precision rate, and the largest kernels of a run in double precision are limited by this rate: at $800^2$, all kernels together take 13~s on the GPU in double and 2~s in single precision. 
GPUs for scientific computing, such as the NVIDIA A100, compute in double precision at half their single-precision rate.

\section{Summary and outlook}
\label{sec:summary}

We have presented version 2.0 of IP-Glasma, an open-source code for event-by-event initial conditions of relativistic proton and nuclear collisions in the color glass condensate effective theory. For every event, it samples the nucleon positions, from density profiles or from configurations of nuclear-structure models, and the substructure of the nucleons, determines the local saturation scale from IP-Sat, and builds the Wilson lines of the MV model on a transverse lattice. The Wilson lines can be evolved to smaller $x$ with the JIMWLK equation, with fixed or running coupling. The code then solves the matching condition at $\tau = 0^+$, evolves the color fields in the forward light cone with the classical Yang--Mills equations and computes the energy-momentum tensor, the Landau-matched initial conditions for hydrodynamics, the eccentricities and the gluon and hadron spectra. 

All input parameters are defined and checked in one table, CPU runs can be reproduced bit for bit under the fixed-build, rank-layout and FFT-plan conditions of Section~\ref{sec:random}, and the code comes with 313 unit-test cases, continuous integration and the documentation of its inputs and outputs. On a laptop, a central Pb+Pb event of the example input, with JIMWLK evolution on an $800^2$ lattice, takes about two minutes with 8 threads, three quarters of it in the JIMWLK evolution, and the code needs about 4~kB of memory per lattice site.

The validation setups distributed with the code test the complete calculation against exact properties of the lattice equations, known limits and published results. The Wilson lines approach the exact lattice dipole correlator for $N_y \to \infty$.

IP-Glasma is part of two frameworks that run it together with other codes. In iEBE-MUSIC~\cite{iEBE-MUSIC}, its output for hydrodynamics (Section~\ref{sec:observables}) is the initial condition of the viscous hydrodynamics of MUSIC~\cite{Schenke:2010nt}, followed by a hadronic afterburner, event by event; this framework was used, e.g., in Refs.~\cite{Schenke:2020mbo,Mantysaari:2025tcg}. In IPGlasmaFramework~\cite{IPGlasmaFramework}, the Wilson lines written by IP-Glasma are the input of subnucleondiffraction~\cite{subnucleondiffraction}, which computes exclusive vector-meson production, as in the global analysis of Ref.~\cite{Mantysaari:2025ltq}.

\section*{Acknowledgements}

We thank S.~Schlichting for discussions on the computation of the gluon spectrum. We thank T.~Lappi for discussions on the definitions of the saturation scale in Ref.~\cite{Lappi:2007ku} and for providing the code and analysis scripts used there, against which the comparison of Section~\ref{sec:val:dipole} was made, and for the values of Fig.~3 of Ref.~\cite{Lappi:2003bi} and information on the solution of the matching condition in that work, used in Section~\ref{sec:val:glasma}. We thank F.~Gelis for providing his leading-order DGLAP evolution code, which was used to compute the distributed saturation-scale table.

H.M. and H.R. are supported by the Research Council of Finland, the Centre of Excellence in Quark Matter and by the European Research Council (ERC, grant agreement No. ERC-2023-101123801 GlueSatLight). H.R. is also supported by the European Union's Marie Sk{\l}odowska-Curie Actions under Grant Agreement No. 101271866 (GSQUAD).
R.V. thanks the UK Royal Society and the Wolfson Foundation for a Visiting Fellowship and the Higgs Center at the University of Edinburgh for their kind hospitality. He thanks, likewise, the Institute for Theoretical Physics at Heidelberg University and CRC 1225 ISOQUANT (project number 27381115) for support. 
C.S. is supported in part by the U.S. Department of Energy, Office of Science, Office of Nuclear Physics, under DOE Award No. DE-SC0021969. C.S. acknowledges a DOE Office of Science Early Career Award. 
This work is supported by the U.S. Department of Energy, Office of Science, Office of Nuclear Physics, under DOE Contract No.~DE-SC0012704 (B.P.S., P.T. and R.V.) and within the framework of the Saturated Glue (SURGE) Topical Theory Collaboration (B.P.S. and R.V.).

Computing resources from CSC – IT Center for Science in Finland were used in this work.
Some numerical simulations presented in this work were performed at the Wayne State Grid, and we gratefully acknowledge their support.
The content of this article does not reflect the official opinion of the European Union, and responsibility for the information and views expressed therein lies entirely with the authors.

\begin{appendix}
\numberwithin{equation}{section}

\section{SU(3) exponentials}
\label{app:su3exp}

The Wilson lines (Section~\ref{sec:wilsonlines}), the gauge links in the forward light cone (Section~\ref{sec:collision}), the link update of the Yang--Mills evolution (Section~\ref{sec:evolution}) and the gauge transformations of the Coulomb gauge fixing (Section~\ref{sec:observables}) all need the exponential $e^{iQ}$ of a Hermitian, traceless $3\times3$ matrix $Q = Q^a t^a$. The code evaluates it in closed form, following Morningstar and Peardon~\cite{Morningstar:2003gk}. By the Cayley--Hamilton theorem, every power of $Q$ can be written in terms of $\mathbb{1}$, $Q$ and $Q^2$, so
\begin{equation}
  e^{iQ} = f_0\, \mathbb{1} + f_1\, Q + f_2\, Q^2\,,
  \label{eq:cayleyhamilton}
\end{equation}
where the coefficients depend only on the two invariants $c_0 = \det Q$ and $c_1 = \frac{1}{2}\Tr Q^2$. With
\begin{equation}
  c_0^\text{max} = 2 \left(\frac{c_1}{3}\right)^{3/2}, \qquad
  \theta = \arccos\frac{c_0}{c_0^\text{max}}\,, \qquad
  u = \sqrt{\frac{c_1}{3}} \cos\frac{\theta}{3}\,, \qquad
  w = \sqrt{c_1} \sin\frac{\theta}{3}\,,
\end{equation}
the eigenvalues of $Q$ are $2u$ and $-u \pm w$, and
\begin{equation}
\begin{aligned}
  f_0 &= \frac{1}{9u^2 - w^2} \left[ (u^2 - w^2)\, e^{2iu} + e^{-iu} \left( 8u^2 \cos w + 2iu\, (3u^2 + w^2)\, \xi_0(w) \right) \right], \\
  f_1 &= \frac{1}{9u^2 - w^2} \left[ 2u\, e^{2iu} - e^{-iu} \left( 2u \cos w - i\, (3u^2 - w^2)\, \xi_0(w) \right) \right], \\
  f_2 &= \frac{1}{9u^2 - w^2} \left[ e^{2iu} - e^{-iu} \left( \cos w + 3iu\, \xi_0(w) \right) \right],
\end{aligned}
\end{equation}
with $\xi_0(w) = \sin(w)/w$. This closed-form identity is the exact exponential of a Hermitian, traceless $Q$, and therefore lies in SU(3) in exact arithmetic. Its floating-point evaluation requires the limiting prescriptions below; the numerical accuracy is assessed over the tested range of arguments.

The code evaluates Eq.~\eqref{eq:cayleyhamilton} with matrix products; where an algorithm works with the color components $Q^a$, as the Wilson lines and the light-cone solver do, it first builds $Q = Q^a t^a$. Two limits need care. For $Q \to 0$, $9u^2 - w^2$ vanishes, and both the $f_j$ and $\xi_0$ become $0/0$. For $c_0 \to -c_0^\text{max}$, i.e.\ $\theta \to \pi$, the denominator $9u^2 - w^2 = c_1 (3\cos^2\frac{\theta}{3} - \sin^2\frac{\theta}{3})$ vanishes; this happens when two eigenvalues of $Q$ coincide, e.g.\ for $Q = q\, t^8$ with $q > 0$ (two equal eigenvalues at $\theta = 0$ leave the denominator finite). As recommended in Ref.~\cite{Morningstar:2003gk}, the code evaluates the coefficients at $|c_0|$, so that $\theta \leq \pi/2$ and $9u^2 - w^2 \geq 2 c_1$, and uses $f_j(-c_0) = (-1)^j f_j(c_0)^*$ for $c_0 < 0$. It expands $\xi_0$ in a series for $w \leq 0.05$, and for $c_1 < 10^{-24}$ it uses the Taylor expansion $\mathbb{1} + iQ - Q^2/2$, which gives exactly the identity for $Q = 0$. With these safeguards the reported tests find agreement with the power series to $10^{-12}$ and membership in SU(3) to $10^{-13}$ for the matrices tested. These include random traceless Hermitian matrices at seven Frobenius norms between $10^{-13}$ and $5$, as well as exactly and nearly degenerate eigenvalues; these bounds are not assertions of uniform accuracy for arbitrarily large arguments.

\paragraph{Pad\'e approximant.}
The JIMWLK step, Eq.~\eqref{eq:jimwlkstep}, exponentiates general $3\times3$ matrices $A$, which are anti-Hermitian only up to the rounding of the Fourier transforms. For these, the code uses the diagonal $(6,6)$ Pad\'e approximant with scaling and squaring~\cite{Moler:2003}, in the form of Expokit~\cite{Sidje:1998}. With the even and odd parts $E(A)$ and $O(A)$ of the numerator polynomial $p(A) = \sum_{k=0}^{6} b_k A^k$, with the coefficients
\begin{equation}
  b_0 = 1\,, \qquad b_k = b_{k-1}\, \frac{7-k}{k (13-k)}\,, \qquad
  b_0, \dots, b_6 = 1, \tfrac{1}{2}, \tfrac{5}{44}, \tfrac{1}{66}, \tfrac{1}{792}, \tfrac{1}{15840}, \tfrac{1}{665280}\,,
\end{equation}
which the code computes from the recursion in double precision, the approximant is
\begin{equation}
  e^{A} \approx p(-A)^{-1} p(A) = \left[E(A) - O(A)\right]^{-1} \left[E(A) + O(A)\right] = \mathbb{1} + 2 \left[E(A) - O(A)\right]^{-1} O(A)\,,
\end{equation}
evaluated with a Horner scheme in $A^2$ and the explicit inverse of the $3\times3$ matrix. Before that, $A$ is divided by $2^s$, with $s = \lfloor \log_2 \|A\|_\infty + 2 \rfloor$ for $\|A\|_\infty > 1/2$ and $s = 0$ otherwise, and the result is squared $s$ times. For anti-Hermitian $A$ and real polynomial coefficients, $E(A)$ is Hermitian and $O(A)$ anti-Hermitian, so $p(-A) = p(A)^\dagger$ and the approximant is unitary in exact arithmetic, provided the denominator is invertible, because $p(A)$ and $p(-A)$ commute. With the recursively generated coefficients, the reported comparisons for the tested matrices agree with the exponential to rounding, about $10^{-15}$. This numerical accuracy depends on the argument and the scaling-and-squaring steps and is not a uniform bound for arbitrary matrices.

\section{Lattice energy-momentum tensor}
\label{app:tmunu}

All components are computed in lattice units at the center of the plaquette $\mathbf{x} + (\hat x + \hat y)/2$, from the fields on the sites and links around it (Section~\ref{sec:observables}; some stencils reach one site further), and then converted to physical units. With $\tilde\phi_{+i}$ of Section~\ref{sec:evolution}, we use the sums
\begin{align}
  S_x &= \Tr\left[E^x(\mathbf{x})^2 + E^x(\mathbf{x} + \hat y)^2\right], &
  S_y &= \Tr\left[E^y(\mathbf{x})^2 + E^y(\mathbf{x} + \hat x)^2\right], \nonumber\\
  \Phi_x &= \Tr\left[\phi - \tilde\phi_{+x}\right]^2_{\mathbf{x}} + \Tr\left[\phi - \tilde\phi_{+x}\right]^2_{\mathbf{x} + \hat y}, &
  \Phi_y &= \Tr\left[\phi - \tilde\phi_{+y}\right]^2_{\mathbf{x}} + \Tr\left[\phi - \tilde\phi_{+y}\right]^2_{\mathbf{x} + \hat x}, \nonumber\\
  S_\pi &= \sum_{\mathbf{y} \in \{\mathbf{x}, \mathbf{x}+\hat x, \mathbf{x}+\hat y, \mathbf{x}+\hat x+\hat y\}} \Tr \pi^2(\mathbf{y}), &
  B &= \frac{2}{g^2}\left(3 - \mathrm{Re}\Tr U_\square(\mathbf{x})\right).
\end{align}
The diagonal components are
\begin{align}
  T^{\tau\tau} &= \frac{g^2}{2\tau^2}\left(S_x + S_y\right) + \frac{S_\pi}{4} + B + \frac{1}{2\tau^2}\left(\Phi_x + \Phi_y\right), \nonumber\\
  T^{xx} &= \frac{g^2}{2\tau^2}\left(S_y - S_x\right) + \frac{S_\pi}{4} + B + \frac{1}{2\tau^2}\left(\Phi_x - \Phi_y\right), \nonumber\\
  T^{yy} &= \frac{g^2}{2\tau^2}\left(S_x - S_y\right) + \frac{S_\pi}{4} + B + \frac{1}{2\tau^2}\left(\Phi_y - \Phi_x\right), \nonumber\\
  \tau^2 T^{\eta_s\eta_s} &= \frac{g^2}{2\tau^2}\left(S_x + S_y\right) - \frac{S_\pi}{4} - B + \frac{1}{2\tau^2}\left(\Phi_x + \Phi_y\right),
\end{align}
the lattice versions of the continuum expressions with $\Tr[t^a t^b] = \delta^{ab}/2$. Their sum with the signs of the metric, $T^{\tau\tau} - T^{xx} - T^{yy} - \tau^2 T^{\eta_s\eta_s}$, vanishes identically. The energy density and the transverse diagonal components are divided by $a^4$, $T^{\eta_s\eta_s}$ by $a^6$.

\paragraph{Off-diagonal components.}
For the off-diagonal components we write the site as a subscript, $U_{x,i} = U_x(\mathbf{x}_i)$, and $\hat x$, $\hat y$ for the shifts by one site. Everything is in lattice units. $\tau = n\,\Delta\tau$ is the proper time of the measurement, and $E^{x,y}_i$ and $\pi_i$ are synchronized to $\tau$ before $T^{\mu\nu}$ is evaluated. $E^{x}_i$ and $E^{y}_i$ are the lattice electric fields, which carry an extra $1/g$ ($E^i_{\rm cont}=g\,E^i_{\rm lat}$, Section~\ref{sec:conventions}), while $\pi_i$ and $\phi_i=A_{\eta_s}$ carry none. The component stored at site $i$ belongs to the plaquette center $i+(\hat x+\hat y)/2$. With the traceless part $[M]_\text{tl} = M - \Tr(M)\,\mathbb{1}/N_c$ (Section~\ref{sec:evolution}), we use the forward and the central covariant differences of $\phi$,
\begin{align}
  \Delta_x\phi_j &\equiv U_{x,j}\,\phi_{j+\hat x}\,U^\dagger_{x,j} - \phi_j , &
  \Delta_y\phi_j &\equiv U_{y,j}\,\phi_{j+\hat y}\,U^\dagger_{y,j} - \phi_j , \\
  \bar\Delta_x\phi_j &\equiv U_{x,j}\,\phi_{j+\hat x}\,U^\dagger_{x,j}
     - U^\dagger_{x,j-\hat x}\,\phi_{j-\hat x}\,U_{x,j-\hat x} , &
  \bar\Delta_y\phi_j &\equiv U_{y,j}\,\phi_{j+\hat y}\,U^\dagger_{y,j}
     - U^\dagger_{y,j-\hat y}\,\phi_{j-\hat y}\,U_{y,j-\hat y} .
\end{align}

We also use the two-plaquette ``clovers'' of the $y$-link $j\to j+\hat y$, $\mathcal X_j$, and of the $x$-link $j\to j+\hat x$, $\mathcal Y_j$. Each loop starts and ends at $j$, so both are gauge covariant at $j$, and $\mathcal X_j \simeq -4ig\,F^{xy}$ and $\mathcal Y_j \simeq -4ig\,F^{yx}$ for $a\to0$:
\begin{align}
  \mathcal X_j &\equiv
   \big[\,U_{y,j}U_{x,j+\hat y}U^\dagger_{y,j+\hat x}U^\dagger_{x,j}
        - U_{x,j}U_{y,j+\hat x}U^\dagger_{x,j+\hat y}U^\dagger_{y,j}\,\big]_\text{tl} \nonumber\\
   &\quad + \big[\,U^\dagger_{x,j-\hat x}U_{y,j-\hat x}U_{x,j-\hat x+\hat y}U^\dagger_{y,j}
        - U_{y,j}U^\dagger_{x,j-\hat x+\hat y}U^\dagger_{y,j-\hat x}U_{x,j-\hat x}\,\big]_\text{tl} , \\
  \mathcal Y_j &\equiv
   \big[\,U_{x,j}U_{y,j+\hat x}U^\dagger_{x,j+\hat y}U^\dagger_{y,j}
        - U_{y,j}U_{x,j+\hat y}U^\dagger_{y,j+\hat x}U^\dagger_{x,j}\,\big]_\text{tl} \nonumber\\
   &\quad + \big[\,U^\dagger_{y,j-\hat y}U_{x,j-\hat y}U_{y,j+\hat x-\hat y}U^\dagger_{x,j}
        - U_{x,j}U^\dagger_{y,j+\hat x-\hat y}U^\dagger_{x,j-\hat y}U_{y,j-\hat y}\,\big]_\text{tl} .
\end{align}

With the four sites of the plaquette, $\square_i\equiv\{i,\,i+\hat x,\,i+\hat y,\,i+\hat x+\hat y\}$, the momentum densities are
\begin{align}
  T^{\tau x}_i
  &= \frac{1}{4\tau}\Tr\Big[-iE^y_i\,\mathcal X_i - iE^y_{i+\hat x}\,\mathcal X_{i+\hat x}
       - \sum_{j\in\square_i}\pi_j\,\bar\Delta_x\phi_j\Big] \nonumber\\
  &= \frac{1}{4\tau}\Big\{\mathrm{Im}\Tr\big[E^y_i\,\mathcal X_i + E^y_{i+\hat x}\,\mathcal X_{i+\hat x}\big]
       - \mathrm{Re}\Tr\Big[\sum_{j\in\square_i}\pi_j\,\bar\Delta_x\phi_j\Big]\Big\} ,
\end{align}
which becomes $2\Tr[-E^yF^{xy}/\tau - \pi D_x\phi/\tau]$ for $a\to0$, and correspondingly
\begin{align}
  T^{\tau y}_i
  &= \frac{1}{4\tau}\Tr\Big[-iE^x_i\,\mathcal Y_i - iE^x_{i+\hat y}\,\mathcal Y_{i+\hat y}
       - \sum_{j\in\square_i}\pi_j\,\bar\Delta_y\phi_j\Big] \nonumber\\
  &= \frac{1}{4\tau}\Big\{\mathrm{Im}\Tr\big[E^x_i\,\mathcal Y_i + E^x_{i+\hat y}\,\mathcal Y_{i+\hat y}\big]
       - \mathrm{Re}\Tr\Big[\sum_{j\in\square_i}\pi_j\,\bar\Delta_y\phi_j\Big]\Big\} ,
\end{align}
which becomes $2\Tr[-E^xF^{yx}/\tau - \pi D_y\phi/\tau]$. The longitudinal momentum density is
\begin{align}
  T^{\tau\eta_s}_i = \frac{g}{\tau^3}\mathrm{Re}\Tr\Big[
     E^x_i\,\Delta_x\phi_i + E^x_{i+\hat y}\,\Delta_x\phi_{i+\hat y}
   + E^y_i\,\Delta_y\phi_i + E^y_{i+\hat x}\,\Delta_y\phi_{i+\hat x}\Big] ,
\end{align}
which becomes $\frac{2}{\tau^3}\Tr[E^xD_x\phi + E^yD_y\phi]$ for $a\to0$. In the transverse shear stress, the fields at $i+\hat x$ and $i+\hat y$ are parallel-transported to $i$,
\begin{align}
  T^{xy}_i = \frac{1}{2\tau^2}\mathrm{Re}\Tr\Big[
   &-g^2\big(E^x_i + U_{y,i}E^x_{i+\hat y}U^\dagger_{y,i}\big)
        \big(E^y_i + U_{x,i}E^y_{i+\hat x}U^\dagger_{x,i}\big) \nonumber\\
   &+\big(\Delta_x\phi_i + U_{y,i}\,\Delta_x\phi_{i+\hat y}\,U^\dagger_{y,i}\big)
     \big(\Delta_y\phi_i + U_{x,i}\,\Delta_y\phi_{i+\hat x}\,U^\dagger_{x,i}\big)\Big] ,
\end{align}
which becomes $2\Tr[-E^xE^y/\tau^2 + D_x\phi\,D_y\phi/\tau^2]$. In the components with one longitudinal index, $\Tr[\mathcal X\,\Delta\phi]$ is purely imaginary, so that $-\frac{1}{8g}\mathrm{Im}\Tr[\dots]=\frac{1}{8ig}\Tr[-\dots]$, and
\begin{align}
  T^{x\eta_s}_i = -\frac{2}{\tau^2}\Big\{
   &\frac{g}{4}\mathrm{Re}\Tr\Big[
      E^x_i\big(\pi_i + U_{x,i}\pi_{i+\hat x}U^\dagger_{x,i}\big)
    + E^x_{i+\hat y}\big(\pi_{i+\hat y} + U_{x,i+\hat y}\pi_{i+\hat x+\hat y}U^\dagger_{x,i+\hat y}\big)\Big] \nonumber\\
   &- \frac{1}{8g}\mathrm{Im}\Tr\Big[
      \mathcal X_i\,\Delta_y\phi_i + \mathcal X_{i+\hat x}\,\Delta_y\phi_{i+\hat x}\Big]\Big\} ,
\end{align}
which becomes $-\frac{2}{\tau^2}\Tr[E^x\pi + F^{xy}D_y\phi]$, and correspondingly
\begin{align}
  T^{y\eta_s}_i = -\frac{2}{\tau^2}\Big\{
   &\frac{g}{4}\mathrm{Re}\Tr\Big[
      E^y_i\big(\pi_i + U_{y,i}\pi_{i+\hat y}U^\dagger_{y,i}\big)
    + E^y_{i+\hat x}\big(\pi_{i+\hat x} + U_{y,i+\hat x}\pi_{i+\hat x+\hat y}U^\dagger_{y,i+\hat x}\big)\Big] \nonumber\\
   &- \frac{1}{8g}\mathrm{Im}\Tr\Big[
      \mathcal Y_i\,\Delta_x\phi_i + \mathcal Y_{i+\hat y}\,\Delta_x\phi_{i+\hat y}\Big]\Big\} ,
\end{align}
which becomes $-\frac{2}{\tau^2}\Tr[E^y\pi + F^{yx}D_x\phi]$. In physical units, with $a=L/N$ in fm and $\tau=n\,\Delta\tau$ in lattice units inside the expressions above,
\begin{align}
  \big(T^{\tau x},\,T^{\tau y},\,T^{xy}\big)_{\rm phys} &= a^{-4}\,\big(T^{\tau x},\,T^{\tau y},\,T^{xy}\big)_{\rm lat}
  \quad[\mathrm{fm}^{-4}] , \\
  \big(T^{\tau\eta_s},\,T^{x\eta_s},\,T^{y\eta_s}\big)_{\rm phys} &= a^{-5}\,\big(T^{\tau\eta_s},\,T^{x\eta_s},\,T^{y\eta_s}\big)_{\rm lat}
  \quad[\mathrm{fm}^{-5}] .
\end{align}
No factor of $\hbar c$ enters here; it is applied when the components are written, which converts them to GeV/fm$^3$ and multiplies the components with an index $\eta_s$ by $\tau$.

With the boundary conditions of Section~\ref{sec:conventions}, the stencils wrap around on the periodic lattice of \texttt{useNucleus 0}, and every cell is computed. For nuclei, all components are zero on the outermost ring of sites. The stencils of $T^{\tau x}$ and $T^{x\eta_s}$ ($T^{\tau y}$ and $T^{y\eta_s}$) also reach two sites ahead in the $x$ ($y$) direction; on the last interior column (row), they would need the plaquette and $\phi$ beyond the clamped edge and would not be gauge covariant, so these components are zero there as well, while $T^{\tau\eta_s}$, $T^{xy}$ and the diagonal components, which reach only one site ahead, are kept. In Pb+Pb events, this changes $T^{\mu\nu}$ near the edge by at most $5 \times 10^{-11}$ of its maximum compared with keeping the clamped stencils.

\section{Lattice matching condition}
\label{app:matching}

This appendix shows that the lattice conditions of Section~\ref{sec:collision} reduce to the continuum ones, Eq.~\eqref{eq:matchingcontinuum}; their derivation from the lattice action is given in Ref.~\cite{Krasnitz:1998ns}. We write the links as $U^{(A)}_i = e^{i a \alpha_A}$, $U^{(B)}_i = e^{i a \alpha_B}$ and $U_i = e^{i a \alpha}$, with Hermitian $\alpha_{A,B}$, $\alpha$ proportional to $g$ times the gauge fields, and expand in $a$.

\paragraph{Links.}
To first order in $a$, the matrix in Eq.~\eqref{eq:kvmatching} is
\begin{equation}
  \left(2 + i a \alpha_A + i a \alpha_B\right)\left(2 - i a \alpha\right) - \left(2 + i a \alpha\right)\left(2 - i a \alpha_A - i a \alpha_B\right) + \mathcal{O}(a^2)
  = 4 i a \left(\alpha_A + \alpha_B - \alpha\right) + \mathcal{O}(a^2)\,,
\end{equation}
so Eq.~\eqref{eq:kvmatching} requires $\alpha = \alpha_A + \alpha_B$ at leading order, i.e.\ $A^i = A^i_{(A)} + A^i_{(B)}$. At this order the abelian guess $U^{(A)}_i U^{(B)}_i$ is already a solution; the solver of Section~\ref{sec:collision} determines the corrections of higher order in $a$.

\paragraph{Electric field.}
With $U_i = e^{i a (\alpha_A + \alpha_B)} + \mathcal{O}(a^2)$, $\Delta_i = i a (\alpha_A - \alpha_B) + \mathcal{O}(a^2)$ and $U_i^\dagger - \mathbb{1} = -i a (\alpha_A + \alpha_B) + \mathcal{O}(a^2)$, the two brackets of Eq.~\eqref{eq:initialpi} are
\begin{equation}
  \Delta_i (U_i^\dagger - \mathbb{1}) - \text{h.c.} = 2 a^2 [\alpha_A, \alpha_B] + \mathcal{O}(a^3)\,, \qquad
  (U_i^\dagger - \mathbb{1})\, \Delta_i - \text{h.c.} = -2 a^2 [\alpha_A, \alpha_B] + \mathcal{O}(a^3)\,,
\end{equation}
so that $\pi = -\frac{i a^2}{g} \sum_i [\alpha_A^i, \alpha_B^i] + \mathcal{O}(a^3)$, the commutator of the two pure-gauge fields as in the continuum. The terms of order $a^3$ and higher, which include the trace that the code projects out (Section~\ref{sec:collision}), vanish in the continuum limit.

\section{Gluon spectrum to leading order in the dilute limit}
\label{app:dilute}

For $g^2\mu \ll \tilde m$, the Wilson line of each nucleus is close to the identity, $V \approx \mathbb{1} - i\Lambda^a t^a$ with $\Lambda = \sum_k \Lambda_k$ of Eq.~\eqref{eq:wilsonlinelattice}, so $A^i_{(A,B)} = -\partial_i \Lambda_{A,B}/g$ to first order, and the layers enter only through $\langle \Lambda^a(\mathbf{p})\, \Lambda^b(-\mathbf{p}) \rangle = \delta^{ab} (g^2\mu)^2/(p^2 + \tilde m^2)^2$ per area, independent of $N_y$. At $\tau = 0^+$, Eq.~\eqref{eq:matchingcontinuum} gives $E^{\eta_s} = -2A^{\eta_s} = -ig[A^i_{(A)}, A^i_{(B)}]$, and, since each pure gauge alone has no field strength, $B^{\eta_s} = F_{xy} = -ig\, \epsilon_{ij} [A^i_{(A)}, A^j_{(B)}]$ (signs, which do not enter the spectrum, depend on the conventions); in components, these are the fields of Section~\ref{sec:val:dilute}, of order $\rho_A \rho_B$. The transverse electric fields vanish at $\tau = 0^+$. At this order, the nonlinear terms of the equations of motion for the field strengths are of higher order, so the field strengths evolve as free, boost-invariant fields: a mode with $E^{\eta_s}(0^+) = c$ as $E_z = c\, J_0(k\tau)$ with a transverse magnetic field of magnitude $c\, J_1(k\tau)$, and a mode with $B^{\eta_s}(0^+) = d$ as $B_z = d\, J_0(k\tau)$ with a transverse electric field $d\, J_1(k\tau)$. The estimator of Section~\ref{sec:observables}, $n = 2|E|^2/\omega$ with $\omega = k$, gives $\tau |c|^2 J_0^2/k$ and $\tau |d|^2 J_1^2/k$ for the two modes. With $\sum_{abc} f^{abc} f^{abc} = N_c(N_c^2 - 1)$ and $(\mathbf{p}\cdot\mathbf{q})^2 + (\mathbf{p}\times\mathbf{q})^2 = p^2 q^2$, averaging $|E^{\eta_s}(\mathbf{k})|^2$ and $|B^{\eta_s}(\mathbf{k})|^2$ over the color charges gives Eq.~\eqref{eq:dilutespectrum}. Lattice artifacts are not included: the lattice momenta of the kernel and of the estimator, and the lattice form of $E^{\eta_s}$ (Appendix~\ref{app:matching}), change the spectrum at $ka \sim 1$.

\end{appendix}

\bibliography{SciPost_Example_BiBTeX_File.bib}

\end{document}